\documentclass[aps,pre,reprint,twocolumn,amsmath,amssymb,nofootinbib,superscriptaddress,longbibliography,floatfix]{revtex4-1}
\usepackage{graphicx,bm,booktabs,xcolor}
\definecolor{link}{HTML}{07577D}
\usepackage[colorlinks=true,linkcolor=link,citecolor=link,urlcolor=link]{hyperref}
\newcommand{\R}{\mathbb R}
\newcommand{\E}{\mathbb E}
\newcommand{\Tr}{\operatorname{tr}}
\newcommand{\Rey}{\mathrm{Re}}
\newcommand{\dd}{\,{\rm d}}
\newcommand{\ket}[1]{|#1\rangle}
\newcommand{\bra}[1]{\langle#1|}
\newcommand{\pp}[1]{|#1\rangle\langle#1|}
\newcommand{\av}[1]{\langle #1\rangle}
\newcommand{\op}{\mathrm{op}}
\newcommand{\hs}{\mathrm{HS}}
\newcommand{\diag}{\operatorname{diag}}
\newcommand{\dist}{\operatorname{dist}}
\newcommand{\sym}{\operatorname{sym}}
\newcommand{\J}{\mathcal J}
\newcommand{\NN}{\mathcal N}
\newcommand{\A}{\mathcal A}

\newcommand{\RR}{\mathcal R}

\newcommand{\qd}{\hfill$\square$}
\newcommand{\pff}{\emph{Proof.} }
\newcommand{\thm}[2]{\par\medskip\noindent\textbf{Theorem #1} \emph{(#2).} }
\newcommand{\T}{\mathbb T}
\newcommand{\tr}{\operatorname{tr}}
\newcommand{\LL}{\mathcal L}
\newcommand{\CC}{\mathcal C}

\newcommand{\ph}{\varphi}
\newcommand{\ave}[1]{\langle #1\rangle}

\newcommand{\proof}{\emph{Proof.} }
\newcommand{\qed}{\hfill$\square$}

\hypersetup{pdfauthor={Chuang-Chao Ye, Teng-Yang Ma, Meng-Han Dou, Zhao-Yun Chen, Guo-Ping Guo},pdftitle={Quantum limits on retaining nonlinear flow states and measuring energy transfer}}
\begin{document}
\title{Quantum limits on retaining nonlinear flow states and measuring energy transfer}
\author{Chuang-Chao Ye}
\affiliation{Origin Quantum Computing Company Limited, Hefei, Anhui, 230026, P. R. China}
\author{Teng-Yang Ma}
\affiliation{Origin Quantum Computing Company Limited, Hefei, Anhui, 230026, P. R. China}
\author{Meng-Han Dou}
\affiliation{Origin Quantum Computing Company Limited, Hefei, Anhui, 230026, P. R. China}
\author{Zhao-Yun Chen}
\email[Corresponding author. ]{chenzhaoyun@iai.ustc.edu.cn}
\affiliation{Institute of Artificial Intelligence, Hefei Comprehensive National Science Center, Hefei, Anhui, 230026, P. R. China}
\author{Guo-Ping Guo}
\affiliation{CAS Key Laboratory of Quantum Information, University of Science and Technology of China, Hefei, Anhui, 230026, P. R. China}
\affiliation{Institute of Artificial Intelligence, Hefei Comprehensive National Science Center, Hefei, Anhui, 230026, P. R. China}
\date{23 December 2026}
\begin{abstract}
A simulation can be asked to return a velocity state for further processing and a classical record of energy transfer from the same input. We determine the tradeoff between these outputs for copies of a real amplitude encoding of a perturbed flow. With exact reproduction at the reference, retaining a linear state response $B$ leaves a positive matrix $I-B^TB$ for reading quadratic responses. We characterize all attainable leading errors, construct the instruments and solve the simultaneous readout problem on a two-dimensional tangent plane. For Taylor--Green flux at the initial time, a state error allowance $\epsilon$ gives a minimum normalized readout cost $(2\sqrt\epsilon-\epsilon)^{-1}$. On a smooth Euler interval, as the cutoff grows with the square root of the Reynolds number, a sharp spectral boundary makes the calibrated cost of instantaneous flux diverge. Yet the extra cost of retaining the state at the same time vanishes at leading order after flux normalization. At the initial instant with unit state gain the normalized extra cost decays as $\mathrm{Re}^{-1/3}$. With a smooth filter it can have a strictly positive limit. We also derive the joint first-order limit without exact reproduction at the reference. Calculations at Reynolds number 1600 test both outputs on the same perturbations. The bounds concern unknown inputs and ideal operations. Computational runtime is a separate resource.
\end{abstract}
\maketitle
\section{Introduction}
Suppose a quantum simulation must report how much energy crosses a spectral cutoff and retain the velocity state for a later calculation. Both outputs depend on the same unknown initial perturbation. In the Taylor--Green vortex, reversing certain perturbations changes the velocity at first order but leaves the flux unchanged by symmetry. The leading change in flux is quadratic. A device that always reports the reference flux therefore passes any first-order test, even if it misses the entire signal. How accurately can one measure this quadratic response while preserving the linear response of the velocity?

We give the device $n$ copies of an amplitude encoding of the initial field. The reference flow and equations are known, and there is no access to a preparation circuit for the unknown input. Algorithms for nonlinear evolution have used multiple copies \cite{leyton,lloyd,tennie} and linear embeddings \cite{liu,pandita}. Instability and distinguishability constrain the cost of simulating trajectories and coherent histories \cite{lewis,ameri}. A classical record can sometimes be computed directly. Examples include observables of hyperbolic equations \cite{jinliu}, dissipation \cite{bs}, velocity statistics \cite{gold}, rapidly distorted turbulence \cite{meng} and drag \cite{jennings}. Introducing stochastic dynamics can also change the simulation problem \cite{noisy,noiseadv}. We keep the flow deterministic and allow arbitrary joint operations on the input copies. This isolates the cost of asking for both outputs even with unlimited computation.

The closest information--disturbance benchmarks compare the fidelity of an estimate of an unknown state with the fidelity of the state left after measurement, including for several identical copies \cite{ban,band,mista}. A related approach tracks how much Fisher information remains \cite{shitara}. Partial measurements of coherent states allow nonunit gain \cite{sabuncu}. Here the target registers can represent several later times, with different gains in different directions. State-dependent cloning \cite{bruss,chefles}, amplifier noise \cite{caves,namiki,namiki2} and local Gaussian approximations \cite{gk,bgn,bowles} help describe the cost of producing these registers. Symmetry also constrains asymptotic state conversion \cite{yama}. In the fluid problem the classical target is a signed energy transfer, and its curvature relative to the amplified directions matters even when its gradient vanishes.

For classical readout, Bayesian least squares determines the optimal scalar observable \cite{personick,retrodiction}. Multiparameter estimation compares a single measurement with separate optima for each report \cite{rubio,albarelli}. Expectation estimation \cite{hayashi}, quantum $U$-statistics \cite{ustat} and bounds involving geometry or higher derivatives \cite{tsang,tsuda} address related constraints on the mean and error. A distinction here is whether the perturbation radius is known. At fixed radius the trace part of a quadratic response is a known offset. At unknown radius one must measure it. We require the apparatus to return the exact reference outputs at zero perturbation and to reproduce the quadratic change in the mean report in every direction. We also analyze what changes when small errors at the reference are allowed.

Our first result identifies the resource shared by the two outputs. If $B$ is the normalized linear response retained in the registers, the matrix $I-B^TB$ is available for the measurement. We characterize the attainable errors and construct one instrument that reaches both bounds for each feasible $B$. On a Taylor--Green perturbation plane \cite{brachet,rees}, a small state error allowance $\epsilon$ then permits a normalized flux cost asymptotic to $1/(2\sqrt{\epsilon})$. Randomly choosing which task receives all the copies costs $1/\epsilon$ in the comparison below.

Does a flux that is expensive to measure also compete strongly with retaining the field? Classical studies of energy transfer examine locality and cancellation across spectral filters \cite{eyink,alue}. For the present measurement the squared responses add, so a small set of mode pairs across a sharp cutoff can dominate the variance. We show that the extra cost of sharing the input, after normalizing the flux to unit readout cost, vanishes in the high-Reynolds-number limit on a smooth Euler interval. For the initial Taylor--Green field and unit state gain it decays as $\Rey^{-1/3}$. A smooth filter can instead leave a positive limiting cost. The state-only and readout-only results in the appendices provide the separate benchmarks for this comparison.

\section{Input, dynamics, and loss}\label{sec:model}
Work on the $2\pi$ torus in three dimensions with volume-normalized inner products. Let $P$ project onto real, divergence-free, zero-mean velocities with $|k|_\infty\le K$. Set
\begin{align}
 \dot u &= N(u)-\nu L u,\quad N(u)=-P(u\cdot\nabla u),\nonumber\\
 L&=-\Delta,\qquad \nu=\Rey^{-1}.\label{eq:ns}
\end{align}
The finite system is globally bounded forward by energy cancellation. Its solution is analytic in time and initial data locally about every finite trajectory. For a radial Fourier weight $W$ we use
\begin{align}
 E_W&=\tfrac12\av{u,Wu},\qquad D_W=\nu\av{u,WL u},\nonumber\\
 \Pi_W&=\av{Wu,N(u)},\qquad \dot E_W=\Pi_W-D_W .
 \label{eq:outputs}
\end{align}
We take $D=D_I$. For a high pass, positive $\Pi_W$ means net input into the small scales. For a band its two boundary fluxes enter with opposite signs. All fields and times are nondimensional.

The Taylor--Green reference \cite{brachet} is
\begin{equation}
 u_*=(\sin x\cos y\cos z,-\cos x\sin y\cos z,0).
\end{equation}
It has norm $1/2$. Interchange $x,y$, translate $z$ by $\pi$, and interchange the first two vector components. This orthogonal involution fixes $u_*$, commutes with the flow, and preserves every record in Eq.~\eqref{eq:outputs}. Choose $d\ge2$ orthonormal velocities in its odd subspace. Identify their span with $\R^d$. With $h=r\omega$, $\omega\in S^{d-1}$, initialize
\begin{equation}
 u(0)=u_*+h/\sqrt2,\qquad
 Z(u)=\frac{(1,2u)}{\sqrt{1+4\|u\|^2}} .
\end{equation}
Write $\ket{0}=Z(u_*)$ and identify $\ket{\omega}=(0,\omega)$. The input is $n$ independent copies of
\begin{align}
 \ket{\psi_\omega}&=\sqrt a\ket{0}+\sqrt b\ket{\omega},&
 a&=\frac1{1+r^2},\quad b=1-a.\label{eq:input}
\end{align}
For nonzero displacement $0<r<\infty$. Its sign convention is fixed by the reference. In the fixed-radius Bayes problem $r$ is known and $\omega$ is uniform with probability measure $\mu$. Any deterministic protocol with classical output induces a positive operator valued measure (POVM) on the copies. This includes intermediate quantum evolution, feedback and classical postprocessing. There is no oracle for a preparation unitary or its inverse. Failure outcomes are charged.

Let $F(h)$, also denoted by $F(\omega)$ at fixed radius, collect any finite number of records at chosen times. Its angular harmonics are even by symmetry. We absorb a prescribed positive loss matrix into $F$ by its square root. Write
\begin{equation}
 R_n(F)=\inf_{\rm POVM}\int \E_\omega\|Y-F(\omega)\|^2\dd\mu .
 \label{eq:risk}
\end{equation}
Relative fluctuation error below uses the prior variance, with the constant part removed. It remains well defined for a signed flux of zero mean and positive variance. A relative error against a nonzero reference value can instead be imposed by fixed rescaling. A loss with a singular pointwise denominator is outside our results.

\subsection{A common Taylor--Green experiment}
For $k$ in the positive octant denote by $V(k,c)$ the real velocity with $i$th component $c_i\sin(k_i x_i)\prod_{j\ne i}\cos(k_jx_j)$. Choose
\begin{align}
 e_1&=V((2,2,2),2(1,-1,0)),\nonumber\\
 e_2&=V((3,3,1),\sqrt{8/38}(1,1,-6)).
 \label{eq:basis}
\end{align}
They are orthonormal, solenoidal and exchange odd. Take $E$ on $8<|k|^2\le16$, total $D$, and $\Pi$ into $|k|^2>8$. With $K\ge3$, at time zero the exact responses are
\begin{align}
 E&=h_1^2/4,\qquad
 D=\nu(3/4+6h_1^2+19h_2^2/2),\nonumber\\
 \Pi&=-h_1h_2/\sqrt{76}.\label{eq:exact0}
\end{align}
For the last identity only the low reference contributes on the low side. Integrate by parts in $-\av{u_*,N(u)}$ and use orthogonality of the products. Appendix~\ref{app:tests} gives the convolution check.

\subsection{Two outputs of one instrument}
In general write $z(h)=(a_0+h)/\sqrt{1+\|h\|^2}$ with a unit reference $a_0$ orthogonal to the real parameter plane. Thus $a_0=\ket0$ in Eq.~\eqref{eq:input}. The desired real unit vectors and the input are
\begin{equation}
 y_j(h)=Z(u(t_j;h)),\qquad \rho_h=(\pp{z(h)})^{\otimes n}.
 \label{s:chart}
\end{equation}
For the information bounds, any real $C^2$ targets $y_j$ suffice. For the fluid, $U_j$ denotes the linearized velocity propagator from time zero, with unit velocity input. At $u=u(t_j;0)$ and $y=y_j(0)$,
\begin{equation}
 Dy_j(0)h=\sqrt{\frac{2}{1+4\|u\|^2}}\,(I-yy^T)(0,U_jh).
 \label{s:J}
\end{equation}

A quantum instrument returns $Y\in\R^p$ and disjoint groups of $m_j$ registers. Take the real part $R_j$ of the average one-body density in group $j$, averaged also over reports. Define
\begin{align}
 \ell_j&=1-y_j^T R_j y_j,\quad \LL=\sum_j m_j\ell_j,\nonumber\\
 \RR_n(r)&=\inf_{\Phi}\sup_{\|h\|\le r}\LL(h).
 \label{s:loss}
\end{align}
In $\RR_n$ only the registers are required. Registers at different prescribed times can be prepared together and released on schedule. They may be correlated. This model specifies terminal outputs and does not test an interactive simulator after a user intervention. Choose smooth real perpendicular frames $E_j(h)$ for $y_j(h)$. Set
\begin{align}
 J_j&=E_j(0)^T Dy_j(0),\quad G=\operatorname{col}_j\sqrt{\lambda_j}J_j,\nonumber\\
 M&=GG^T,\qquad D_j(h)=m_j E_j^T R_j E_j .
 \label{s:defs}
\end{align}
Here $\lambda_j=m_j/n$ for a fixed experiment and denotes its limiting value for a sequence. Then $\sum_j\Tr D_j=\LL$. We distinguish the occupation matrix $D_j(h)$ from the physical dissipation $D$. The two outputs are scored separately even if their errors are correlated.

\subsection{Finite inputs and an arbitrary prior}
For a compact parameter set with probability law $\pi$ and continuous targets, a single optimization covers both outputs. Let $x$ range over the compact convex hull of $F$ and put
\begin{align}
 K(x)&=\int\left[L_h+\eta\|x-F(h)\|^2I\right]\otimes\rho_h^T\dd\pi(h),\nonumber\\
 L_h&=\sum_{j,l}(I-\pp{y_j(h)})_{jl},\qquad \eta\ge0 .
\end{align}
The minimum mean weighted error is exactly
\begin{align}
 &\min_{C\ge0,\ \Tr_{\rm out}\int C=I}\int\Tr K(x)C(\dd x)\nonumber\\
 &\quad=\max_{D=D^\dagger}\{\Tr D:I_{\rm out}\otimes D\preceq K(x)\ \forall x\}.
 \label{u:global}
\end{align}
Here $C$ is the Choi measure on output times input, with the unnormalized entangled-vector convention. Projecting the report into the hull decreases loss. The trace constraint implements a deterministic operation. To prove equality, allow the right side of the trace constraint to vary over positive definite matrices. The minimum is convex, finite and attained by weak compactness at bounded trace. Its supporting linear functional at the identity is exact there by homogeneity. Applying the supporting inequality to a single atom, with an arbitrarily small full-rank addition, gives the dual constraint. The same compactness and finite-dimensional convex hull argument gives finite reports for an optimum. Formula~\eqref{u:global} is a characterization, with no general efficiency guarantee.

The local results below change the error criterion. Exact agreement and calibration constrain an instrument on a neighborhood. A different experiment minimizes a worst-case error on shrinking balls. Neither condition is implicit in a Bayes average.

\section{Exact response at a symmetry point}\label{u:local}
Let $F_l(h)=F_l(0)+h^TH_lh+o(\|h\|^2)$ with real symmetric $H_l$ equal to one half of the Hessian. Fix $n$ and all $m_j$. Require $\LL(0)=0$, $Y=F(0)$ almost surely at zero and $\E_hY=F(h)+o(\|h\|^2)$ with finite second moments near zero. The same instrument must work at every sufficiently small radius. Define
\begin{align}
 Q&=\lim_{r\downarrow0}\frac{\int\LL(r\omega)\dd\mu}{nr^2},\nonumber\\
 N&=\lim_{r\downarrow0}\frac n{r^2}\int\E_{r\omega}\|Y-F(r\omega)\|^2\dd\mu .
 \label{eq:cal}
\end{align}
We use $N$ for a scalar cost and $N(u)$ for the nonlinear term. The actual state response $B$ is the stack of the real maps
\begin{equation}
 h\mapsto\sqrt{m_j/n}\ E_j(0)^T(\partial_h R_j)(0)y_j(0).
 \label{u:B}
\end{equation}
For $T\succeq0$ let $\mathcal C_T(H)$ be the minimum of
\begin{align}
 &d^{-1}\Tr\int\|x\|^2 M_x(\dd x),\qquad M_x\ge0,\nonumber\\
 &\int M_x=T,\qquad \int x_l M_x=H_l .
 \label{u:moment}
\end{align}
The measure is real matrix valued. An infeasible problem has value $+\infty$.

\thm{1}{Attainable state and readout errors}
For prescribed $B$, finite upper bounds on $(Q,N)$ are attainable exactly when $B^TB\preceq I$ and they dominate the pair
\begin{equation}
 \boxed{\left(\frac{\|B-G\|_F^2}{d},\quad
 \mathcal C_{I-B^TB}(H)\right).}
 \label{u:pair}
\end{equation}
Both coordinates are attained together whenever finite. For a contraction $B$, the moment problem is feasible if and only if every $H_l$ annihilates $\ker(I-B^TB)$.

\pff Dilate the instrument isometrically, recording the report in the environment. Purity of every marginal at zero forces the center vector to be $\Omega\otimes e_0$ with $\Omega$ the product of target references and $e_0$ in the zero-shift sector of the pointer. The normalized symmetric input with one excitation in direction $\omega$ is mapped isometrically to $V\omega$. The dilated input is
\begin{equation}
 \Omega\otimes e_0+\sqrt n r V\omega+O(r^2).
\end{equation}
Let $W$ embed the direct sum of output perpendicular spaces as normalized symmetric single excitations in the corresponding groups, with environment $e_0$. Direct differentiation gives $B=\operatorname{Re}W^\dagger V$. Thus $B$ is contractive. Rotate each output target back to its reference. In the rotated coordinates the first variation divided by $\sqrt n$ is $V\omega-WG\omega$. The reference excitation count vanishes on the vacuum and equals one on the range of $W$. Its expectation divided by $nr^2$ is therefore at least $\|(B-G)\omega\|^2+o(1)$.

Write $x=n(Y-F(0))$. Every nonzero pointer event kills the center and the range of $W$. Compress its spectral measure to $V$ and take real parts. Its total away from zero is at most $I-B^TB$ by orthogonal projection. Add the missing mass at zero. The mean constraint gives exactly the first moments in Eq.~\eqref{u:moment} by polarization. The leading mean squared error gives its objective since $F(h)-F(0)=O(r^2)$. The expansions hold in the second-moment form domain. Indeed finitely many input vectors in a neighborhood span the finite signal space, and by hypothesis each has finite second moment. Averaging uses $\int\omega\omega^T\dd\mu=I/d$.

Conversely write the measure as a density $M'(x)$ against its trace measure $\tau$. In an environment orthogonal to $e_0$ form the map $D:v\mapsto M'(x)^{1/2}v$ into $L^2(\tau)$. Take
\begin{equation}
 Vv=WBv+\Omega\otimes Dv,\qquad D^\dagger D=I-B^TB .
\end{equation}
It is isometric and perpendicular to the center. Use the multiplication pointer on this summand. Map remaining input sectors to the vacuum with fresh orthogonal flags reporting $F(0)$. Both lower bounds are equalities. Positivity forces each moment to vanish on the kernel of $T$. On its support, a random choice among spectral measurements of $T^{-1/2}H_l T^{-1/2}$ with inverse probability weighting, conjugated by $T^{1/2}$, proves sufficiency. Tightness of trace measures at bounded cost, uniform integrability of first moments and lower semicontinuity give a minimum.

One can retain the same moments and cost with finitely many outcomes. If $\Tr T>0$, normalize $\tau$ to a probability and take the barycenter of the finite list of entries of
\begin{equation*}
 \big(M'(x),\ (x_l M'(x))_l,\ \|x\|^2\Tr M'(x)\big).
\end{equation*}
All entries are integrable. This barycenter lies in the convex hull of the values on a full-measure set. Indeed, separation puts it in the closed convex hull. At a relative boundary point, a supporting functional is constant almost surely, so one can restrict to that hyperplane and repeat in lower dimension. The relative interior of the closure lies in the convex hull. A finite convex combination now suffices. Restore the mass $\Tr T$ and split the positive matrices into rank-one terms. If $T=0$, the zero measure suffices.

In these coordinates let $V_s$ be the silent part of the input isometry and $P$ its pointer rows, allowing a zero report on some rows. Realify the spaces and write $B=W^TV_s$. The rows of $V_s-WB$ have Gram matrix $I-B^TB-P^TP$. Appending them at report zero completes the measure without changing either moment cost or calibration. Conversely $V_s=WB$ realizes the lower state cost, since the pointer rows return the reference. This is the finite-dimensional equivalence checked in the supplement. \qd

\subsection{A scalar, several observables and a plane}
For a feasible tuple put $\widehat H_l=T^{\dagger/2}H_lT^{\dagger/2}$ on the support of $T$, with $\dagger$ denoting the Moore--Penrose inverse on positive matrices. Then
\begin{equation}
 \mathcal C_T(H)\ \ge\ \frac1d\sum_l\Tr H_lT^\dagger H_l .
 \label{u:scalar}
\end{equation}
Equality holds for a scalar and precisely for commuting $\widehat H_l$ for a tuple. Normalize the measure by $T^{\dagger/2}$ on both sides. The excess is the trace weighted by $T/d$ of the sum of the positive forms $\int (x_l I-\widehat H_l)\widehat M_x(\dd x)(x_l I-\widehat H_l)$. Equality forces a common eigenbasis, which also suffices.

For $d=2$ let $\sigma=(Z,X)$ be the real Pauli pair. Here $Z$ denotes the diagonal Pauli matrix, distinct from the chart $Z(u)$. Write
\begin{align}
 T&=t(I+w\cdot\sigma)>0,\qquad H_l=\alpha_l I+V_{l:}\cdot\sigma,\nonumber\\
 \mathcal C_T(H)&=\frac1t\left(\|\alpha\|^2+
 \frac{\|V-\alpha w^T\|_*^2}{1-|w|^2}\right).
 \label{u:plane}
\end{align}
The star denotes the sum of singular values. To prove this formula write $M_x=t(I+v\cdot\sigma)\dd p$ with a probability law $p$, $|v|\le1$. Then $\E v=w$, $\E x=\alpha/t$ and $t\,\E[(x-\alpha/t)(v-w)^T]=V-\alpha w^T$. The nuclear norm and Cauchy--Schwarz give the lower bound. Write the latter matrix as $\sum_i s_i u_i l_i^T$, and $s=\sum_i s_i$. Choose $i$ with probability $s_i/s$. Choose one of the two endpoints $v=w+z l_i$ of the unit disk chord with probabilities making $\E[z\mid i]=0$. If the two signed distances are $a>0>b$, the probability of $a$ is $-b/(a-b)$. The chord equation gives $ab=-(1-|w|^2)$, so $\E[z^2\mid i]=1-|w|^2$. Report
\begin{equation}
 x=\frac{\alpha}{t}+\frac{s z u_i}{t(1-|w|^2)} .
\end{equation}
These at most four outcomes meet both moments and the cost. If $s=0$ a constant suffices. Singular $T$ reduces to a scalar support or the zero space.

\subsection{The cost of sharing one input}
At weight $\eta>0$ define the minimum
\begin{equation}
 P_\eta(G,H)=\min_{B^TB\preceq I}
 \left\{\frac{\|B-G\|_F^2}{d}+\eta\mathcal C_{I-B^TB}(H)\right\}.
 \label{u:obj}
\end{equation}
Compactness and the same moment argument give existence. State alone costs $Q_0=d^{-1}\sum_i(g_i-1)_+^2$, attained by clipping singular values $g_i$ of $G$ at one to give $B_0$. Readout alone costs $\mathcal C_I(H)$. For a scalar the program is convex. Replace $d\mathcal C$ by the minimum $\Tr W$ subject to
\begin{equation}
 \begin{pmatrix} I&B&0\\B^T&I&H\\0&H&W\end{pmatrix}\succeq0 .
 \label{u:sdp}
\end{equation}
This follows by the generalized Schur complement including the range condition. For any real $Z_0$, a lower bound on $dP_\eta$ is the unrestricted minimum over $X_0$ of
\begin{align}
 \|X_0-G\|_F^2+2\sqrt\eta\Tr H Z_0
 -\Tr Z_0^T(I-X_0^TX_0)Z_0 .
 \label{u:dual}
\end{align}
Indeed maximizing the last two terms over $Z_0$ at a contraction gives the readout term. The unrestricted minimizer is $X_*=G(I+Z_0Z_0^T)^{-1}$. For an interior trial $B$ take $Z_0=\sqrt\eta(I-B^TB)^{-1}H$. The gap divided by $d$ is $\|(B-X_*)(I+Z_0Z_0^T)^{1/2}\|_F^2/d$.

For several reports the same type of certificate works whenever $T=I-B^TB>0$ and $c(T)=\mathcal C_T(H)$ is differentiable. This function is convex by mixing measures and decreases in the positive order by adding a zero outcome. Set $P=-d\nabla_T c\succeq0$ in the trace inner product. The supporting plane of $c$ at $T$ bounds the objective at any competing response from below by a quadratic. Its unconstrained minimizer is $X_*=G(I+\eta P)^{-1}$. Consequently a valid upper bound on the objective gap is
\begin{equation}
 \frac1d\|(B-X_*)(I+\eta P)^{1/2}\|_F^2 .
 \label{u:multigap}
\end{equation}
A supporting subgradient gives the same conclusion when available. In two dimensions one can compute $P$ directly from Eq.~\eqref{u:plane}.

If $H^2$ commutes with $G^TG$, choose common input eigenvectors and align the output by singular vectors. The objective is invariant under simultaneous input and output sign changes because the trace cost depends on $H^2$. Convex averaging makes $B$ diagonal in these bases. Extra zero rows can be adjoined or removed without gain. With $h_i^2$ the eigenvalues of $H^2$, minimize each
\begin{equation}
 (g_i-s_i)^2+\eta h_i^2/(1-s_i^2),\quad 0\le s_i\le1,
\end{equation}
with the zero numerator term omitted. An interior optimum satisfies $(g_i-s_i)(1-s_i^2)^2=\eta h_i^2s_i$.

\subsection{An exact flux curve}
Use the plane in Eq.~\eqref{eq:basis} and the initial flux multiplied by $2\sqrt{76}$. Then $H=-X$, $H^2=I$ and at $m=n$, the target $G$ embeds the plane isometrically. Projecting $B$ onto that image can only reduce the state error and increase $I-B^TB$ in the positive order. The added mass may report zero. We may therefore set $G=I$ in aligned frames. For finite cost, $T=I-B^TB$ must be positive definite since $H$ is invertible. Put $s=\Tr B/2$. The projection of $B$ onto scalar matrices gives
\begin{align}
 Q&\ge (1-s)^2,\qquad
 N\ge \tfrac12\Tr T^{-1}\ge \frac{2}{\Tr T}
 \ge \frac{1}{1-s^2}.
\end{align}
The middle inequality is the harmonic--arithmetic mean inequality for the two eigenvalues. The last uses $\|B\|_F^2\ge 2s^2$. Both bounds are attained at $B=sI$. With $Q\le\epsilon\le1$ the smallest allowed $s$ is $1-\sqrt\epsilon$. Hence
\begin{equation}
 \boxed{\min_{Q\le\epsilon}N=\frac1{2\sqrt\epsilon-\epsilon}},
 \qquad 0<\epsilon\le1 .
 \label{u:tgv}
\end{equation}
At zero allowance calibration is impossible. If $m<n$, exact state response $B=G=\sqrt{m/n}\,I$ gives $N=(1-m/n)^{-1}$. In physical units the leading direction-averaged flux error is $r^2/[304(n-m)]$. The variance increases because runs with a nonzero report become rare while their amplitude must grow to keep the mean calibrated.

A simple competing strategy measures all copies with probability $p$, returning reference registers in that branch, and otherwise passes the input through. To retain calibration multiply the readout shift by $1/p$. This gives $Q=p$ and $N=1/p$. Thus the optimal instrument improves the small-allowance divergence from $1/\epsilon$ for that random choice to $1/(2\sqrt\epsilon)$. This comparison concerns a specific random strategy.

For $m=n=1$ the same construction admits a finite-radius check. Put $c=1-s^2$. The isometry takes a tangent basis vector to $s\ket i e_0+\sqrt c\ket0 e_i$. Measurement on the two tangent flags in the $-X$ basis gives shifts $\pm1/c$. The exact mean is $h^THh/(1+r^2)$ and the second moment is $r^2/[c(1+r^2)]$. The exact state loss is
\begin{equation}
 1-\frac{(1+sr^2)^2+c r^2}{(1+r^2)^2}.
\end{equation}
The numerator of the loss over the common denominator is $(1-s)^2r^2+(1-s^2)r^4$. This verifies both coefficients. The mean also displays the finite-radius bias allowed by the local definition.

\subsection{Stability when the instrument changes with radius}\label{u:stability}
One might try to avoid Eq.~\eqref{u:pair} by redesigning the instrument for every tolerance or by admitting a small error at the center. The following statement addresses the attainable error pairs after optimization over $B$. Its proof also specifies the order of limits.

\emph{Stability corollary.}
Keep the one-register spaces, targets and $d$ fixed. Let $r\downarrow0$, $\tau=nr^2\to0$ and $m_j/n\to\lambda_j>0$. The integers may stay fixed. Evaluate the two scaled expressions in Eq.~\eqref{eq:cal} at radius $r$ before taking limits. Allow a different instrument at each $r$. Assume its mean bias is $o(r^2)$ at the center and uniformly on the sphere, and that
\begin{equation}
 \E_0\|Y-F(0)\|^2=O(r^2/n).
\end{equation}
Every finite limit pair of the scaled errors dominates the right side of Eq.~\eqref{u:pair} for some contraction $B$. Conversely every finite lower pair there is achievable along such a sequence. No exact state condition at the center is needed for this statement.

\pff Pass to a subsequence along which both costs are bounded. In a dilation write the input images at $\pm r\omega$ as
\begin{equation}
 v_0\pm\sqrt{\tau}\,V\omega+O(\tau)
\end{equation}
with $v_0$ the center output and $V$ the isometry on the one-excitation space. The product target at $r\omega$ is $O(\sqrt{\tau})$ from its reference $\Omega$, uniformly in direction. At some direction the excitation count is $O(\tau)$, hence the component outside that product target has norm $O(\sqrt{\tau})$. The triangle inequality gives $v_0=\Omega\otimes e+O(\sqrt{\tau})$ with a unit environment vector $e$.

Form $W$ as in Theorem 1 with flag $e$ and set $B_n=\operatorname{Re} W^\dagger V$. Pass to a further subsequence with $B_n\to B$. If $U_\pm$ rotates the output targets back to $\Omega$, then
\begin{align}
 W^\dagger U_\pm(v_0&\pm\sqrt\tau V\omega+O(\tau))=W^\dagger v_0 \nonumber\\
 &{}\pm\sqrt\tau (W^\dagger V-G_n)\omega+O(\tau),
\end{align}
where $G_n$ uses the actual ratios. To check uniformity, use the minimal one-site rotation for each group. Its generator has only vacuum-to-transverse entries, of size $O(r)$. The sum of the generators on a product vacuum or normalized symmetric single excitation has norm $O(\sqrt{\tau})$. Applying it twice on the vacuum costs $O(\tau)$, since on the first three symmetric sectors each creation or annihilation coefficient is at most a constant times $\sqrt{m_j}$. Thus $\|(U_\pm^\dagger-I)W\|=O(\sqrt\tau)$ and the rotated vacuum has the asserted first variation, with $O(\tau)$ Taylor error. These bounds also control the product with $v_0-\Omega\otimes e$. Averaging both signs cancels the center cross term. Projection onto $W$ and then real parts proves the state lower bound.

For readout use the clipped pointer $x=n(Y-F(0))$ from Appendix~\ref{app:robust}. Its compression to $V$ has first moments converging to $H_l$ and second trace moment divided by $d$ no larger than the limiting readout cost up to $o(1)$. Take a weak limit of these real measures. For each fixed $a>0$, the pointer projection $\Pi_a$ on $|x|>a$ satisfies
\begin{equation}
 \|\Pi_a W\|_{\op}=O(\sqrt{\tau}(1+a^{-1})).
\end{equation}
Indeed the center second moment implies $\|\Pi_a v_0\|\le C\sqrt\tau/a$, and $\Omega\otimes e$ approximates $v_0$. The pointer acts only on the flag. Decompose $V=WW^\dagger V+(I-WW^\dagger)V$. The compressed mass outside the ball is bounded by $I-B_n^TB_n+o(1)$ for fixed $a$. Pass to the weak limit on open sets, then send $a\downarrow0$. Its nonzero mass is bounded by $I-B^TB$. Filling with a zero report proves the claim by uniform integrability of first moments and lower semicontinuity.

For attainability use the isometry of Theorem 1 at every size, resetting higher sectors to the product reference with distinct silent flags. The single-excitation probability is $\tau(1+r^2)^{-n}$. Hence its mean shift is $r^2(1+O(\tau))(\omega^TH_l\omega)_l$ and the readout limit is unchanged. On the vacuum and single-excitation sectors the rotated amplitudes above have the stated leading occupation. In more detail, the vacuum contributes $\tau\|G_n\omega\|^2+o(\tau)$, the excited component contributes $\tau\|B\omega\|^2+o(\tau)$, and their cross term is $-2\tau\langle B\omega,G_n\omega\rangle+o(\tau)$. This follows by summing the one-site rotated projectors. The remaining orthogonal flags carry vacuum outputs of total weight $O(\tau)$ with loss $O(\tau)$ each. \qd

This result allows a small reference error while preserving the leading tradeoff. It requires calibration at two radii, zero and $r$. A known-radius estimator with unrestricted bias and an unrestricted central error can behave differently.

\section{Retaining a trajectory and reporting a regular observable}\label{u:regularsec}
Exact reference reproduction is a substantive condition. We now remove it and allow a general real parameter plane and a $C^2$ record with $L_c=DF(0)$. Fix all dimensions, take $m_j/n\to\lambda_j>0$ and require uniform accuracy on $\|h\|\le r_n=\log(n)/\sqrt n$. We seek constant upper bounds up to a uniform $o(1)I$ on
\begin{align}
 D_j(h),\qquad W_n(h)=4n\E_h[(Y-F(h))(Y-F(h))^T].
\end{align}
The classical mean square includes bias. Let $A=\operatorname{col}(G,L_c)$ and $J=\operatorname{col}(I,0)$, with the first block indexing the quantum coordinates.

\thm{2}{Regular joint limit}
Constant caps $D_j^*,W^*$ are attainable if and only if real symmetric matrices $V,U$ exist with
\begin{align}
 V&\succeq AA^T,\qquad
 \begin{pmatrix}V&J\\J^T&U\end{pmatrix}\succeq0,\nonumber\\
 4D_j^*&\succeq[V_{qq}+U-2I]_{jj},\qquad W^*\succeq V_{cc}.
 \label{u:regular}
\end{align}
Here $q,c$ index the quantum positions and classical reports. There is a momentum block only for the former.

\pff Freeze the frames at a given parameter. For each column $e$ of $E_j$ put
\begin{align}
 A_e&=m_j^{-1/2}\sum_{l=1}^{m_j}(\ket{y_j}\bra e)_l,\nonumber\\
 Q_e&=A_e+A_e^\dagger,\qquad P_e=i(A_e^\dagger-A_e).
\end{align}
Use the joint output realization with a commuting pointer, truncating the report if necessary. In fact finite second moments on a spanning set suffice for differentiating the mean. Take $V,U$ to be the real symmetrized covariances of $(Q,2\sqrt nY)$ and $P$. Set
\begin{align}
 B_jv&=E_j^T(\partial_v R_j)y_j,\quad B_q=\operatorname{col}_j\sqrt{m_j/n}B_j,\nonumber\\
 B'&=\operatorname{col}(B_q,D_h\E_hY),\qquad C'=\operatorname{col}(C,0),\nonumber\\
 C&=\diag_j[(y_j^TR_jy_j)I-E_j^T R_j E_j].
\end{align}
At finite $n$ one has
\begin{align}
 V&\succeq B'B'^T,\quad
 \begin{pmatrix}V&C'\\(C')^T&U\end{pmatrix}\succeq0,\nonumber\\
 4D_j&\succeq[V_{qq}+U-2C]_{jj},\quad W_n\succeq V_{cc}.
 \label{s:lmi}
\end{align}
A purified output has derivative of norm at most $\sqrt n\|v\|$ since $z$ is real, unit and contractive in derivative. Differentiating the mean of a frozen combination with coefficients $b$ gives $2\sqrt n\, b^TB'v$, bounded by $2\sqrt{n b^TVb}\|v\|$. The commutator expectation between the two lists is $2i C'$. Robertson's inequality for every pair of real combinations gives the block constraint. For every unit $e$ in a group, $A_e^\dagger A_e\preceq\sum_l(\pp e)_l$ by Cauchy--Schwarz. Combining with $Q_e^2+P_e^2=4A_e^\dagger A_e+2[A_e,A_e^\dagger]$ gives the occupation inequality.

Average over the ball. Bounded caps imply that $R_j-y_jy_j^T$ and $\E_hY-F(h)$ are uniformly $O(n^{-1/2})$ by fidelity and the bias bound. Integrating their derivatives by parts costs a boundary-to-volume ratio $d/r_n$ and bounded frame derivatives. Thus $\overline{B'}\to A$ and $\overline{C'}\to J$. The covariances have bounded average trace. Convexity and passage to a subsequence prove necessity, including the trace lower bound with only a total loss cap.

For sufficiency first take $V>0$. Send symmetric occupation vectors around the input reference into oscillator number states. The input is locally coherent with position mean $2\sqrt n h$ to leading order and vacuum covariance $I$. Append vacuum modes. For the full position list and an auxiliary full momentum list set
\begin{align}
 L_0&=[A,(V-AA^T)^{1/2}],\nonumber\\
 Q'&=L_0Q,\qquad P'=V^{-1}L_0P .
 \label{s:construction}
\end{align}
The rows of $V^{-1/2}L_0$ are orthonormal. A passive rotation followed by the position squeeze $V^{1/2}$ and inverse momentum squeeze realizes these canonical coordinates. Homodyne the classical positions and report $F(0)+Q'_c/(2\sqrt n)$. Decode the quantum modes into their groups around $y_j(0)$. The ideal centered occupation blocks are $[V_{qq}+(V^{-1})_{qq}-2I]_{jj}/4$. The Schur complement gives $U\succeq(V^{-1})_{qq}$. The discarded measurement outcome cannot change unconditional occupations. The same moment bounds as for decoding in Appendix~\ref{sa:osc} apply to a measured position and its square, which grow at most as the square root and first power of total number in the corresponding norm bounds. In fixed dimension the input norm error is $O(\log n/\sqrt n)$ and all required moment factors grow at most polylogarithmically. Taylor remainders after rescaling are $O(\sqrt n r_n^2)=o(1)$.

For the actual population ratios use $A_n$ in place of $A$ and add $o(1)I$ to $V$ to maintain feasibility. For singular $V$, replace it first by $V+\delta I$. The inverse compressed to the quantum block stays below $U$ by the block constraint. Take a diagonal sequence $\delta\downarrow0$ after the fixed-$\delta$ estimates. \qd

\subsection{Two sharp consequences}
With no readout the constraint reduces to
\begin{align}
 V\succeq M,\quad V>0,\quad
 4D_j^*\succeq[V+V^{-1}-2I]_{jj}.
 \label{s:cone}
\end{align}
A positive excess in a diagonal block can be added by classical centered displacements. Define
\begin{equation}
 \ph(x)=\begin{cases}(x-1)^2/(4x),&x>1,\\0,&0\le x\le1.\end{cases}
 \label{s:phi}
\end{equation}
In an eigenbasis of $M$, $(V^{-1})_{ii}\ge1/V_{ii}$, so $V=\max(I,M)$ minimizes the trace. This gives
\begin{equation}
 \lim_{n\to\infty}\RR_n(r_n)=
 \Tr\ph\left(\sum_j\lambda_j J_j^TJ_j\right).
 \label{s:key}
\end{equation}
Two times can amplify the same direction past threshold even when each separately lies below it. The cost in Eq.~\eqref{s:key} is an unscaled local minimax occupation. In Eq.~\eqref{u:pair} exact reproduction at the reference gives a coefficient multiplying $nr^2$.

Now require the best classical precision $W^*=L_cL_c^T$. Let $P_L$ project onto the row space of $L_c$. The minimum limiting summed occupation is
\begin{equation}
 \frac{\|GP_L\|_F^2}{4}+
 \Tr\ph\big(G(I-P_L)G^T\big).
 \label{u:optimalregular}
\end{equation}
Discard redundant classical rows and whiten the remaining ones. Write $L$ for the transformed derivative, so $LL^T=I$, and put $P=GL^T$. The classical block of $V-AA^T$ vanishes at the stated precision. Testing on $(a,tc)$ for every real $t$ forces the cross block to vanish as well, giving $V_{qc}=P$ in these coordinates. The Schur complement of $V_{cc}$ in $V$ is $V_0=V_{qq}-GP_LG^T\succeq G(I-P_L)G^T$. For quantum position and momentum tests $a,b$ and classical test $c$, the second block inequality in Eq.~\eqref{u:regular} becomes
\begin{equation*}
 a^TV_0a+2a^Tb+b^TUb+\|P^Ta+c\|^2\ge0 .
\end{equation*}
Taking $c=-P^Ta$ eliminates the last square exactly. The reduced inequality implies $V_0>0$ and $U\succeq V_0^{-1}$. In an eigenbasis of the residual Gram matrix, each diagonal variance $v$ with lower bound $m$ thus contributes at least $(v+1/v-2)/4$. The minimum is at $v=\max(1,m)$, attained simultaneously by a diagonal $V_0$ and its inverse. Adding the trace of $GP_LG^T/4$ gives Eq.~\eqref{u:optimalregular}. The directions fully measured pay the cost of estimation followed by preparation. The remaining directions retain the coherent optimum. For exchange-odd Taylor--Green inputs $L_c=0$. A constant report already meets the first-order limit there, explaining why a calibration condition was essential in Theorem 1.

\section{The cost of sharing the input across scales}\label{u:spatial}
We return to the exact-center experiment. The scalar $H$ is now the coefficient of a physical observable. Define the two excesses
\begin{align}
 R_\eta(G,H)&=P_\eta(G,H)-\eta\Tr H^2/d,\nonumber\\
 \Delta_\eta(G,H)&=R_\eta(G,H)-Q_0(G).
 \label{u:delta}
\end{align}
The second is the extra cost over two separate experiments, each allowed the full input. These quantities isolate competition even when the scalar measurement alone is very costly.

\subsection{A matrix reduction}
For a strict contraction let $W_B=(I-BB^T)^{-1}$. Resolving the inverse in Eq.~\eqref{u:scalar} gives
\begin{equation}
 R_\eta=\inf_{\|B\|_{\op}<1}
 \frac{\|B-G\|_F^2+\eta\|W_B^{1/2}BH\|_F^2}{d}.
 \label{u:ren}
\end{equation}
Boundary points of finite cost follow by shrinking $B$. In particular $0\le R_\eta\le\|G\|_F^2/d$. Projection onto the contraction ball gives $\|B-G\|_F^2\ge d Q_0+\|B-B_0\|_F^2$. Dropping $W_B$ to $I$ and minimizing the two remaining squares yields
\begin{equation}
 \Delta_\eta\ge
 \frac{\eta\|B_0 H\|_F^2}{d(1+\eta\|H\|_{\op}^2)} .
 \label{u:strict}
\end{equation}

\emph{Low-rank stability after subtracting scalar cost.}
Suppose $\|G\|_{\op},\|H_s\|_{\op}$ are uniformly bounded and
\begin{align}
 H&=H_s+L+E,\qquad L=PLP,\nonumber\\
 \operatorname{rank}P&=o(d),\qquad \|E\|_F=o(\sqrt d)
 \label{u:rank}
\end{align}
with symmetric summands and an orthogonal projector $P$. Then
\begin{equation}
 R_\eta(G,H)-R_\eta(G,H_s)=o(1)
 \label{u:remove}
\end{equation}
without any bound on the size of $L$.

\pff We give a finite bound. Choose a basis in which $P$ is diagonal, write $K_0=I-P$, $\rho=\operatorname{rank}P/d$ and $e=\|E\|_F^2/d$. Let $C$ bound both $\|G\|_{\op}^2$ and $\|H_s\|_{\op}^2$. For $0<\delta<1$ we claim
\begin{align*}
 &|R_\eta(G,H)-R_\eta(G,H_s)|\\
 &\qquad\le C(\delta+\rho)+2\eta(e+2C\rho)/\delta .
\end{align*}
To see this, for a source matrix $F$ bound each column cost by a scalar $z_j$ satisfying, for every output vector $u$,
\begin{equation*}
 2b^T F_{:j}+\|b\|^2\le z_j+\|u\|^2,\qquad b=B^Tu .
\end{equation*}
For strict contractions the least $z_j$ is the squared norm of column $j$ of $W_B^{1/2}BF$, by completing the square at $u=W_BBF_{:j}$. Allowing all contractions under these tests gives the same infimum. Indeed $z_j\ge0$ and shrinking $B$ preserves each inequality by convexity.

Transfer the candidate to a target $F'$ with $B'=(1-\delta)BK_0$. In the forward direction take $(F,F',J)=(H_s,H,I)$, and in reverse take $(H,H_s,K_0)$. Set $A=K_0F'-FJ$. Since $K_0L=LK_0=0$, we have
\begin{align*}
 A&=-PH_s+K_0E &&\text{(forward)},\\
 A&=H_sP-PH_s-EK_0 &&\text{(reverse)} .
\end{align*}
In both cases $\|A\|_F^2/d\le 2(e+2C\rho)$, using orthogonality of the two off-diagonal blocks of the commutator. The source tests remain true for $FJ$, since discarded columns are replaced by zero. With $\alpha=1-\delta$ use
\begin{equation*}
 2\alpha b^TA_{:j}+\alpha^2\|b\|^2
 \le\alpha\|b\|^2+\|A_{:j}\|^2/\delta .
\end{equation*}
Thus $z_j+\|A_{:j}\|^2/\delta$ passes the target test. For the state term, shrinking a kept column increases its squared loss by at most $\delta C$ by convexity, and dropping a column costs at most $C$. Summing and taking the two infima proves the bound. Send $d\to\infty$ and then $\delta\downarrow0$. \qd

\subsection{A flux interface on a smooth Euler interval}
Take $\Lambda=\sqrt{\Rey}$, $K/\Lambda\to\infty$ and the exchange-odd input annulus $c_-\le|k|/\Lambda\le c_+$. Its dimension is $d\sim V_\A\Lambda^3$, where $V_\A$ is the Euclidean volume of the scaled annulus. Use fixed times including possibly zero on a common interval where the Euler solution is smooth. Copy ratios are fixed. In this subsection the small-radius limit is always taken first. The threshold $\kappa_0\Lambda$ is in the annulus. For the two-sided growth estimate at positive times take a sufficiently wide annulus as in Appendix~\ref{sec:high}.

Write $q_t$ for the transported wave vector and $B_t$ for the viscous transverse amplitude in Eq.~\eqref{eq:ray}. The latter is a property of the flow and is distinct from the chosen instrument response $B$. With $S_t$ the symmetric velocity gradient along the Euler trajectory, put
\begin{align}
 G_{\rm ray}&=\operatorname{col}_j\sqrt{\lambda_j} B_{t_j},\nonumber\\
 H_{\rm str}&=-\tfrac12{\bf1}_{|q_t|>\kappa_0}B_t^TS_t B_t .
 \label{u:blocks}
\end{align}
Expectations over $x,\xi$ below use normalized position and uniform volume in the annulus. Each local problem has input dimension two, so the trace in its cost is divided by two.

\thm{3}{Separation of sharp and smooth flux}
For the high-pass flux at time $t$ with transition half-width $\Delta=o(\Lambda)$ as in Appendix~\ref{sec:high}, put $\sigma^2=\Tr H_\Pi^2/d$. At any fixed weight $\eta>0$,
\begin{align}
 \sigma^2&=\Theta\big(\Lambda/(1+\Delta)\big),\nonumber\\
 P_\eta(G,H_\Pi)-\eta\sigma^2
 &\longrightarrow \E_{x,\xi}R_\eta(G_{\rm ray},H_{\rm str}),\nonumber\\
 \Delta_\eta(G,H_\Pi/\sigma)&\longrightarrow0 .
 \label{u:sharp}
\end{align}
In particular a sequence of single instruments attains both separate minima up to $o(1)$ for the normalized flux. For a smooth profile fixed in $k/\Lambda$, replace $H_{\rm str}$ by $A_\Pi$ of Eq.~\eqref{eq:symb} in the second line. If its normalized mean square has a positive limit and at least one velocity group has positive weight, the normalized sharing penalty has a strictly positive limit. The same smooth formula with $A_E$ or $A_D$ applies to high-pass energy or total dissipation.

\pff The quadratic flux operator is, up to a negligible error, the pullback of
\begin{equation}
 \tfrac14 P_K\big([u\cdot\nabla,W]-WA-A^TW\big)P_K ,
 \label{u:operator}
\end{equation}
where $P_K$ is the Galerkin projector and $A=\nabla u$. Its squared size follows from counting shifts across the boundary, with the pullback and symmetry estimates in Appendices~\ref{sec:high} and \ref{app:bounds}. The two strain terms are bounded. Truncate the reference in the commutator to shifts $|p|\le\Lambda^\alpha$ for some $0<\alpha<1$. Nonzero entries then have both wave numbers within $\Delta+\Lambda^\alpha$ of the interface. Their span has dimension $O(\Lambda^2(1+\Delta+\Lambda^\alpha))=o(d)$, and pullback and compression cannot increase rank. The omitted tail is $o(1)$ in operator norm. A shift costs at most $C(\Lambda+|p|)|\hat u_p|$ since a nonzero difference requires one endpoint below the upper edge of the transition. Smoothness supplies arbitrary inverse powers in the tail. Equation~\eqref{u:remove} now removes the commutator from the excess $R_\eta$. For $H_\Pi/\sigma$ it removes the same part while the bounded terms tend to zero. This proves the last line without a phase-space approximation.

For the bounded part, the common block approximation of Appendix~\ref{app:ray} applies also to $G^TG$. This follows by inserting the identity between the forward and adjoint evolutions and using Eq.~\eqref{s:J}. Its radial projection has bounded rank and its scalar prefactor tends to unity. The sharp strain weight can first be rounded over a relative width $\delta'$ at squared normalized Frobenius cost $O(\delta')+o(1)$ by layer rank. Its symbol is then the rounded version of $H_{\rm str}$. For a smooth flux the commutator contributes the additional derivative of the weight in Eq.~\eqref{eq:symb}.

For completeness, $R_\eta$ depends on $G$ only through $G^TG$. Rotate the output, append zero rows if necessary and project away unused rows, which decreases both costs in Eq.~\eqref{u:obj}. One may therefore replace $G$ by $\sqrt{G^TG}$. Normalized Frobenius approximation transfers to this square root by uniform polynomial approximation on a bounded interval. For bounded inputs the preceding comparison with $P=0$ controls changes in $H$ uniformly in dimension. Changes in $G$ are controlled directly by the triangle inequality for the square root of Eq.~\eqref{u:ren}. Joint direct sums give dimension-weighted averages by simultaneous block sign averaging in Eq.~\eqref{u:sdp}. Applying these facts to the common blocks, then removing the regularizations, proves the limits. For smooth weights $\sigma^2$ converges to $\E\Tr A_\Pi^2/2$. The transverse evolution is invertible between its two planes on the compact annulus. The minimum singular value of the clipped ray map is bounded below, so Eq.~\eqref{u:strict} on the limiting blocks gives strict positivity. \qd

\subsection{A power law for the remaining penalty}
A sharper conclusion is available at the initial instant. Retain $m=n$ initial registers, hence $G=I$. For a sharp cut let $C=\pi\sqrt3\,\kappa_0^4/(128 V_\A)$, so $\sigma^2/\Lambda\to C$ by Eq.~\eqref{eq:const}. Let $S(x)=\sym\nabla u_*(x)$, and let $S_\xi$ be its compression to $\xi^\perp$. Define
\begin{equation}
 M_{4/3}=\E_{x,\xi}\frac12\Tr
 \left|-\tfrac12 {\bf1}_{|\xi|>\kappa_0}S_\xi(x)\right|^{4/3}.
\end{equation}

\thm{4}{Initial sharing exponent}
For the Taylor--Green initial field and $c_-<\kappa_0<c_+$,
\begin{equation}
 \lim_{\Lambda\to\infty}\Lambda^{2/3}
 \Delta_\eta(I,H_\Pi/\sigma)=
 \frac{3\eta^{2/3}}{4^{2/3}C^{2/3}}\, M_{4/3}>0 .
 \label{u:power}
\end{equation}
It holds on the odd annulus and, for the quadratic coefficient alone, on the full solenoidal annulus. The decay is $\Rey^{-1/3}$.

\pff The scalar mode formula makes the excess the normalized trace of $f(\eta H_\Pi^2/\sigma^2)$, with
\begin{equation}
 f(x)=\inf_{0\le s<1}\{(1-s)^2+xs^2/(1-s^2)\},
 \qquad f(0)=0
\end{equation}
where at zero the infimum is understood. This monotone function lies in $[0,1]$. A uniform bound follows by putting $x=4u^3$. For $0\le u\le1$,
\begin{equation}
 3u^2-4u^3\le f(4u^3)\le 3u^2 .
 \label{u:sandwich}
\end{equation}
Indeed, for $a=1-s>0$ one has $s^2/(1-s^2)=1/[a(2-a)]-1\ge 1/(2a)-1$. The lower bound follows from
\begin{equation*}
 a^2+2u^3/a-3u^2=(a-u)^2(a+2u)/a .
\end{equation*}
For $u>0$ take $s=1-u$ in the objective and use $2(1-u)^2\le 2-u$. The value at zero follows by taking $s\uparrow1$.

At zero time only eight velocity shifts occur. The commutator has rank $O(\Lambda^2)$ and the remaining smooth-test terms vanish for sufficiently large $\Lambda$ by finite Fourier support. Let $r$ be the rank of the difference between the full and strain matrices. Order the two lists of singular values $a_i,b_i$ decreasingly. The min--max characterization, restricted to the kernel of the difference at a cost of at most $r$ dimensions, gives $a_{i+r}\le b_i$ and $b_{i+r}\le a_i$ for $i\le d-r$. Applying the increasing function $s\mapsto f(\eta s^2/\sigma^2)$ preserves these inequalities. In either sum the first $r$ terms contribute at most $r$, so the normalized trace changes by at most $r/d=O(\Lambda^{-1})$.

For each eigenvalue $h$ of the remaining bounded strain operator put $u=(\eta h^2/(4\sigma^2))^{1/3}$. Equation~\eqref{u:sandwich} bounds the error in replacing $f$ by $3u^2$ by $\eta h^2/\sigma^2$, uniformly even at zero. Both the normalized trace error and the interlacing error are therefore $O(\Lambda^{-1})$. After multiplication by $\Lambda^{2/3}$ they vanish, while the coefficient of $|h|^{4/3}$ tends to $3(\eta/(4C))^{2/3}$. The common block argument yields the normalized $4/3$ moment above. It is positive because the compression of strain is nonzero on an open set above the cutoff. This proves Eq.~\eqref{u:power}. On the full annulus the linear flux variation is zero at the initial instant for sufficiently large $\Lambda$ by Fourier support. Reality doubles the representative blocks without changing their normalized average. \qd

The large sharp-interface cost and the small normalized sharing penalty describe different quantities. The first counts squared responses across the interface. The second is bounded per direction. A thin set of directions can dominate the first while making a vanishing contribution to the second. The power law concerns the initial wave-number limit, with no extrapolation to a dissipation maximum.

\section{Tests of the joint theory}\label{u:tests}
\begin{figure*}[t]
 \centering\includegraphics[width=.975\textwidth]{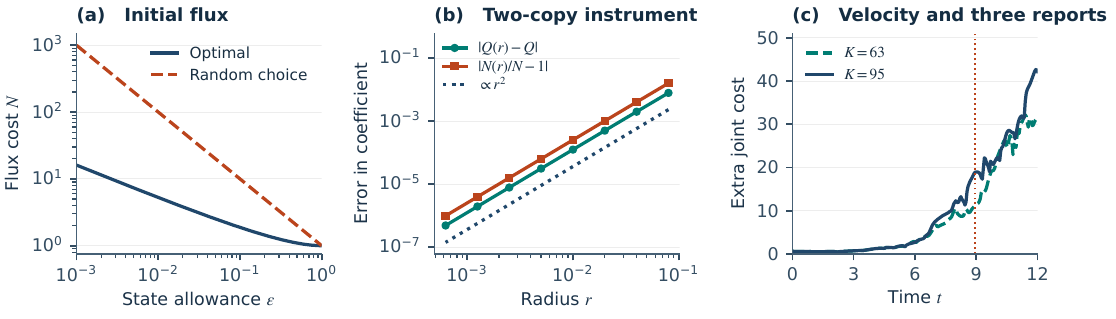}
 \caption{A velocity output and a classical record from the same input. (a) Exact normalized flux curve from Eq.~\eqref{u:tgv} and a random choice between keeping and measuring all copies. (b) Direct two-copy calculation at $s=0.7$. The coefficient errors decrease quadratically with radius. (c) Extra cost of jointly retaining a velocity group and reporting three balanced observables at the same time for Taylor--Green evolution at $\Rey=1600$. The dotted line indicates the sampled dissipation peak for $K=95$. The growth is sensitive to resolution.}
 \label{u:figjoint}
\end{figure*}
\subsection{Direct test of a quantum instrument}
We implement the isometry of Theorem 1 as a matrix on the six-dimensional symmetric subspace of two qutrits. For the initial normalized flux, two output qutrits and a flag of dimension six suffice. An input symmetric tangent $\ket{i_{\rm s}}$ maps to
\begin{equation}
 s\ket{i_{\rm s}}\ket{e_0}+
 \sqrt{1-s^2}\ket{00}\ket{e_i}.
\end{equation}
The three double excitations return the reference with distinct unused flags. Measure the two tangent flags in the eigenbasis of $-X$, with reports $\pm[2(1-s^2)]^{-1}$, and return zero otherwise. The exact mean is $h^THh/(1+r^2)^2$. For an analytic check let $Q_r,N_r$ denote the two expressions in Eq.~\eqref{eq:cal} before taking limits. With $u=r^2$ and $c=1-s^2>0$, tracing out one qutrit and averaging over the circle gives
\begin{align*}
 Q_r&=\frac{(1-s)^2+(2-s^2)u+u^2}{(1+u)^3},\\
 N_r&=\frac{1}{c(1+u)^2}+u\left(1-\frac{2}{(1+u)^2}\right).
\end{align*}
Indeed the flag $e_0$ contributes $[(1+su)^2+s^2u]/(1+u)^3$ to the one-body fidelity and all other flags contribute $(2cu+u^2)/(1+u)^3$. For the readout, the two nonzero outcomes have total probability $2cu/(1+u)^2$ and the angular mean of $(h^THh)^2$ is $u^2/2$.

We evaluated the full output amplitudes on 32 directions and five gains from 0 to 0.99. At $r=0.000625$ the maximum absolute error of the state coefficient was $4.84\times10^{-7}$ and the maximum relative error of the classical coefficient was below $1.18\times10^{-6}$ [Fig.~\ref{u:figjoint}]. For 400 independent matrix examples with one to five reports, the maximum absolute first-moment residual of the chord construction was below $4\times10^{-14}$.

\subsection{Joint prediction during nonlinear evolution}
At each time $t$ retain $m=n$ copies in the marginal sense and use the two odd directions in Eq.~\eqref{eq:basis}. Evolve the reference, its two first variations and the three second-order coefficients. Recompute the state Gram matrix independently from the inner products of the reference and first variations, including the radial subtraction in Eq.~\eqref{s:J}. Use $G=(J^TJ)^{1/2}$ by output rotation. An independent signed-triad solver at $K=5$ gives a maximum absolute Gram entry discrepancy of $7.0\times10^{-8}$ for $0\le t\le2$. Appendix~\ref{app:tests} describes the Fourier and finite-perturbation checks. The four-direction state benchmarks in Appendix~\ref{ss:tests} use a different parameter plane and do not enter these optimizations.

For one report rescale $H_l$ by $\sigma_l=(\Tr H_l^2/2)^{1/2}$. For all three use $H_l/(\sqrt3\,\sigma_l)$, so the sum of the separately optimal classical costs is one. Each scaling is defined at the given resolution and time. Set $\eta=1$. Write $C_3$ for the optimum for the three classical reports together, and $\Delta_3=P_1-Q_0-C_3$ for the extra cost of retaining the state as well. This subtracts the incompatibility of the classical readouts themselves. Table~\ref{u:table} separates both effects.

\begin{table}[tb]
\caption{Same-time costs for the common Taylor--Green plane. $\Delta_\Pi$ uses only normalized flux with the state. $S$ is the number of integration steps per unit time.}
\label{u:table}
\begin{ruledtabular}
\begin{tabular}{rrrrrrr}
$t$&$K$&$S$&$Q_0$&$C_3$&$\Delta_3$&$\Delta_\Pi$\\
\hline
0&95&240&0&1.494&0.622&0.550\\
4&63&160&0.395&1.399&1.210&1.017\\
4&95&240&0.394&1.399&1.209&1.017\\
8.95&63&160&1628.86&1.060&11.283&11.569\\
8.95&63&320&1627.21&1.059&11.273&11.573\\
8.95&95&240&3489.10&1.735&18.928&12.087\\
\end{tabular}
\end{ruledtabular}
\end{table}

We solved the scalar problem for 3015 combinations of output, cutoff and time. For a stricter check, interpret each binary64 entry of the computed $G,H,B$ as an exact rational. Evaluate both objectives in Eq.~\eqref{u:dual} after forming the rational inverse. The maximum gap is below $7\times10^{-20}$. This enclosure applies to the optimization for the rounded matrices. It excludes uncertainty in the flow and its derivatives. For 1246 three-report problems, including the refined time grid at $K=63$, we evaluated Eq.~\eqref{u:multigap} in floating point and reconstructed the positive measures. The computed gaps were below $10^{-9}$. These are numerical consistency checks.

At $t=8.95$ halving the step at fixed $K=63$ changes $\Delta_3$ by less than $0.1\%$. Changing $(K,S)$ from $(63,160)$ to $(95,240)$ changes it by about $68\%$, even though the reference dissipation changes by less than $1\%$. Thus peak-time curvature and the state cost remain spatially unresolved. The unscaled readout-only calculation in Appendix~\ref{sec:num} is even more sensitive. The state coefficient here multiplies $nr^2$ as $r$ tends to zero at fixed $n$. Its large numerical value is not an infidelity at fixed finite radius.

\subsection{An independent check of the sharp boundary}
\begin{figure*}[t]
 \centering\includegraphics[width=.975\textwidth]{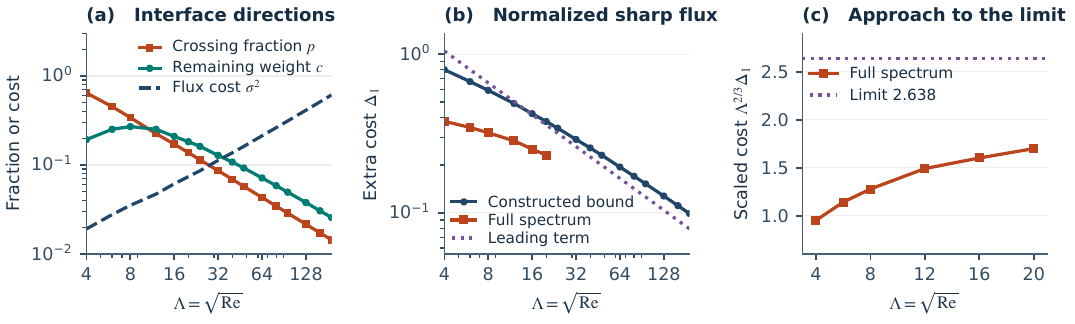}
 \caption{Initial sharp flux on the full solenoidal annulus. (a) The fraction of possible crossing directions falls while the unnormalized scalar cost grows. (b) Exact spectral reduction evaluated by numerical singular values through $\Lambda=20$, a constructive upper bound through 192, and the asymptotic leading term. The dotted curve is an asymptote, with no claim that it bounds the finite problem. (c) The rescaled finite costs are still far from their limiting value.}
 \label{u:figlayer}
\end{figure*}
Set $c_-=1/2$, $c_+=3/2$, $\kappa_0=1$ and $\eta=1$. Here we count both exchange sectors. Let $P$ select all modes that can cross the sharp boundary by a reference shift, $p=\Tr P/d$ and $c=\|(I-P)H_\Pi\|_F^2/(d\sigma^2)$. Substitution of $B=s(I-P)$ into Eq.~\eqref{u:ren} gives a computable upper bound
\begin{equation}
 \Delta_1(I,H_\Pi/\sigma)\le
 p+(1-p)(1-s)^2+\frac{c s^2}{1-s^2}.
 \label{u:upper}
\end{equation}
At $\Lambda=192$ the fraction $p$ is $0.01442$ and $c$ is $0.02569$. Minimizing gives $0.09897$ as a rounded-up numerical upper estimate. The scalar cost in the original units is $0.61261$.

For smaller cutoffs we separately assemble the signed Fourier operator in reflection sectors. The eight shifts preserve the parities of $k_x-k_y$ and $k_x-k_z$ and reverse that of $k_x$. In each reflection and parity sector the two off-diagonal blocks are transposes. Their singular values give matched absolute eigenvalues. At $\Lambda=4,6,8,12,16,20$ the normalized second trace agrees with the direct shift sum within $10^{-11}$. The normalized sharing cost falls from $0.37739$ to $0.23066$. Its rescaled value at 20 is $1.69951$, still below the predicted limit $2.63834$ [Fig.~\ref{u:figlayer}]. The latter uses twelve independent Sobol scrambles of $2^{17}$ points in position and direction with the radial factor integrated exactly. The between-scramble standard error is $0.00019$. These finite spectra check the matrix reduction. They do not by themselves establish an asymptotic exponent.

\section{Discussion}
One instrument accommodates several distinct physical questions. At a symmetry point, a state tangent carried by the quantum output is unavailable to a pointer required to be silent at the center. The missing directions matter through the full curvature matrices, including the orientation of energy transfer relative to amplified velocity perturbations. In the regular experiment a small floor at the center is permitted. There the relevant quantity is the projection onto the directions measured at first-order precision. The two limits can give different predictions even for the same flow.

The two output restrictions also connect to finite-copy results. With only retained states, the temporal penalty and finite signed-probe tests in Appendices~\ref{ss:benchmark}--\ref{ss:tests} bound the occupation of output modes. With only classical reports and a known radius, spherical harmonics of the initial direction determine the scalar Bayes loss (Appendix~\ref{sec:harm}). For example, at radius $1/2$ the two-copy risk for each initial Taylor--Green record divided by its prior variance is $1341/1675$. A separable measurement has a strict excess for all but isolated times at fixed finite cutoff (Appendix~\ref{sec:sep}). Under unknown-radius calibration, individual measurements already suffice for readout alone (Appendix~\ref{sec:local}). Thus claims about collective advantage must specify the prior and the allowed bias.

A sharp flux measurement can have a high variance in its natural units while competing weakly with velocity retention after normalization. In physical terms the cutoff concentrates sensitivity in couplings that cross a thin spectral layer. Smoothing the cutoff or averaging in time removes the divergence in the readout coefficient. It need not remove the competition with velocity retention. The comparison in the original units is the second line of Eq.~\eqref{u:sharp}.

Several limitations are material. The annulus follows the viscous scale of a finite-time disturbance. It is not a model of a stationary inertial range. The initial exponent uses a finite Fourier reference and unit state gain. The joint limits proved for each separate output in the appendices do not establish a simultaneous high-resolution and finite-radius theorem for the mixed task. Finally an optimal instrument can depend on a classically expensive trajectory and its derivatives. For a public initial field the copy premise may be inapplicable. Neither an end-to-end computational speedup for high-Reynolds-number turbulence nor a hardware error rate follows from the information bounds.

\paragraph*{Scope of formal verification.}
The Lean~4 supplement verifies selected steps in Theorems~1--4 and the appendices, including the finite-dimensional error tradeoff, the optimal flux curve and the low-rank stability bound. It derives the scaling law in Theorem~4 under the stated spectral assumptions. The quantum channel reduction, oscillator approximations and fluid estimates rely on the analytical proofs in this paper. The supplement lists the assumptions for each verified result.

\paragraph*{Data and code availability.}
The manuscript gives the input definitions, instrument constructions and numerical tables. The accompanying Lean supplement contains the proof sources and a checking script. Two short Python scripts check the two-copy instrument and the initial high-pass population. The fluid solvers, raw simulation data and figure-generation scripts are outside this supplement. All quantum calculations are numerical or analytic. No quantum device was used.

\paragraph*{AI use statement.}
Under the authors' close supervision and guidance, GPT-6.3 Astra assisted with the literature review, theoretical derivations, numerical experiments, formal verification in Lean, and manuscript drafting. Mathematical results essential to the paper's main arguments were formally verified in Lean. The authors have reviewed the manuscript and take full responsibility for its content.

\appendix
\section{State benchmarks for time records}\label{ss:benchmark}
\subsection{Measurement followed by preparation}
If all quantum information must pass through a classical outcome $Y$ before preparing any output, the minimum limiting trace at fixed dimension is
\begin{equation}
 \CC_{\rm meas}^{(K)}=\tfrac14\tr(G^T G).
 \label{s:mp}
\end{equation}
For a proof let $R_{j,Y}$ be the conditional one-body state, with real part understood. For a frozen frame and any real $e$ in its transverse space, the derivative of $e^TR_j y_j$ along an input direction $v$ is the expectation of the score times $e^TR_{j,Y}y_j$. The score has second moment at most $4n\|v\|^2$ by Cauchy--Schwarz applied to each measurement effect on the pure input. This argument also works with a dominating measure for continuous outcomes. Positivity bounds the squared matrix element by $e^T R_{j,Y}e$. Maximizing over $v$ gives $D_j\succeq(m_j/4n)B_jB_j^T$. Averaging as in Theorem 2 proves necessity. For sufficiency, measure each input separately in a real orthonormal basis of the input span with all reference coordinates $a_l\ne0$. If the empirical frequencies are $\hat p_l$, use the vector with components $(\hat p_l-a_l^2)/(2a_l)$ projected onto the input plane. Its bias is $O(\|h\|^2)$ and its covariance there is $(I+o(1))/(4n)$ by multinomial covariance. Clip outside a fixed local chart and prepare the output states evaluated at this estimate. Concentration and the fourth moment of sample means justify the Taylor expansion uniformly on the local ball.

The gap between Eqs.~\eqref{s:key} and \eqref{s:mp} is an information advantage over this specified class. It says nothing by itself about the time to compute a public solution, including the cost of learning the reference tangent maps.

The relative advantage has a simple limitation even with ideal processing. Let $r_*=\operatorname{rank}G$ and $\CC_{\rm q}^{(K)}=\tr\ph(G^TG)$. For squared gains $x_i>0$,
\begin{align}
 \CC_{\rm meas}^{(K)}-\CC_{\rm q}^{(K)}
 &=\frac14\sum_{x_i\le1}x_i+\frac14\sum_{x_i>1}(2-x_i^{-1})\nonumber\\
 &\le r_*/2 .
 \label{s:cap}
\end{align}
The fractional reduction is bounded by $2r_*/\|G\|_F^2$. It vanishes along any sequence with diverging mean squared nonzero gain. Growth of the largest gain alone does not imply this condition when the rank also grows.

\subsection{Protecting selected modes}
For one group and an orthogonal projector $P$, minimizing the trace in that subspace over bounded attainable caps gives the infimum
\begin{equation}
 \inf\tr(PD^*)=\tr\ph(PMP)=\tr\ph(G^TPG).
 \label{s:band}
\end{equation}
Indeed the inverse compressed to $P$ dominates the inverse of the compression. Conversely take the trace-optimal position covariance in $P$, increase it by $\epsilon I$, set the cross block to zero, and choose the complementary covariance sufficiently large for $V\succeq M$. Then let $\epsilon\downarrow0$. This order matters. For a single direction $v$, the infimum is $\ph(v^TMv)$, whereas the trace-optimal value is $v^T\ph(M)v$. Convexity gives a strict discrepancy when the spectral measure of $v$ includes distinct eigenvalues with at least one above one.

A sharp divergence can occur at the threshold. In two dimensions suppose
\begin{equation}
 M=\begin{pmatrix}1&c\\ c&b\end{pmatrix}\succeq0,\qquad c\ne0 .
\end{equation}
If $d_1,d_2$ bound the two diagonal occupations, then
\begin{equation}
 \lim_{\epsilon\downarrow0}\sqrt{\epsilon}\,
 \inf_{d_1\le\epsilon}d_2=\frac{c^2}{8}.
 \label{s:critical}
\end{equation}
To see this write $V_{11}=1+\delta=a$, $V_{12}=z$, $V_{22}=w$. Then $\delta\ge0$ and
\begin{equation}
 4\epsilon\ge\frac{\delta^2}a+\frac{z^2}{a^2(w-z^2/a)},\qquad
 \delta(w-b)\ge(c-z)^2 .
\end{equation}
Along any competing sequence with $d_2=O(\epsilon^{-1/2})$, one has $w\le4d_2+2$, $z=O(\epsilon^{1/4})$, and $\delta\le(2+o(1))\sqrt\epsilon$. This gives the lower bound. The diagonal choice $z=0$, $w=b+c^2/\delta$ and $\delta^2/(4a)=\epsilon$ attains it asymptotically. Zero infimum in one direction can therefore demand arbitrarily large noise elsewhere.

\subsection{A temporal penalty}
Let $A_j=\lambda_j J_j^TJ_j$. Running a separate experiment for each time, each with all $n$ inputs, gives the benchmark $\sum_j\tr\ph(A_j)$. A single joint record costs at least this sum. Indeed, pinching $GG^T$ into its diagonal blocks cannot increase the trace of a convex function, by scalar Jensen in the block eigenbases. In a one-dimensional example $J_1=1.10$, $J_2=1.25$, $\lambda_1=\lambda_2=1/2$, both terms vanish. The joint cost is $0.02690515$. These are distinct output tasks with different input budgets. We do not count the cost of an overwritten intermediate state as a released snapshot.

\section{State cost on the full velocity space}\label{ss:full}
Here we use the entire input plane perpendicular to a fixed trigonometric polynomial $b$ of norm $1/2$ in the Galerkin space, without imposing exchange. Write $\Pi_K=P$ and take $u(0)=b+h/\sqrt2$ in Eq.~\eqref{eq:ns}. As before $\nu=\Lambda^{-2}$, and $a=Z(b)$ denotes the reference vector in this appendix. The tangent convention is Eq.~\eqref{s:J}.
\subsection{Transport of the two polarizations}
Assume a smooth Euler solution from $b$ on $[0,T]$, and choose fixed times $0<t_j\le T$. Let $X_s$ be its trajectory, $F_s=D_x X_s$ and $A_s=(\nabla u^0)(X_s,s)$. The wave and amplitude equations are given in Eq.~\eqref{eq:ray}, with $q_s=F_s^{-T}\xi$.
The map $B_s(x,\xi):\xi^\perp\to q_s^\perp$ sends $v_0$ to $v_s$. The factor 2 implements pressure and the moving transverse constraint. The physical wave number is approximately $\Lambda q_s$. In particular, for $|\omega|=1$,
\begin{align}
 B_s(x,r\omega)&=e^{-r^2 d_s(x,\omega)}B_s^0(x,\omega),\nonumber\\
 d_s(x,\omega)&=\int_0^s |F_\tau^{-T}\omega|^2\dd\tau ,
 \label{s:damp}
\end{align}
where $B^0$ omits the last term in Eq.~\eqref{eq:ray}. The damping depends on the entire path of the covector.

\paragraph*{Theorem S1 (finite-time trace law).}
Suppose $\Lambda\to\infty$ and $K/\Lambda\to\infty$. With the preceding smoothness and fixed-time hypotheses let $P_j$ select a symmetric set $\mathcal B_j$ of output wave numbers $k/\Lambda$ with boundary of Lebesgue measure zero. We allow the full space. For proper bands project onto the physical band intersected with $y_j(0)^\perp$, in the coordinates of $E_j(0)$. Set
\begin{align}
 H_K&=\sum_j\lambda_j J_j^TP_j J_j,\nonumber\\
 H(x,\xi)&=\sum_j\lambda_j{\bf1}_{\mathcal B_j}(q_{t_j})B_{t_j}^TB_{t_j}.
\end{align}
For any continuous function $f$ with $f(s)/s$ extending continuously to zero,
\begin{equation}
 \lim\frac{\tr f(H_K)}{\Lambda^3}
 =\int_{\T^3}\!\frac{\dd x}{(2\pi)^3}
 \int_{\R^3}\!\tr_{\xi^\perp} f(H(x,\xi))\dd\xi .
 \label{s:weyl}
\end{equation}
In particular $f=\ph$ gives the phase-space coefficient $\CC$ for the minimum record cost, taking the copy limit first. For selected bands the optimization is the subspace infimum as in Eq.~\eqref{s:band}, applied to the direct sum of the selected subspaces. There are two polarizations. Summation over both signs of $k$ counts the real dimension correctly, by complexification of the real operator.

\paragraph*{Proof outline.}
Appendix~\ref{sa:wkb} proves a uniform approximation on each annulus $\delta\Lambda\le |k|\le R\Lambda$ by applying the tangent operator and its adjoint to transverse plane waves. Their composition returns the original phase. Inserting a Fourier multiplier gives its symbol at the transported wave vector. Iterating produces the matrix powers of $H$ in diagonal trace elements. Smoothing of the adjoint controls the omitted input tail. A trace-norm bound of order $\Lambda^3$ allows polynomial approximation after division by $s$. This last step avoids any estimate proportional to the much larger ambient dimension $K^3$. \qed

\subsection{Positivity and the onset coefficient}
For a single snapshot with $\lambda=1$ and full band, denote the coefficient by $\CC(t)$. Orient the transverse planes continuously. The trace of the inviscid amplitude generator in an orthonormal moving frame is $\hat q^TA_s\hat q=-\partial_s\log|q_s|$. Thus
\begin{equation}
 |\det{}_2 B_t^0(x,\omega)|=|F_t^{-T}\omega|^{-1}.
 \label{s:det}
\end{equation}
Whenever $F_t$ is nonorthogonal at one point, incompressibility implies $|F_t^{-T}\omega|<1$ on an open set. One singular value then exceeds one, including after damping for a positive interval of small radii. Hence $\CC(t)>0$.

The possible exceptions are isolated on a smooth interval. If $F_t$ is everywhere orthogonal, the map is a local isometry of the flat torus. Its lift has constant derivative, as follows by differentiating the orthonormality relations and using symmetry of second derivatives. The flow is isotopic to the identity, so the linear part is $I$. The mean lifted displacement is zero since the flow preserves volume and the velocity has zero mean. The lift must therefore be the identity. Accumulating return times would force $\partial_t X_t$ to vanish everywhere at the accumulation time, contradicting conservation of nonzero Euler energy. This argument does not require a positive asymptotic Lyapunov exponent.

For a more explicit small-time benchmark put $S_b=(\nabla b+\nabla b^T)/2$. Let $\alpha_i$ be the two eigenvalues of $-S_b$ compressed to $\omega^\perp$. Uniformly on bounded radii the squared gains are $1+2t(\alpha_i-r^2)+O(t^2)$. The energy estimate for Eq.~\eqref{eq:ray} cuts off all larger radii uniformly at small $t$. Hence
\begin{align}
 \lim_{t\downarrow0}\frac{\CC(t)}{t^2}
 &=\frac8{105}\int_{\T^3}\frac{\dd x}{(2\pi)^3}
 \int_{S^2}\sum_{i=1}^2(\alpha_i)_+^{7/2}\dd\omega .
 \label{s:startup}
\end{align}
The measurement benchmark, obtained by taking $f(s)=s/4$ in Eq.~\eqref{s:weyl}, scales as $\frac12(\pi/2t)^{3/2}$ as $t\downarrow0$. This follows by setting $\xi=t^{-1/2}\zeta$ and using Gaussian domination in Eq.~\eqref{s:damp}. Relative to Eq.~\eqref{s:startup}, the ratio thus grows as $t^{-7/2}$ for nonzero strain, in the stated order of limits. 
The numerical factor in Eq.~\eqref{s:startup} follows from integrating $r^2(\alpha-r^2)^2$ between $0$ and $\sqrt\alpha$. The order of limits in this formula is specified by Theorem S1.

\subsection{Frequency bands and multiple times}
For a fixed finite partition of output frequencies, the sum of the separately optimized band coefficients equals the trace-optimal coefficient at a single time, to leading order in $\Lambda^3$. In Eq.~\eqref{s:weyl} each ray ends in just one band. The finite-rank radial directions omitted from the physical band intersections contribute at most $O(1)$ to the trace-optimal cost. Since each excess over its own infimum is nonnegative, a single trace-optimal channel attains all these band coefficients to $o(\Lambda^3)$. No such statement follows for a growing number of bands or arbitrary polarization projectors.

In contrast, for two times with $\lambda_1=\lambda_2=1/2$, sufficiently early observations $t_j=\tau a_j$, $a_j>0$ fixed, have zero separate coefficients. The factors $1/2$ keep both individual gain matrices below threshold. The joint integrand has first-order perturbation given by the mean time. Equation~\eqref{s:startup} holds for the joint coefficient with $t$ replaced by $\tau(a_1+a_2)/2$, to leading order. Its constant is positive whenever $S_b$ is nonzero somewhere. Thus the simultaneous record can carry an order-$\Rey^{3/2}$ penalty at fixed early times, even for a smooth nonchaotic flow.

\section{Copies and resolution increasing together}
A coefficient obtained by first sending $n$ to infinity need not be informative at growing dimension. We give sufficient conditions for a simultaneous limit. They are deliberately stated as existence bounds on the range where the leading term is sharp.

\paragraph*{Theorem S2 (joint limits).}
Use the full bands of Theorem S1, let $D=\Lambda^3$, and let $m_j/n$ tend to fixed positive constants. There exists a sufficiently slowly diverging $a_n$ such that, for $r_n=a_n\sqrt{D/n}$,
\begin{equation}
 n/\Lambda^8\longrightarrow\infty
 \quad\Longrightarrow\quad
 \RR_n(r_n)/D\longrightarrow\CC .
 \label{s:joint}
\end{equation}
There is also a Gaussian average version. Form $G_n$ with the actual ratios and let $\mathcal S$ be its right singular subspace with singular values greater than one. For the prior $h\sim N(0,a_n^2 P_{\mathcal S}/n)$, if $n/[\Lambda^5\log(2+\Lambda)]\to\infty$, one has
\begin{equation}
 D^{-1}\inf_\Phi \E\LL(h)\longrightarrow\CC .
 \label{s:bayes}
\end{equation}
This is a specified prior on amplified directions. It is not an ensemble model for turbulence. The prior also yields a worst-case lower bound on a ball of a sufficiently large constant times that scale. In both assertions $a_n$ may depend on the path to the limit. Appendix~\ref{sa:joint} gives the proof.

The estimates are uniform in larger cutoffs. The condition $n\gg\Rey^4$ in Eq.~\eqref{s:joint} is sufficient to control the nonlinear remainder. Interpreting it as a necessary copy complexity would reverse the logic. In particular the theorem leaves open the regime $n\asymp\Rey^{3/2}$ at fixed marginal error.

\section{Physical populations at a reference flow}
A moving-frame loss does not by itself bound an uncentered energy measurement. We give a separate criterion requiring no channel derivative. Use a single group with $m=n$, reference $\chi=y(0)$ and a physical band projector $Q$. Choose orthonormal input directions $v_i$ and orthonormal output directions $e_i\in\operatorname{ran}Q\cap\chi^\perp$, $i=1,\ldots,p$. Make the two finite tests $h=\pm v_i\tan\theta$, $0<\theta<\pi/4$, with corresponding marginals $R_{i\pm}$. Define
\begin{align}
 g&=\frac1p\sum_i\frac{e_i^T(R_{i+}-R_{i-})\chi}{2\theta},\nonumber\\
 b_\pm&=\frac np\sum_i e_i^TR_{i\pm}e_i,\qquad
 s(b)=\sqrt b+\sqrt{1+b}.
 \label{s:test}
\end{align}
The signed test is an expectation of a bounded Hermitian operator divided by $\theta$. It can require high measurement precision. The direction labels and $\chi$ are known to the verifier.

\paragraph*{Theorem S3 (finite-displacement witness).}
Every channel obeys
\begin{align}
 n\tr(QR(0))&\ge p\,\ph([(g-\Delta)_+]^2),\label{s:finite}\\
 \Delta&=\min\left\{2n^{3/2}\theta^2,\,
 \frac{\sqrt n\,\theta}{2\sqrt2}\big[s(b_+)+s(b_-)\big]\right\}.\nonumber
\end{align}
In particular the first option uses only the signed test and the center population.

\proof Fix one direction. The purified output states at the two probes can be written as $\Psi_\pm=\cos^n\theta\,\Psi_0+E\pm D$ under a common isometry. The odd excitation component satisfies $\|D\|\le\sqrt n\,\theta$. The nonvacuum even component has $\|E\|\le n\theta^2/\sqrt2$ by the second factorial moment of a binomial random variable. For $Q_e$ as above, $\|Q_e\Psi\|\le s(n e^TR e)$ follows from the number bound and the commutator. The odd difference of its expectations is $4\operatorname{Re}\ave{\cos^n\theta\,\Psi_0+E,Q_e D}$. Divide by $4\sqrt n\,\theta$ and use $2Q_eD=Q_e\Psi_+-Q_e\Psi_-$ for the term containing $E$. This proves the second correction before averaging.

For the first, let $f(\theta)=e^TR(v\tan\theta)\chi$. Its input observable has norm at most $1/2$. In the tensor product of the rotating real two-level state, the squared norms of its first three state derivatives are bounded by $n,3n^2,15n^3$, the moments of the sum of independent Rademacher signs. The product rule gives $|f'''|\le(\sqrt{15}+3\sqrt3)n^{3/2}$. Also $|f'(0)|\le s(ne^TR(0)e)$ by the same purification bound. Taylor's theorem yields the first correction. Concavity of $s$, orthogonality of the $e_i$, and inversion of $s$ above one give Eq.~\eqref{s:finite}. \qed

\subsection{An exponentially weak band}
Suppose $F_t$ is nonorthogonal somewhere, $t>0$ fixed as in Theorem S1. There are fixed $0<\alpha<\beta$ and $\eta,c>0$ such that the band
\begin{equation}
 Q= {\bf1}_{\alpha\Lambda< |k|<\beta\Lambda}
\end{equation}
has at least $p\ge c\Lambda^3$ singular pairs of the transversely projected derivative with gains $\ge1+4\eta$, for all sufficiently large $\Lambda$. To prove this, use the open set from Eq.~\eqref{s:det}, choose the annulus to contain its transported wave numbers after shrinking the set, and apply Eq.~\eqref{s:weyl} to a continuous test supported above $(1+4\eta)^2$ and bounded by one.

For these pairs take
\begin{equation}
 \theta=c_0\min(\Lambda^{-5/2}, n^{-1/2}).
 \label{s:step}
\end{equation}
The exact signed response is $\ge1+3\eta$ for $c_0$ small, by Eq.~\eqref{s:strong} below. The exact directional populations at the probes are $O(\theta^2)$. Require the channel to produce $g\ge1+2\eta$ and $b_\pm\le B$ for a fixed finite $B$ consistent with the target. Choose $c_0$ small in terms of $\eta,B$. Then $\Delta\le\eta$ and
\begin{equation}
 \tr(QR(0))\ge c_1\Lambda^3/n .
 \label{s:center}
\end{equation}
The first correction gives another option. Choose $\theta=c_0\min(\Lambda^{-5/2},n^{-3/4})$ and require only the signed test $g\ge1+2\eta$. Both choices are tests of a finite channel on a specified input family. Neither follows from an arbitrary fixed additive tolerance on the final energy.

For our analytic reference data, a positive Fourier radius $\rho_t$ independent of $K,\Lambda$ on this smooth interval gives
\begin{equation}
 p_{\rm phys}=\|Q\chi\|^2\le C_t e^{-2\rho_t\alpha\Lambda}.
\end{equation}
Appendix~\ref{sa:analytic} gives the uniform bound. If the center population also satisfies $\tr(QR(0))\le(1+\epsilon)p_{\rm phys}$ at fixed relative tolerance, Eq.~\eqref{s:center} forces
\begin{equation}
 \boxed{\quad n\ge c_{t,\epsilon}\,\Rey^{3/2}
             \exp(2\rho_t\alpha\sqrt{\Rey}).\quad}
 \label{s:exponential}
\end{equation}
If the band is identically empty, the tests and exact zero population are incompatible for finite $n$. Equation~\eqref{s:exponential} concerns the relative accuracy of an exponentially weak tail of a smooth reference solution. It cannot be inferred for the energy-bearing inertial range of developed turbulence. A test that permits an absolute error above this tail may have no such cost.

A less extreme example takes $Q={\bf1}_{|k|^2>8}$ for Taylor--Green data. The reference probability is $83t^4/22528+O(t^5)$ for $K\ge3$. Indeed the first nonlinear term has squared frequency 8. For the symmetric quadratic velocity term $C(u,v)$, the next contribution in the band is $t^2QC(b,C(b,b))$. Its half squared norm splits into $61/90112$ and $1/4096$ at squared frequencies 11 and 19. The chart contributes a factor four to convert this energy to probability. The accompanying Python check uses exact rational arithmetic for this convolution. By the expansion preceding Eq.~\eqref{s:startup}, a fixed positive volume of rays has gain $1+c t$ at early times. For each sufficiently small fixed $t$, then sufficiently large $\Lambda$, the finite tests with margins proportional to $t$ imply $n\gtrsim\Lambda^3/t^2$ for relative center accuracy. Here the step constant can shrink with $t$.

\subsection{An explicit escape for population readout}
Consider a fixed finite system and a smooth vector $w(h)=Q y(h)$, $p_0=\|w(0)\|^2<1$. Write $w(h)=w_0+Lh+T(h\otimes h)+O(\|h\|^3)$. In the symmetric sectors of zero, one and two excitations define the row operator
\begin{equation}
 W=[w_0,L/\sqrt n,T/\sqrt{\tbinom n2}],\qquad
 \mathcal E=W^\dagger W+p_0\Pi_1 ,
 \label{s:effect}
\end{equation}
zero on the rest, with $\Pi_1$ the one-excitation projector. For sufficiently large $n$ it is an effect since its limit is $\diag(p_0,p_0 I,0)$. On the input its probability is
\begin{align}
 &\frac{\|w_0+Lh+T(h\otimes h)\|^2+n p_0\|h\|^2}
 {(1+\|h\|^2)^n}\nonumber\\
 &\hspace{15mm}=\|w(h)\|^2+O_n(\|h\|^3).
\end{align}
Measuring this effect and preparing flags in and out of a nontrivial band matches its population through second order and is exact at the center. It need not reproduce any transverse coherence. The coefficients are supplied to the channel and the expansion is local at fixed $n$. This counterexample rules out transferring the population obstruction to arbitrary scalar estimators from the Taylor coefficients alone.

\section{The exact finite-copy boundary}\label{ss:frontier}
The finite test also admits an exact solution. This connects an observable response to the least possible disturbance at a reference flow. The large-copy local minimax problem and this three-input problem are different optimizations. Here the probe outputs have only a signed-coherence constraint.

\subsection{Reduction of arbitrary channels to two probability vectors}
Use $n$ inputs and any $m$ outputs. For one fixed pair of directions $v,e$ define $g$ by Eq.~\eqref{s:test} with $p=1$. Fix a nonnegative required value $g_0$ and minimize the center loss $1-\chi^TR(0)\chi$ over all deterministic channels with $g\ge g_0$. Write
\begin{align}
 s_0&=\cos^n(2\theta),\qquad c_\pm=\sqrt{(1\pm s_0)/2},\nonumber\\
 \mu&=\cos^n(\theta)/c_+,\qquad r=\theta g_0/(c_+c_-).
 \label{s:par}
\end{align}
Let $D=\diag(k/m)_{k=0}^m$ and let $T$ be the real symmetric tridiagonal matrix with zero diagonal and
\begin{equation}
 T_{k,k+1}=\sqrt{(k+1)(m-k)}/m,\qquad H=T^2 .
\end{equation}

\paragraph*{Theorem S4 (finite, attainable response curve).}
The test is feasible precisely when $r\le1$. Its optimum is
\begin{align}
 L_{\rm q}(r^2)&=\min x_0^T D x_0,\nonumber\\
 x,x_0&\ge0,\quad \|x\|=\|x_0\|=1,\nonumber\\
 x^T x_0&\ge\mu,\qquad x^THx\ge r^2 .
 \label{s:primal}
\end{align}
The minimum is unchanged if the objective is just $e^TR(0)e$. In probabilities $x_k^2,x_{0k}^2$ this is a convex program of size linear in $m$, with geometric-mean constraints. No symmetry or Gaussian restriction on the original channel is needed.

\proof Locally reset the orthogonal complement of $\{\chi,e\}$ to $\chi$, preserving the signed test and the population of $e$. This can only improve the center fidelity. In this output qubit basis let $\bar X=m^{-1}\sum_l X_l$ be the mean Pauli operator. Let $\Psi_0,\Psi_\pm$ be purified outputs of the center and two probes under the same isometry. Their input Gram matrix implies
\begin{equation}
 \Psi_\pm=c_+ E\pm c_- O,\qquad \ave{\Psi_0,E}=\mu ,
\end{equation}
where $E,O$ are unit vectors and $O$ is orthogonal to both $E$ and $\Psi_0$. The signed gain is $(c_+c_-/\theta)\operatorname{Re}\ave{E,\bar X O}$, so feasibility requires $r\le1$ and $\|\bar X E\|\ge r$.

Resolve both $E$ and $\Psi_0$ by output Hamming weight $k$, including all environment states. Let $x_k,x_{0k}$ be the norms in each sector. These obey $x^Tx_0\ge\mu$. The block norm of $\bar X$ connecting $k$ and $k+1$ is $T_{k,k+1}$ because the incidence matrix has constant row and column sums $k+1$ and $m-k$ before division by $m$, and normalized uniform vectors saturate the norm bound. The triangle inequality in every sector gives $\|\bar X E\|\le\|Tx\|$. The center loss equals $x_0^TDx_0$.

For the reverse implication, use normalized Dicke states $\ket{k}$ of $m$ output qubits and an environment tag for the parity of $k$. Set
\begin{align}
 E&=\sum_k x_k\ket{k}\ket{k\bmod2}\ket{a},\nonumber\\
 \Psi_0&=\sum_k x_{0k}\ket{k}\ket{k\bmod2}\ket{b},
\end{align}
where $\ave{a,b}=\mu/(x^Tx_0)$. Adjacent contributions to each weight in $\bar X E$ now have the same tag, giving norm $\|Tx\|$, while the tag ensures orthogonality to both original vectors. Choose $O=\bar X E/\|Tx\|$. The denominator is positive because $m\ge1$, $x$ is nonnegative and nonzero, and every column of $T$ has a positive entry. In the Dicke basis the flip has blocks $T_{ij}I$ on the tags. Three orthogonal tags suffice. Use the two parity tags for $E$, the opposite tags for $O$, and for each center component combine its matching tag with a third tag using amplitudes $\gamma=\mu/(x^Tx_0)$ and $\sqrt{1-\gamma^2}$. This preserves the required overlaps. The three states reproduce the input Gram matrix, so a single isometry exists on their span and can be extended with an environment to all inputs. One can attenuate excess response by randomizing the output phase without changing center loss. Finally take $x=x_0=w$ with $w_k=2^{-m/2}\sqrt{\binom{m}{k}}$. The two neighboring terms of $(Tw)_k$ are $kw_k/m$ and $(m-k)w_k/m$, including zero at an endpoint. Hence $Tw=w$ and $\|w\|=1$, giving feasibility for $r\le1$. All entries of $H$ are nonnegative and the geometric mean is concave, proving the convexity assertion. \qed

For $p$ directions as in Theorem S3, the signed constraint for each pair and convexity of the optimum as a function of the required gain imply
\begin{equation}
 \tr(QR(0))\ge p\, L_{\rm q}\left(
 \left[\frac{\theta(g)_+}{c_+c_-}\right]^2\right).
 \label{s:multifinite}
\end{equation}
Indeed the single-direction optimum is zero for any nonpositive required gain and convex under channel mixing. The separate attaining isometries need not be compatible across directions.

\subsection{Exact measurement benchmark}
For the same test restrict to measurement followed by preparation. For $0\le R=r^2<1$, its exact minimum is
\begin{equation}
 L_{\rm meas}(R)=\max_{0\le z\le\sqrt{1-R}}
 z\left(\frac{\mu^2(1+z)^2}{(1+z)^2-R}-1\right).
 \label{s:mpfinite}
\end{equation}
At $R=1$ its continuous extension is $\mu^2/2$.

\proof Write $p$ for the conditional occupation of $e$ and use $P,P_0,P_O$ for measurement laws on the normalized even input, center, and odd input. The magnitude of the prepared mean Pauli $X$ is at most $2\sqrt{p(1-p)}$. Positivity of the measurement effects and Cauchy--Schwarz against $P_O$ give
\begin{equation}
 R\le\E_P 4p(1-p),\qquad \mu\le\int\sqrt{\dd P\dd P_0}.
\end{equation}
The integral means the overlap of square-root densities with a common dominating measure. These constraints suffice. Realize the even and center vectors by their square-root amplitudes with an environment overlap adjusted to give $\mu$, and append the same equal superposition of two signs. Realize the odd vector by amplitudes proportional to $2\sqrt{p(1-p)}\sqrt{\dd P}$ with the orthogonal sign superposition and the even environment state. Measure the label and sign and prepare $m$ copies of $\sqrt{1-p}\,\chi\pm\sqrt p\,e$. The response saturates the first bound. The zero-response case is immediate.

For $z>0$, Cauchy--Schwarz implies
\begin{align}
 \mu^2&\le(z+\E_{P_0}p)\E_P(1/(p+z)),\nonumber\\
 \E_P(1/(p+z))&\le Z(z):=\frac{1-R/(1+z)^2}{z}.
\end{align}
The second bound follows from $4(1-p)(p+z)\le(1+z)^2$. It is sharp for mass $w=R/(1-z^2)$ at $p_*=(1-z)/2$ and the remainder at zero. If $\mu^2\le1-R$, zero cost is attained with $z=0$, $P_0$ concentrated at zero and $P$ assigning mass $R$ to $1/2$. Otherwise maximize $\mu^2/Z(z)-z$. For $0<R<1$ its derivative at zero from the right is positive and at the right endpoint is $\mu^2-1$. At an interior maximizer the law
\begin{equation}
 \dd P_0=\frac{\mu^2}{Z(z)^2(p+z)^2}\dd P
\end{equation}
is normalized, since $-Z'(z)=\E_P (p+z)^{-2}$ for the stated two-point law, by substitution. Both inequalities are then equalities. For $\mu=1$ use $P_0=P$ concentrated at $p_*=(1-\sqrt{1-R})/2$. At $R=1$ all $P$-mass must be at $1/2$, and at least $\mu^2$ of $P_0$ must be there. \qed

\begin{figure*}[!tp]
 \centering\includegraphics[width=.986\textwidth]{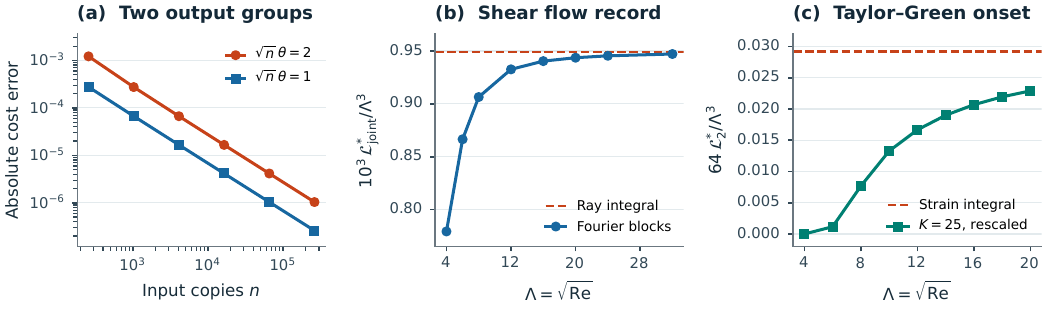}
 \caption{Three checks of different limits. (a) A finite-dimensional Dicke-state implementation of a two-group channel approaches Eq.~\eqref{s:key}. (b) For decaying sinusoidal shear, Fourier blocks approach the ray prediction for the minimum total loss coefficient $\LL_{\rm joint}^*$ at $t=0.25,0.75$. Both separate coefficients are zero. (c) The Taylor--Green coefficient $\LL_2^*$ of $t^2$ in the trace cost is calculated from a strain matrix in one symmetry sector. The rescaling follows from Appendix~\ref{sa:reverse}. Its discrepancy from the limiting integral is still substantial.}
 \label{sf:limits}
\end{figure*}

\paragraph*{Finite bound on coherent savings.}
In the symmetric spin-$m/2$ representation, $\bar X^2+\bar Y^2+\bar Z^2=(1+2/m)I$ and $\bar Z=I-2D$. Hence $H\preceq 4D(I-D)+(2/m)I$. The distributions from Eq.~\eqref{s:primal} therefore also work in the measurement construction with squared response reduced by at most $2/m$. We obtain the finite sandwich
\begin{equation}
 L_{\rm meas}((R-2/m)_+)\le L_{\rm q}(R)\le L_{\rm meas}(R).
 \label{s:sandwich}
\end{equation}
In particular the coherent advantage in absolute loss vanishes at fixed $\mu,R$ as $m$ grows. This statement keeps the normalized response fixed and differs from taking a local limit of the perturbation radius.

\section{State and probe tests}\label{ss:tests}

\subsection{A finite quantum channel}
For the two scalar gains following Eq.~\eqref{s:critical}, use input angle $\theta$ and output angles $1.10\theta,1.25\theta$. A truncated number-basis squeeze followed by a mode rotation implements Eq.~\eqref{s:construction} with $m_1=m_2=n/2$. Input overflow is sent to the two vacua. The finite squeeze is the exponential of a truncated skew matrix, so the implemented channel is deterministic. We evaluate the exact one-body operators in Eq.~\eqref{s:decode}. At $\sqrt n\,\theta=2$, the summed loss decreases from $0.0281270$ at $n=256$ to $0.0269062$ at $n=262144$, compared with $0.02690515$ in the limit. Increasing the number cutoff from 64 to 112 levels changes the tested losses by less than $10^{-12}$. This calculation uses a classical simulation of the symmetric number basis. As an independent check, we evaluated Eq.~\eqref{s:lmi} directly for 48 random complex isometries acting on three input qutrits, with two pairs of output qutrits and a two-dimensional environment. All four tested matrix residuals per trial were positive semidefinite within numerical precision. Random channels test normalization and signs but need not approach the boundary.

\subsection{A nonchaotic check of the phase-space law}
For $b=(a\sin y,0,0)$, $a=1/\sqrt2$, the reference is $e^{-\nu t}b$. The tangent in each $(k_x,k_z)$ block is a banded system. With $e_y$ the unit coordinate vector and $P_k$ the transverse projector,
\begin{align}
 \dot w_k={}&-\nu |k|^2w_k-\tfrac a2e^{-\nu t}P_k\nonumber\\
 &\times\sum_{\epsilon=\pm1}\left[\epsilon k_x w_{k-\epsilon e_y}
 +(w_{k-\epsilon e_y})_y e_x\right].
\end{align}
The center block $k_x=k_z=0$ has no excess gain. Other blocks with $k_x^2+k_z^2\ge a\Lambda^2/2+1$ are contractive even after the chart factor by the strain bound and $\partial_t\log\sqrt{2/(1+4\|u\|^2)}\le\nu$. We integrate the remaining blocks by fourth-order Runge--Kutta and compute their Gram spectra. Independently use $q=(\xi_x,\xi_y-ta\cos y\,\xi_x,\xi_z)$ and $v_y^0(t)=v_y(0)/|q_t|^2$ for unit initial $\xi$ in the inviscid ray. We integrate the remaining components and the radial integral by Gauss--Legendre quadrature. Twelve independent scramblings of $2^{15}$ Sobol points sample $y$ and the initial direction.

\par\medskip\noindent\begin{minipage}{\columnwidth}\makeatletter\def\@captype{table}\makeatother\centering
\caption{Sinusoidal shear. Costs divided by $\Lambda^3$ and multiplied by $10^3$. Joint uses half-size groups at $0.25$ and $0.75$. The single cost uses $t=1.5$ with $m=n$. Split sums the two separately optimized parts of that snapshot cut at $|k|=0.30\Lambda$.}
\label{st:shear}
\begin{ruledtabular}
\begin{tabular}{rrrrr}
$\Lambda$&$K$&Joint&Single&Split\\
\hline
4&6&0.7792&5.8510&1.8250\\
8&12&0.9064&7.2750&5.1940\\
16&24&0.9404&7.5905&6.9507\\
24&36&0.9454&7.6333&7.1752\\
32&48&0.9472&7.6471&7.2908\\
Ray limit& &0.9493&7.6625&7.6625\\
\end{tabular}
\end{ruledtabular}
\end{minipage}\par\medskip
The mean joint integral is $0.00094929$ with a between-scramble standard error of $3.1\times10^{-8}$. Doubling quadrature order from 24 to 48 on the first scramble changes it by $7.0\times10^{-10}$. At $\Lambda=16$ tripling the step rate from 32 to 96 at fixed cutoff changes the joint coefficient by less than $10^{-7}$ relatively. An additional $K=32$ calculation at 48 steps per unit time gives the same accuracy. The main sweep uses $K=1.5\Lambda$ and thus tests a finite range, outside the literal cutoff path of Theorem S1. Table~\ref{st:shear} shows slower convergence of the narrow-band comparison.

\begin{figure*}[!tp]
 \centering\includegraphics[width=.986\textwidth]{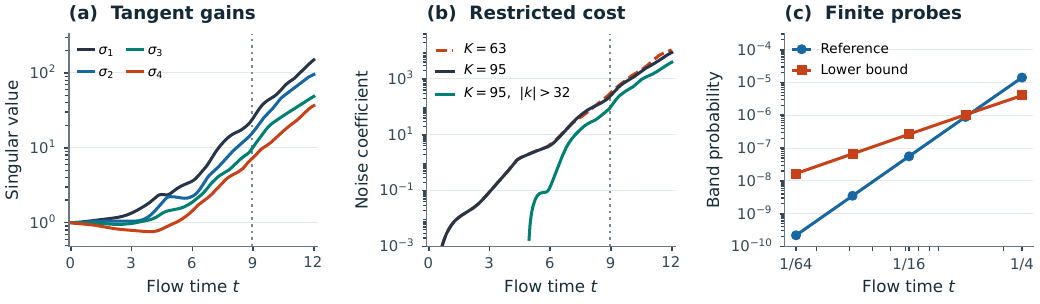}
 \caption{Taylor--Green vortex at $\Rey=1600$. (a) Singular gains on four prescribed input modes at $K=95$. (b) Full-output cost on the same four inputs and the projected cost for $|k| >32$ transverse to the target in that band. Vertical lines mark the sampled dissipation maximum of the $K=95$ simulation. (c) A separate small system, $K=5$, $n=10^4$. The orange curve is the minimum required by the finite-probe inequality if the exact probe averages are reproduced. It is a lower bound evaluated on target data. The blue curve is the desired physical probability for $|k|^2>8$.}
 \label{sf:tgv}
\end{figure*}

\subsection{Taylor--Green vortex at onset and at the peak}
We compute Eq.~\eqref{s:startup} by 12 scrambled point sets of size $2^{16}$, obtaining $0.029200$ with between-scramble standard error $0.000014$. A separate Galerkin compression in the Taylor--Green symmetry sector gives $0.022909$ after rescaling at $K=25,\Lambda=20$ (Fig.~\ref{sf:limits}). The difference is about $22\%$. Agreement at the preceding smaller cutoffs at identical $\Lambda$ is much closer, consistent with a finite-wavelength effect. The finite sector and the full integral should not be interchanged at finite resolution.

For two times $0.25,0.75$ at $\Rey=1600$ we first use direct triadic convolution and all initial directions perpendicular to $b$ in the same symmetry sector. At $K=5,7,9$ the joint coefficients are $0.23052,0.64069,1.25961$, respectively. The separate benchmarks sum to $0,0.00406,0.01946$. At $K=7$ halving the step from $1/48$ changes the joint number by $1.5\times10^{-7}$.

For longer times we solve Eq.~\eqref{eq:ns} and four tangent equations simultaneously. In real trigonometric coordinates use modes $(l,l,l)$ for $l=2,4,6,8$, with amplitudes $\sqrt{8/6}(1,1,-2)$, a sine in the component direction and cosines in the other two. These are orthonormal. They are prescribed before integration. Restricting the input space gives lower bounds on the full trace cost by eigenvalue interlacing. At $K=95$ the transform uses $72$ points per quarter period per axis with reflection and parity reductions, equivalent to 288 points per periodic axis. The inequality $4(72)>3K$ excludes quadratic aliases into retained modes. We use the rotational form of advection, two Runge--Kutta startup steps and third-order Adams--Bashforth at 240 steps per unit time.

\par\medskip\noindent\begin{minipage}{\columnwidth}\makeatletter\def\@captype{table}\makeatother\centering
\caption{Four-dimensional input restriction for Taylor--Green flow at $\Rey=1600$, $K=95$. One group with $m=n$. The last column is the infimum for the transverse band $|k|>32$. All entries are coefficients of the total loss, not probabilities.}
\label{st:tgv}
\begin{ruledtabular}
\begin{tabular}{rrrr}
$t$ & Optimal channel & Measure, prepare & Band \\
\hline
0.75&0.00172&0.99915&0\\
4&0.61112&1.84198&0\\
6&4.1492&5.8887&0.1390\\
8&89.036&91.010&28.334\\
8.95&235.604&237.595&91.564\\
10&1017.49&1019.48&469.04\\
12&8771.51&8773.51&3943.43\\
\end{tabular}
\end{ruledtabular}
\end{minipage}\par\medskip
On a grid sampled every $0.05$ time units the dissipation $\nu\|\nabla u\|^2$ peaks at $t=8.95$ with value $0.012823$. The four singular gains are $23.72,15.57,9.74,7.09$. Projecting to $|k|>32$ and removing the in-band reference direction leaves gains $14.94,9.54,6.23,4.60$. In this four-direction problem the coherent fractional saving over measurement and preparation falls from $99.83\%$ at $t=0.75$ to $0.84\%$ at $8.95$ and $0.023\%$ at 12. This reflects Eq.~\eqref{s:cap}. The same conclusion for all directions would require their full spectrum. For two half-populations at $8.95,12$, the joint cost on these directions is $4503.55$ versus a separate sum of $4501.57$.

We cross-check the four-direction Gram matrices against direct convolution at $K=9$. Over integer times from 0 through 12 the maximum entrywise discrepancy divided by the largest absolute entry at each time stays below $5.1\times10^{-5}$. At $K=63$, changing the step rate from 160 to 320 changes the cost at $8.95$ from $302.22$ to $302.76$. At $K=95$ it is $235.60$. This sensitivity precludes a continuum estimate from these runs. The finite-cutoff calculations through the peak use Theorem 2 and do not assume an inviscid smoothness interval extending to those times.

\subsection{A finite-displacement falsification test}
For $K=5$, use the top transverse high-band singular pairs with gain above $1+0.07t$ for $Q={\bf1}_{|k|^2>8}$, giving $p=12$ at the five tested times. Integrate the actual nonlinear trajectories at the two probes of each pair, with $n=10^4$ and $\theta=0.015t/\sqrt n$. At $t=1/64$ the target value is $g=1.00375875$. The first correction alone is $1.10\times10^{-5}$. Equation~\eqref{s:finite} requires probability at least $1.6792\times10^{-8}$, compared to $2.1955\times10^{-10}$ physically. Matching the signed average alone thus requires at least $76.48$ times the target population for these numerical inputs. Even a $10^{-3}$ downward error in $g$ leaves a factor above 40. The corresponding absolute error in the measured odd coherence half-difference is only $2.34\times10^{-9}$. This severe precision demand is part of the test. Reducing the integration tolerance tenfold leaves the quoted figures unchanged. These numerical evaluations have floating-point and integration errors, without interval certification.

\subsection{An attainable test during dissipation}
The three-input reduction makes it possible to evaluate an exact copy limit on a probe from a large fluid computation. Use the $(2,2,2)$ direction above, $\theta=1/2048$, $n=m$ and the unit vector $e$ parallel to the chart tangent for that direction. We integrate the positive and negative nonlinear trajectories for the signed test. The runs use $K=95$ and 240 steps per unit time. The inner products of the base and tangent agree with the four-direction run. For the chart tangent of this single direction the gain at $8.95$ changes from $8.19948$ to $8.20344$ on halving the time step. The signed finite-angle response from the nonlinear trajectories is $8.19601$. At $12$ these numbers are $41.9387$, $42.4591$ and $40.7104$, respectively.

\par\medskip\noindent\begin{minipage}{\columnwidth}\makeatletter\def\@captype{table}\makeatother\centering
\caption{Exact three-input tests with specified decimal gain thresholds motivated by Taylor--Green evolution. Entries are center infidelities, in percent. The two rows at each late time impose different thresholds. The narrow numerical enclosures concern the channel problem with fixed thresholds.}
\label{st:cert}
\begin{ruledtabular}
\begin{tabular}{rrrrr}
$t$&$n=m$&$g_0$&Quantum (\%)&Measured (\%)\\
\hline
0.75&1000&1.0377&0.000137&0.026938\\
4&1000&1.898&0.047147&0.090182\\
6&1000&2.242&0.080976&0.125880\\
8.95&1000&7.376&1.339399&1.379819\\
8.95&1000&8.196&1.670310&1.709378\\
10&1000&14.467&5.511023&5.541980\\
12&4096&36.63&9.011641&9.018788\\
12&4096&40.71&11.438415&11.444996\\
\end{tabular}
\end{ruledtabular}
\end{minipage}\par\medskip
The condition $g_0\le c_+c_-/\theta\le\sqrt n$ must be checked before discussing disturbance. At $t=12$ even $90\%$ of the reference response exceeds this upper bound for $n=1000$, so we use 4096 inputs and outputs for the last two tests. At $t=8.95$, the relaxed requirement $g_0=7.376$ is just below $90\%$ of the estimated gain. The quantum optimum lies in $[0.0133939898,0.0133939899]$. Measurement and preparation give $[0.0137981913,0.0137981914]$. The savings in center loss are $2.93\%$ for this test. Each bracket follows from a feasible channel and a converse checked by integer arithmetic (Appendix~\ref{sa:cert}). The test constrains one signed response. Its optimum bounds every solver subject to that response, but the attaining construction is free to distort other directions and is not a solver for the full flow.

\section{Decoding and excitation moments}\label{sa:osc}
We give details for both fixed and increasing dimension. The symmetric occupation map is an isometry between the $n$-particle symmetric subspace and the truncated Fock space with total excitation number $N\le n$. In the input, given $N=k$ the state is the $k$th symmetric power of $h/\|h\|$. The number probabilities are binomial with $p=\|h\|^2/(1+\|h\|^2)$. For a coherent state of amplitude $\gamma=\sqrt{n}\,h/\sqrt{1+\|h\|^2}$ the conditional vectors agree and the number probabilities are Poisson of mean $np$. Their total variation distance is at most $(1-e^{-np})p$ \cite{bh}. The norm distance of the pure states is at most $\sqrt{2p}$, by comparing square roots of probabilities. No dimension factor enters this estimate.

For the trace optimum use a singular value decomposition of $G_n$. Attenuate gains below unity with a vacuum beam splitter, squeeze by $g$ in position and $g^{-1}$ in momentum for $g>1$, and use passive rotations to recover the output frame. All gains are bounded and only $O(D)$ modes require squeezing in Theorem S2 since $\tr G_n^TG_n=O(D)$. For Theorem 2 there are only finitely many modes and any fixed feasible $V$ is allowed. In either case, for each fixed positive integer $k$, at the output of the oscillator transformation, for both inputs,
\begin{equation}
 \E(N+1)^k\le C_k(1+D+n\|h\|^2)^k.
 \label{s:moment}
\end{equation}
Here $D=1$ in fixed dimension and $N$ may count all retained oscillator modes. One direct verification uses the full dilation. Passive rotations preserve total number. Conjugating $N$ by the squeezes gives a bounded-coefficient number form, an $O(D)$ constant and terms $\sum_i c_i a_i^2$ and their adjoints. On an $l$-particle sector the norm of the pair annihilation sum is at most $C(l+D+1)$. Commuting it with its adjoint gives $\sum_i|c_i|^2(4a_i^\dagger a_i+2)$, and iteration of the resulting squared-norm recursion runs from $l$ to $l-2$. Each application shifts number by at most two, giving the moment estimate by expansion for even powers and interpolation for the rest. Binomial and Poisson moments obey the stated bound. Fixed-dimensional extra noise can use a finite distribution of displacements.

For decoding in a group of size $m$, let $N$ now refer to that group and let $d\Gamma$ denote a sum of identical one-site operators. In the number basis, with $0$ the reference direction and $i,k$ transverse,
\begin{align}
 d\Gamma(\pp 0)&=m-N,\quad
 d\Gamma(\ket i\bra k)=a_i^\dagger a_k,\nonumber\\
 d\Gamma(\ket 0\bra i)&=\sqrt{m-N}\,a_i .
 \label{s:decode}
\end{align}
Measure only the overflow event and output the reference on failure. For a target $(c,v)$ with $c=\sqrt{1-\|v\|^2}$, these identities compare the loss to the expected displaced number
\begin{equation}
 \left\langle \sum_i(a_i-\sqrt m\,v_i)^\dagger(a_i-\sqrt m\,v_i)\right\rangle.
 \label{s:displaced}
\end{equation}
Put $L_*=1+D+n\|h\|^2$. On $N\le m$ the absolute error is bounded in expectation by a constant times
\begin{equation}
 \|v\|^2 L_* +\sqrt m\|v\|^3\sqrt{L_*}
       +\|v\| L_*^{3/2}/\sqrt m .
\end{equation}
The three contributions come from the two number blocks, $1-c$, and $\sqrt m-\sqrt{m-N}\le N/\sqrt m$, using Cauchy--Schwarz. The omitted terms at and above the cutoff are $O(L_*^2/m)$ when $\sqrt m\|v\|\le C\sqrt{L_*}$. For example bound the off-diagonal transition across the cutoff by the arithmetic mean of the two shell probabilities times $O(\sqrt m\|v\|\sqrt{N+1})$ and use Eq.~\eqref{s:moment}. These bounds also apply to the loss in any unit transverse direction after rotating the reference to the target by the minimal plane rotation. Its transverse block is $I-vv^T/(1+c)$ and its reference component is $-v^T$. This yields the matrix statement of Theorem 2 by polarization. A different smooth local frame gives the same limiting statement when the frames agree at zero.

For the linear surrogate, set $u=J_jh$ and normalize the vector $y_j(0)+E_j(0)u$ to obtain $y_j^*(h)$. Then $\|v\|\le C\|h\|$. Replacing the compressed input by the coherent input in Eq.~\eqref{s:displaced} costs $O(\|h\|L_*)$ by the norm bound and the second moment. Its mean mismatch from $\sqrt{m_j}\,v$ contributes $O(n\|h\|^6)$ to the number. Thus the trace-optimal loss for this construction differs from $\tr\ph(G_n^T G_n)$ by at most
\begin{equation}
 C\big(\|h\|L_*+L_*^2/n+n\|h\|^6\big)
 \label{s:decodeerror}
\end{equation}
on a fixed small neighborhood. In fixed dimension this is $o(1)$ on the stated ball. The actual $C^2$ target differs from its surrogate by $O(\|h\|^2)$ there. For any two unit targets the difference of the square roots of their losses is bounded by the operator norm of the difference of their orthogonal projectors, by the triangle inequality in Hilbert--Schmidt norm applied to $\sqrt\rho$. This completes the replacement because $\sqrt n r_n^2=o(1)$. The same reasoning for each transverse direction applies to Eq.~\eqref{s:cone}.

\section{Trace asymptotics for the Galerkin propagator}\label{sa:wkb}
\subsection{Estimates used in the trace}
The smooth reference estimates and the forward and adjoint wave constructions are shared with Appendices~\ref{app:bounds} and \ref{app:ray}. They hold for an arbitrary smooth reference on the common interval before exchange compression. Induction in the differentiated energy estimate for the forward and reverse-time adjoint, integrating the dissipation to select an intermediate time and then propagating, gives
\begin{equation}
 \|U(t,s)^{(*)}\|_{L^2\to H^l}\le C_{l,T}\Lambda^l(t-s)^{-l/2}
 \quad(0\le s<t\le T).
 \label{s:smoothing}
\end{equation}
In the annulus argument the forward and backward pair returns the incident phase with a smooth transverse amplitude after a smooth band selection. Use this new amplitude for the next pair, summing over group labels, for any fixed finite number of pairs. Uniform $L^2$ stability bounds the accumulated error by $O(\Lambda^{-1})$ on each input wave, before the final input restriction. This yields the matrix powers in the following trace calculation.
\subsection{From moments to a trace}
First omit the chart, the input hyperplane restriction and the finite-rank corrections of the bands. Sum the diagonal elements of the $l$th power, $l\ge1$, over a transverse Fourier basis. On the annulus the error divided by $\Lambda^3$ is $O_{\delta,R,l}(\Lambda^{-1})$ and the leading sum is a Riemann integral. The trace over the two polarizations removes any local frame choice. Below the annulus the normalized contribution is $O(\delta^3)$. For a unit input mode $\psi_k$, Eq.~\eqref{s:smoothing} for the adjoint implies $\|U_j\psi_k\|\le C_l(\Lambda/|k|)^l$ at fixed $t_j>0$. For bounded positive weights, the diagonal of any positive integer power is at most a constant times the diagonal of the first power. Hence above $R\Lambda$ the normalized tail is bounded by $C_l R^{3-2l}$ with $l>3/2$ chosen in the smoothing estimate. The limiting integral has an exponentially decreasing tail by Eq.~\eqref{s:damp}.

Indicators can first be restricted to compact frequency sets. The trace cost of removing output frequencies beyond $R\Lambda$ obeys the same tail bound using forward smoothing on the adjoint input modes, or equivalently the row norms $\|U_j^*\psi_k\|$. Smoothly approximate the remaining indicator except in an arbitrarily small neighborhood of its compact null boundary. The rank of the difference there is at most the lattice count in the neighborhood times the polarization dimension, which after normalization can be made arbitrarily small by finite box coverings. The change of variables $\xi\mapsto q_t$ has determinant one. Chart and subspace restrictions in Eq.~\eqref{s:J} have bounded rank effects on the moments except for the scalar prefactor. Its square is $1+O(\Lambda^{-2})$ by the smooth reference energy balance, so the trace change from that scalar is $o(\Lambda^3)$. Finally approximate $f(s)/s$ uniformly on the common bounded spectral interval by polynomials. The normalized remainder is bounded by the approximation error times the bounded normalized first trace. This proves Eq.~\eqref{s:weyl}.

\section{Uniform control of the nonlinear remainder}\label{sa:joint}
We prove Theorem S2. Constants below may depend on the specified positive times and on smooth reference norms. They are independent of $K,\Lambda,n$. Use the linear surrogate of Appendix~\ref{sa:osc}.

\subsection{Uniform and random perturbations}
For $w=u(t;h)-u(t;0)$, the nonlinear energy cancellation gives
\begin{equation}
 \sup_{s\le T}\|w(s)\|^2+
 \nu\int_0^T\|\nabla w\|^2\dd s\le C\|h\|^2.
\end{equation}
For each fixed $t>0$ we claim that if $\Lambda^{5/2}\|h\|$ is sufficiently small,
\begin{align}
 \|w(t)-U(t,0)h/\sqrt2\|&\le C_t\Lambda^{5/2}\|h\|^2,\nonumber\\
 \|y_t(h)-y_t^*(h)\|&\le C_t\Lambda^{5/2}\|h\|^2 .
 \label{s:strong}
\end{align}
In Duhamel's formula pair the quadratic term with the backward adjoint acting on a unit vector. For $s\le t/2$ its gradient in $L^\infty$ is bounded by $C_t\Lambda^{5/2}$, using Eq.~\eqref{s:smoothing} and a Fourier split at $\Lambda$ with $l>5/2$. This gives the required early bound by integrating by parts against $w\otimes w$. For the later times choose $s_0\in[t/4,t/2]$ with $Y(s_0)=\|\nabla w(s_0)\|^2\le C_t\Lambda^2\|h\|^2$. Differentiated energy in three dimensions yields
\begin{equation}
 \dot Y\le C Y+C\nu^{-3}Y^3.
\end{equation}
To obtain this bound, use Sobolev interpolation on the cubic term. This gives $C\|\nabla w\|^{3/2}\|\Delta w\|^{3/2}$. Young's inequality absorbs the term with two derivatives. Since $\nu^{-3}Y(s_0)^2=O_t(\Lambda^{10}\|h\|^4)$, comparison bounds $Y$ by $C_t\Lambda^2\|h\|^2$ up to $t$. Now $\|w\otimes w\|_2\le C_t\Lambda^{3/2}\|h\|^2$, and the adjoint gradient in $L^2$ is bounded by $C_t\Lambda(t-s)^{-1/2}$. This is integrable. The chart has bounded first and second derivatives on bounded sets, proving the second claim.

For Eq.~\eqref{s:bayes} let $d_*=\dim\mathcal S\le C D$ by the first trace estimate. For every fixed integer $l$,
\begin{equation}
 \|v\|_{H^l}\le C_l\Lambda^l\|v\|,\qquad v\in\mathcal S .
\end{equation}
In fact $v=G_n^*b'$ with $\|b'\|\le\|v\|$, by inverting the expanding singular values only. Apply Eq.~\eqref{s:smoothing} to the adjoints in Eq.~\eqref{s:J} and note that the input projection subtracts only the smooth direction $b$. Forward stability preserves these estimates for $z_s=U(s,0)v/\sqrt2$. A Fourier split gives operator norms $C\Lambda^{3/2+l}$ for pointwise derivatives of order $l=1,2$ on this subspace. With $\sigma=a_n/\sqrt n$ and Gaussian $h$, each entry of $\nabla z_s(h)$ at a point has variance $\le C\sigma^2\Lambda^5$. A grid of mesh $\Lambda^{-3}$ has polynomial size. The union bound for Gaussian tails on the grid, followed by integration and interpolation using the second derivative, gives
\begin{equation}
 \big(\E\|\nabla z_s(h)\|_\infty^4\big)^{1/4}
 \le C\sigma\Lambda^{5/2}\sqrt{\log(2+\Lambda)} .
\end{equation}
Indeed the mesh remainder is at most $C\Lambda^{1/2}\|h\|$, whose fourth-moment norm is $O(\sigma\Lambda^2)$. Only a fixed-time estimate uniform in $s$ is needed. The equation for $w-z_s(h)$ has additional skew transport by $w$ and forcing $-\Pi_K(w\cdot\nabla z_s(h))$. Energy and Cauchy--Schwarz therefore give
\begin{align}
 \E\|y_t(h)-y_t^*(h)\|^2
 &\le C_t \sigma^4 D\Lambda^5\log(2+\Lambda).
 \label{s:random}
\end{align}
The quadratic chart remainder uses $\E\|h\|^4=O(\sigma^4D^2)$.

In the uniform and Gaussian cases respectively, the total squared target change weighted by the $m_j$, divided by $D$, is thus bounded by a constant times
\begin{equation}
  a_n^4\Lambda^8/n,\qquad
  a_n^4\Lambda^5\log(2+\Lambda)/n .
\end{equation}
For instance take $a_n$ equal to the corresponding diverging ratio $n/\Lambda^8$ or $n/[\Lambda^5\log(2+\Lambda)]$ raised to $1/16$. The square-root distance inequality of Appendix~\ref{sa:osc} makes the replacement negligible in both risks. Equation~\eqref{s:decodeerror} is $o(D)$ uniformly in the ball or in Gaussian expectation, since $a_n^3\sqrt{D/n}+a_n^4 D/n+a_n^6 D^2/n^2=o(1)$. The contribution from outside a fixed small neighborhood in the Gaussian case is negligible by the Gaussian tail and $\LL\le\sum m_j$. This proves the upper estimates.

\subsection{A dimension-controlled converse}
Use the linear surrogate throughout this step. Let $\tau_i>1$, $v_i$ and $b_i=(b_{ij})_j$ be the expanding singular values and right and left singular vectors of $G_n$. For the Gaussian statement use its own prior. For a lower bound on the ball use a smooth truncation of an isotropic Gaussian on $\mathcal S$ with width $\sigma'=a_n/(C_0\sqrt n)$, multiplying its density by $\zeta^2(\|h\|/r_n)$, with $\zeta=1$ up to $1/2$ and zero from one onward. Since $d_*\le C D$, choose $C_0$ large enough for normalization to be bounded below. Differentiating the square root of the density shows the directional score has second moment at most $C n/a_n^2$ in both cases. This also gives the ball lower bound at the Gaussian scale using Eq.~\eqref{s:random} for the truncated prior with fixed rescaling.

Only channels of risk $O(D)$ under the chosen prior need be considered. Use the smooth minimal rotation frames for the surrogate, whose unit-direction derivatives are uniformly bounded. For each $i$ form the combination
\begin{equation}
 A_i=\sum_j A_{E_j b_{ij}},\qquad
 T_i(h)=\ave{A_i^\dagger A_i}.
\end{equation}
Here $A$ is extended linearly to nonunit directions and uses the appropriate group normalization. Orthogonality in the direct sum and the number bound imply $\sum_i T_i\le\LL$. The expected commutator with its adjoint is at most one. For the frozen derivative $g_i=b_i^TBv_i$, purification and Cauchy--Schwarz give $|g_i|\le s(T_i)$. Thus by concavity,
\begin{equation}
 \E\LL\ge\sum_i\ph\big([(\E g_i)_+]^2\big).
 \label{s:scorebound}
\end{equation}

For clarity define $F_i=\sum_j\sqrt{m_j/n}\, b_{ij}^T E_j^TR_j y_j^*$.
Here $E_j$ is the moving surrogate frame. Orthogonality and positivity give $\sum_i |F_i|^2\le\LL/n$. Differentiating along $v_i$ gives
\begin{equation}
 \partial_{v_i}F_i=g_i-\tau_i+
 O\big(\|h\|+\sqrt{\LL/n}\big).
\end{equation}
To see the sign, in the differentiated frame terms replace $R_j$ by $y_j^*(y_j^*)^T$ at cost $O(\sqrt{\LL/n})$, and use $\partial E_j^T y_j^*=-E_j^T\partial y_j^*$. Variation of the resulting derivative from its value at zero costs $O(\|h\|)$ uniformly. By integration against the score,
\begin{align}
 \sum_i|\E\partial_{v_i}F_i|^2
 &\le C(n/a_n^2)\sum_i\E |F_i|^2
 \le C D/a_n^2 .
\end{align}
Hence $\sum_i|\E g_i-\tau_i|=o(D)$ by Cauchy--Schwarz. For a lower bound in Eq.~\eqref{s:scorebound} one may truncate $\E g_i$ from above at the bounded maximum gain. The function $x\mapsto\ph((x_+)^2)$ is Lipschitz there. This proves the lower estimate $\tr\ph(G_n^T G_n)-o(D)$. Theorem S1 and the first trace bound permit the converging ratios in place of their limits. This proves Theorem S2. \qed

\section{A uniform Fourier radius}\label{sa:analytic}
We include a direct estimate for the analytic case to specify the uniformity used in Eq.~\eqref{s:exponential}. It is a Galerkin version of exponential Fourier estimates for Euler regularity \cite{kv}. With $D_x=|\nabla|$, choose an integer $s\ge5$ and put $X=\|D_x^s e^{\rho D_x}u_K\|$, $Y=\|D_x^{s+1/2}e^{\rho D_x}u_K\|$, $Z=\|D_x^s u_K\|$. The zero mode is absent and $\sup Z\le C_T$ by Eq.~\eqref{eq:base}. The skew transport cancellation and nonpositive diffusion give
\begin{equation}
 \tfrac12\partial_t X^2\le C_s Z X^2+(\dot\rho+C_s\rho X)Y^2 .
 \label{s:gevrey}
\end{equation}
For the commutator at $k=p+q$, subtract $|q|^s e^{\rho|q|}$ from $|k|^s e^{\rho|k|}$. The polynomial difference times $e^{\rho|k|}$ is bounded using $C_s |p|(|p|^{s-1}+|q|^{s-1})$ and the exponential product weights. Including the derivative $|q|$ and using convolution gives $C_s X^2\sum |p| e^{\rho|p|}|\hat u_p|$. This sum is bounded by $C_s(Z+\rho X)$ since $e^x\le1+x e^x$. For the exponential difference use $\rho|p| e^{\rho|p|+\rho|q|}$ and split
$|q|\le |q|^{1/2}(|k|^{1/2}+|p|^{1/2})$.
The two terms are bounded by $C_s\rho X Y^2$ using the $\ell^1$ norms with weights $|p|$ and $|p|^{3/2}$ on the weighted velocity, each bounded by $C_s X$. This proves Eq.~\eqref{s:gevrey}. Taking $\dot\rho=-C_s\rho X$ with positive initial radius bounds $X$ on the whole interval by Gronwall and keeps $\rho$ uniformly positive. No assertion is made that this radius is numerically large near transition.

\section{The reverse order at onset}\label{sa:reverse}
At fixed $K,\Lambda$, differentiate Eq.~\eqref{s:J} at zero time and compress to $b^\perp$. The derivative of the radial projection contributes zero to the symmetric part on this initial subspace. For the Taylor--Green field the derivative of the scalar chart factor is $3\nu/2$ since $\Delta b=-3b$. Accordingly the coefficient of $t^2$ in the one-time trace is the sum of squares of positive eigenvalues of
\begin{equation}
 \mathcal A=-\Pi_K S_b\Pi_K+\nu\Delta+\tfrac32\nu I
\end{equation}
compressed to that subspace. This calculation interchanges neither the copy nor fluid limits.

For completeness this coefficient divided by $\Lambda^3$ has the same limit as Eq.~\eqref{s:startup}. Split at a fixed large radius $R\Lambda$ such that the exterior compression is negative. The matrix has finite shift range, so dropping cross terms has rank $O_R(\Lambda^2)$ and costs $O_R(\Lambda^2)$ in the trace by eigenvalue interlacing and the bounded positive spectrum. Inside, the spectrum is uniformly bounded. For each fixed power and each plane mode with $\delta\Lambda<|k|<R\Lambda$ away from a fixed-width boundary layer, the finite sequence of shifts changes each Leray symbol and scaled Laplacian by $O_{\delta,R}(\Lambda^{-1})$. The diagonal trace is therefore the spatial average of the corresponding power of the transverse compression of $-S_b-|\xi|^2I$ up to that error. Polynomial approximation of $(s_+)^2$, followed by $\delta\downarrow0$, yields the stated integral.

In the sector used in the computations there are eight coordinate reflections, four translations by an even number of $\pi$ shifts along distinct axes, and the exchange of $x,y$ combined with translation by $\pi$ in $z$. They generate 64 distinct torus isometries preserving $b$ with the corresponding vector action. The orthogonal projection is the group average. For a fixed polynomial of the interior compression, a nonidentity linear part contributes only from modes within bounded distance of its fixed subspace, hence $O_R(\Lambda^2)$ of them. A pure nontrivial translation has alternating phase with zero average on the parity classes. Its leading Riemann sums cancel, since the principal matrix is the same on each class. Compression by $b^\perp$ removes one direction. The identity alone contributes at leading order, giving $1/64$ of the full coefficient. This argument justifies the symmetry factor used for the onset comparison.

\section{Verifying the finite optimization}\label{sa:cert}
The following construction separates numerical search from verification of Eq.~\eqref{s:primal}. For $\alpha,b,z>0$, if
\begin{equation}
 \begin{pmatrix}
 a I-\alpha H&-bI\\
 -bI&D+zI
 \end{pmatrix}\succeq0 ,
\end{equation}
then every feasible cost is at least $\alpha r^2+2b\mu-a-z$ by taking the quadratic form on $(x,x_0)$. Put $\gamma=b^2/(\alpha z^2)$ and $a=\alpha(\eta+\gamma z)$. By the Schur complement it suffices that
\begin{equation}
 \eta I-H+\gamma z D(zI+D)^{-1}\succeq0 .
\end{equation}
This splits into two tridiagonal matrices indexed by even and odd weights. The resulting lower bound is
\begin{equation}
 \alpha(r^2-\eta)-(b-z)^2/z-2b(1-\mu).
\end{equation}
We search the top eigenvector of $H-\gamma zD(zI+D)^{-1}$ on the even weights, adjust $\gamma$ for the required response, then adjust $z$ so the normalized vector $(D+zI)^{-1}x$ has the desired overlap with $x$. Any successful pair of primal and dual certificates suffices regardless of the success of this search on other parameters.

The program stores two integer vectors for the primal and decimals interpreted as exact rationals for the dual. To check the primal, compare squared overlaps before normalization and use integer square-root lower bounds on the positive off-diagonal entries of $H$. To check the dual, use positive lower bounds on the sequential elimination pivots in each parity block. Diagonal entries and squared off-diagonal entries are rational. Each pivot uses a lower bound on the preceding pivot and outward rounding at scale $10^{38}$. The input cosines are enclosed by consecutive alternating Taylor polynomials through orders 10 and 12 at $\theta,2\theta$, with directed bounds propagated through integer powers. Integer square roots enclose $\mu$. All reported endpoints are rounded outwards to multiples of $10^{-10}$.

For Eq.~\eqref{s:mpfinite}, any test value of $z$ supplies a lower certificate. For the upper one choose $w$ as above using the upper enclosure of $R$, and set the mass of $P_0$ at $p_*$ to
\begin{equation}
 \left(\mu\sqrt w-\sqrt{1-\mu^2}\sqrt{1-w}\right)_+^2 .
\end{equation}
An upper bound on $\mu$ and upward rounding of the parenthesis give a feasible choice as long as this mass is at most $w$, which is checked. The two sign outcomes in the proof implement its response. The certificates apply to the specified rational $g_0$ and angle. They do not certify the numerical integration of the Navier--Stokes equations.

\section{An exact filter on the initial direction}\label{sec:harm}
An observable on $n$ copies has expectation polynomial of degree at most $n$ in the one-copy density entries \cite{brun}. Each entry in Eq.~\eqref{eq:input} is at most quadratic in the direction $\omega$, so the mean report has angular degree at most $2n$. We now determine the attainable precision at each degree.

Let $F_l$ be the orthogonal projection onto spherical harmonics of degree $l$, with $V_l=\int\|F_l\|^2\dd\mu$. Put $\lambda_l=l(l+d-2)$. Use normalized zonal harmonics $P_l(x)$ with $P_l(1)=1$, and let $D_l$ be the dimension of the corresponding space. In two dimensions $P_l(\cos\theta)=\cos l\theta$. Define
\begin{align}
 (a+bx)^n&=\sum_{s=0}^n w_s P_s(x),\qquad \eta_s=w_s/D_s,\nonumber\\
 P_s(x)P_l(x)&=\sum_t c_{sl}^t P_t(x).\label{eq:gegen}
\end{align}
These expansions only involve real polynomials. A stable positive recurrence for the first follows from $xP_s=p_sP_{s+1}+(1-p_s)P_{s-1}$, with $p_0=1$ and $p_s=(s+d-2)/(2s+d-2)$ for $s\ge1$. The same recurrence generates the second expansion.

\thm{C1}{Angular resolution}
For one real output $f$ of finite variance, the exact minimum risk is
\begin{align}
 R_n(f)&=\sum_{l\ge1}(1-I_l)V_l,\label{eq:filter}\\
 I_l&=\sum_{s,t=0}^n w_s c_{sl}^{t}\frac{2\eta_t}{\eta_s+\eta_t}.\label{eq:atten}
\end{align}
The conditional mean at the optimum is $\sum_l I_l f_l$. In particular, $I_0=1$, $I_l>0$ through $2n$ and $I_l=0$ above $2n$. Exact unbiasedness for all directions is possible for a continuous scalar precisely when the target contains no degrees above $2n$. Its minimum integrated variance then equals $\sum_{l=1}^{2n}(I_l^{-1}-1)V_l$.

\pff Write $\rho_\omega$ for the pure $n$-copy density, $\rho=\int\rho_\omega\dd\mu$, and $T f=\int f\rho_\omega\dd\mu$. Work on the support of $\rho$. For any POVM its first moment $M$ and second moment $S$ satisfy $S\ge M^2$, by integrating $(y-M)M_{\rm povm}(\dd y)(y-M)$. Measuring the spectral projections of $M$ attains equality. Minimizing the remaining quadratic gives the Personick equation \cite{personick}
\begin{equation}
 \J_\rho M=(\rho M+M\rho)/2=T f .
 \label{eq:personick}
\end{equation}
Thus the optimal mean is $T^*\J_\rho^{-1}Tf$, where $T^* M=\Tr(\rho_\omega M)$. The reduction of risk from the zero estimate is the inner product of $f$ with this mean.

For an orthonormal real harmonic basis $Y_{si}$, the vectors with coordinates $\sqrt{\eta_s}Y_{si}(\omega)$ have Gram kernel $(a+b\,\omega\cdot\omega')^n$ by the addition formula. They give an isometric representation of the input span, with $\rho$ diagonal and eigenvalues $\eta_s$. All are positive by the recurrence and $a,b>0$. The mean operator has integral kernel
\begin{equation}
 \sum_{s,t=0}^n \frac{2\eta_s\eta_t}{\eta_s+\eta_t}
 D_sD_t P_s(x)P_t(x),\qquad x=\omega\cdot\omega'.
\end{equation}
Its eigenvalue on degree $l$ is obtained by integrating against $P_l$. Orthogonality gives $\int P_s P_t P_l\dd\mu=c_{sl}^t/D_t$, proving Eq.~\eqref{eq:atten}. Products of harmonics through $n$ span the restrictions of all polynomials through $2n$, since each monomial can be split into two of degree at most $n$. This gives the stated support. For prescribed mean $f$, the minimum of $\Tr\rho M^2$ under $T^*M=f$ is attained by $\J_\rho^{-1}T\sum_l f_l/I_l$ on that support, by orthogonal projection in the $\J_\rho$ inner product. Subtract $\|f\|_2^2$ to conclude. \qd

\begin{figure*}[t]
\centering\includegraphics[width=0.96\textwidth]{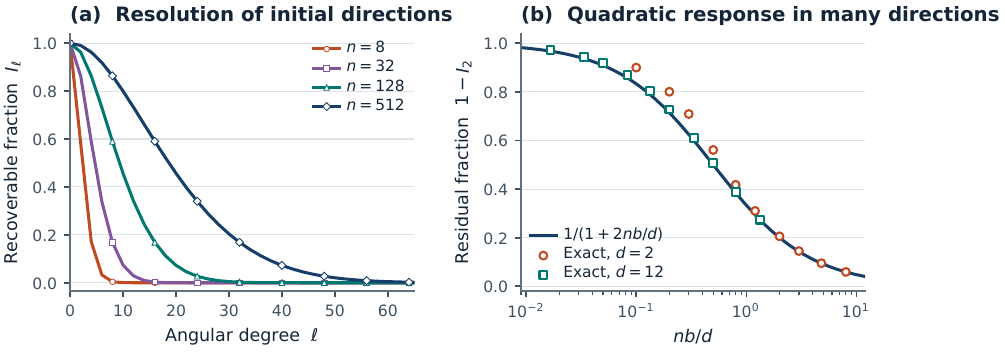}
\caption{Information as a function of the input, with $r=1/2$. (a) Exact fraction of the variance recovered for one circular harmonic. (b) The degree-two residual approaches the same curve in scaled copy count as dimension increases. The solid line is the lower bound for every dimension.}\label{fig:angular}
\end{figure*}
On the circle, let $p_j$ be the Laurent coefficients of $[a+b(z+z^{-1})/2]^n$. A complex Fourier basis gives
\begin{equation}
 I_l=\sum_{j\in\mathbb Z}\frac{2p_jp_{j+l}}{p_j+p_{j+l}},
 \label{eq:circle}
\end{equation}
where a zero denominator gives zero. This is a harmonic mean of overlapping random-walk probabilities. The hard limit $2n$ can greatly overstate the useful resolution [Fig.~\ref{fig:angular}(a)].

\subsection{A ceiling on the collective advantage}
Define the computable lower bound
\begin{equation}
 B_n(F)=\sum_{l\ge1}\frac{\lambda_l}{\lambda_l+4nb}V_l .
 \label{eq:B}
\end{equation}
Use $R_n^{\rm ind}$ for the infimum over measurements performed independently on individual copies with arbitrary joint classical postprocessing.

\thm{C2}{Common measurement for all outputs}
For an even vector of square-integrable targets,
\begin{align}
 B_n(F)&\le\sum_{l\ge1}(1-I_l)V_l\le R_n(F)\nonumber\\
 &\le R_n^{\rm ind}(F)\le
 \left(1+\frac{\pi^2 d}{4a(d-1)}\right)B_n(F).
 \label{eq:constant}
\end{align}
In particular, for $r\le1$ the ratio of risks is at most $1+\pi^2$. The bound holds for arbitrary evolution times at finite $K$, for any number of bands, and without a small-response approximation.

\pff For a smooth real test function $g$ and likelihood $p(y|\omega)$ use the score
$Z_g=\Delta_Sg+\nabla_Sg\cdot\nabla_S\log p$
on the sphere. Integration by parts gives
\begin{align}
 \E[(Y-f)Z_g]&=\int\nabla_S f\cdot\nabla_S g\dd\mu,\nonumber\\
 \E Z_g^2&\le\|\Delta_S g\|_2^2+4nb\|\nabla_S g\|_2^2 .
\end{align}
The first right side may equivalently be read as $-\int f\Delta_Sg$. For the second inequality differentiate the input vector in a unit tangent direction. Its squared derivative norm is $nb$, and Cauchy--Schwarz for each effect bounds the classical Fisher information by $4nb$. One may dominate all outcomes by the trace measure. The likelihood is a smooth polynomial, with vanishing first derivative at a zero. The calculation is a spherical form of a Bayesian information bound \cite{tsang}. Set $g_l=f_l/(\lambda_l+4nb)$ through a finite degree and take limits. Cauchy--Schwarz yields Eq.~\eqref{eq:B}. Applying the result one harmonic at a time gives the first inequality. The separate scalar optima lower bound the joint risk.

For the upper bound use the continuous rank-one POVM with vectors $\ket{0}+\sqrt d\ket{v}$ against uniform $\dd\mu(v)$. The identity resolution follows from isotropy. A sample $v$ has mean $c\omega$ with $c=2\sqrt{ab/d}$. Normalize the sample average to a line $\hat\omega$, using an independent uniform line at zero. Its acute angle $\theta$ from the true line satisfies
\begin{equation}
 \E\theta^2\le\frac{\pi^2}{4}\E\sin^2\theta
 \le \frac{\pi^2 d}{16nab}.
\end{equation}
Indeed the squared distance of $c\omega$ from the estimated line is at most the squared error of the sample average.

Use the posterior mean given this line. The construction is orthogonally equivariant, so distinct harmonic degrees contribute orthogonally. For degree $l$ the posterior error is no larger than either $V_l$ or the error of simply evaluating $F_l$ at $\hat\omega$. Given the acute angle, the shortest lifted arc starts at a uniform point with uniform tangent direction. At every distance along the arc its position and tangent retain that law. Integrating the directional derivative and using Cauchy--Schwarz bounds the latter error by $\E\theta^2\,\lambda_l V_l/(d-1)$. Evenness removes the sign ambiguity. Summing and using $\min(1,Cx)\le(1+C)x/(1+x)$ for $x=\lambda_l/(4nb)$ proves the result. \qd

The same samples can serve all times. The scalar formula itself needs no exchange symmetry. For a general perturbation plane perpendicular to $u_*$ one can keep the signed direction of the sample average. Then $\theta\in[0,\pi]$ and $\theta\le\pi\|\bar v-c\omega\|/c$, using the acute-angle argument for $\theta\le\pi/2$ and $\|\bar v-c\omega\|\ge c$ otherwise. The same proof gives Eq.~\eqref{eq:constant} with the second term in parentheses multiplied by four for arbitrary $F$. Evaluating the posterior may itself involve many classical solutions. Equation~\eqref{eq:constant} concerns the ratio of risks at a fixed copy count. It does not bound gate complexity, or assert a risk ratio close to one for a particular problem.

\subsection{Finite joint optimization}
Suzuki's Bayesian Nagaoka--Hayashi bound can be computed by semidefinite programming \cite{suzuki}. For continuous vector targets we give an exact dual with a constraint for every candidate report. Project reports onto the compact convex hull $C$ of the range. This never increases the loss. With $Y$ now a Hermitian dual variable, the joint optimum is
\begin{align}
 R_n(F)&=\|F\|_2^2+\max_Y\Tr Y,\nonumber\\
 Y&\le \|y\|^2\rho-2\sum_j y_j T F_j\quad(y\in C).
 \label{eq:dual}
\end{align}
To see equality, minimize the linear cost in the second line integrated against a positive measure of prescribed total matrix $A$. The value as a function of $A$ is convex, homogeneous, and locally bounded for positive definite $A$. A supporting plane at the identity therefore exists. Homogeneity and testing a point mass give precisely the dual constraints. Weak compactness gives a minimizing POVM. In general the scalar sum need not attain this value.

\section{A strict two-copy advantage}\label{sec:sep}
Consider a uniformly unknown angle $\phi$ in an odd two-plane. The result below also applies to the eight angles $\phi=k\pi/4$ with equal weights. Subtract the prior mean of the scalar record and define
\begin{align}
 g&=2\E f(\cos 2\phi,\sin 2\phi)^T,\quad s=|g|,\nonumber\\
 (w,z)^T&=\E f(\cos4\phi,\sin4\phi)^T,\quad
 W_4=\begin{pmatrix}w&z\\z&-w\end{pmatrix}.
\end{align}
Let $m=\|W_4\|_{\op}$, $T_0=\sqrt{a^2+b^2/2}$, $D_0=b/\sqrt2$, $\beta=b^2/4$ and $\kappa=T_0D_0/(T_0^2+\beta)$. With $Z,X$ the real Pauli matrices, set
\begin{align}
 M_e&=\begin{pmatrix}0&\kappa g^T\\\kappa g&W_4\end{pmatrix},&
 M_o&=(g_1Z+g_2X)/2,\nonumber\\
 M&=M_e\oplus M_o,&
 \rho&=\diag(T_0^2,\beta,\beta,ab,ab).\label{eq:block}
\end{align}
Only the second and fourth harmonics affect $M$. Higher degrees can still contribute to the variance.

\thm{C3}{Separable measurement witness}
The two-copy optimum is $\E f^2-\Tr\rho M^2$. Let $\gamma=\dist(\sigma(M_e),\sigma(M_o))$. If $s\gamma>0$, every separable POVM on the two copies has strictly larger loss. In particular, with $F_{\max}=\sup |f|<\infty$,
\begin{align}
 A_0&=\kappa s a/T_0,\quad c_0=\sqrt2 T_0/a+2b/a,\nonumber\\
 C_0&=\frac{(F_{\max}+m)(1+c_0)}{\sqrt2\,\gamma^2},\nonumber\\
 R_2^{\rm sep}-R_2&\ge
 \lambda_{\min}(\rho)
 \left(\frac{2A_0}{1+\sqrt{1+4 C_0 A_0}}\right)^2 .
 \label{eq:sep}
\end{align}
The class includes adaptive protocols that measure the copies individually. For unbounded square-integrable records one may replace $F_{\max}$ by $\|\rho^{-1/2}(Tf)\rho^{-1/2}\|_{\op}$ using posterior-mean reports.

\pff With $\ket{1},\ket{2}$ a real basis of the plane, introduce
\begin{align}
 U&=\big[a\ket{00}+b(\ket{11}+\ket{22})/2\big]/T_0,\nonumber\\
 X_1&=(\ket{11}-\ket{22})/\sqrt2,\quad
 X_2=(\ket{12}+\ket{21})/\sqrt2 .
\end{align}
In these coordinates the even component of the two-copy vector is $(T_0,D_0\cos2\phi,D_0\sin2\phi)$. In the symmetric $01,02$ basis its odd component is $\sqrt{2ab}(\cos\phi,\sin\phi)$. Sign averaging kills the cross terms. Direct substitution in Eq.~\eqref{eq:personick} proves Eq.~\eqref{eq:block} and the risk formula.

Compress locally to three dimensions. A separable POVM can be refined into real rank-one products for this experiment. Replace each local positive factor by its real part, preserving completeness and all probabilities on the real product states, then resolve it spectrally. Absorb weights into product vectors $\xi=(p_0,p)\otimes(q_0,q)$ with $p,q\in\R^2$. Sums below include integrals. Define
\begin{equation}
 \alpha=p_0 q_0,\quad S=p\cdot q,\quad R=|p||q|,\quad
 \ell=|\alpha|R+\alpha S .
\end{equation}
The projection $\xi'$ onto the signal support has coordinates $(v_0,v,z_o)$ with
\begin{align}
 v_0&=(a\alpha+bS/2)/T_0,\quad |v|=R/\sqrt2,\nonumber\\
 z_o&=(p_0 q+q_0p)/\sqrt2,\quad |z_o|^2\ge\ell.
\end{align}
The identity for $|v|$ follows by squaring the two traceless coordinates. In addition $\ell\le 2|\alpha|R\le c_0(v_0^2+|v|^2)$. Completeness gives $\sum\alpha^2=1$ and $\sum\alpha S=0$, hence $\sum\ell=\sum|\alpha|R$.

For reports $y$ define $e=(M-y)\xi'$, $L_0=\sum\|e\|^2$. Completing the square in Eq.~\eqref{eq:personick} gives excess risk $\delta=\sum\|\rho^{1/2}e\|^2$. Distances of $y$ from the two spectra sum to at least $\gamma$. Weighting their squares by the two component norms shows
\begin{equation}
 \|e\|^2\ge\ell\,\gamma^2/(1+c_0).
\end{equation}
The last two rows of the even block give $\kappa s|v_0|\le\|e\|+(F_{\max}+m)R/\sqrt2$ after clipping reports. Multiply by $|\alpha|$, sum, and use $\sum\alpha v_0=a/T_0$. This yields $A_0\le\sqrt{L_0}+C_0L_0$. Solving and using $\delta\ge\lambda_{\min}(\rho)L_0$ proves Eq.~\eqref{eq:sep}. \qd

The completeness relation in the full product space is essential. A restriction to symmetric product vectors alone would miss admissible separable effects. Earlier lifted-state and double-trine problems use different ensembles or different losses \cite{shor,chitambar}. Equation~\eqref{eq:sep} does not infer a separable gap merely from an entangled eigenvector.

\subsection{An evolving Taylor--Green example}
Use the common plane and the three records of Eqs.~\eqref{eq:basis} and \eqref{eq:exact0}.
For $r=1/2$ we have $a=4/5$, $b=1/5$ and $\kappa=2\sqrt{33}/67\simeq0.17148$. For each scalar $s>0$, $W_4=0$ initially, so $\gamma/s=1/2-\kappa$. The two-copy risk divided by the prior variance is exactly $1341/1675$. Appendix~\ref{app:sep} gives a lower bound of $0.00030$ on the additive increase of this ratio under separable measurements. This certificate may substantially underestimate the actual excess.

For either prior the product of $s^2$ and the determinant of $M_e\otimes I_2-I_3\otimes M_o$ is real analytic in time. Compactness of the angular domain and local analytic dependence of the finite-dimensional flow justify integration. The product is nonzero at zero. Its zeros are isolated, with finitely many on every compact time interval. Thus \emph{all three scalar tasks exhibit a strict collective advantage at every time except possibly a discrete set}, for every fixed $K\ge3$ and $\nu>0$. This statement places no uniform positive lower bound on the size of the gap over long times. The three optimal spectral measurements can differ.

\subsection{Exact simultaneous risk on a circle}
There is a closed solution to the joint problem when the fourth angular moments $(w,z)$ vanish for every centered output. This includes all three records at $t=0$. Form a matrix with rows $g_j^T$ and let $s_1\ge s_2\ge0$ be its singular values, padding by zero. Then the maximum recoverable sum of variances at $n=2$ is
\begin{align}
 \|F\|_2^2-R_2(F)&=\tfrac12ab\,s_1^2+T_0^2 D_0^2
 \max_{\substack{x_i\ge0\\ x_1+x_2=1}}
 \sum_{i=1}^2\frac{s_i^2 x_i}{T_0^2x_i+\beta} .
 \label{eq:twojoint}
\end{align}
The formula uses centered $F$. If $s_1>0$ the maximizing allocation is $x_i=(c s_i-\beta)_+/T_0^2$ with $c$ set by normalization.

To prove this, first resolve parity, then refine into real rank-one effects and use posterior means. The odd block is a qubit Bayesian estimation problem \cite{albarelli,zhao}. A rank-one outcome in this block has a real unit Bloch direction. The optimal gain is the largest squared singular value times $ab/2$, attained along its right singular axis. In the even block an effect vector $(u,v)$ with $v\in\R^2$ has probability $T_0^2u^2+\beta|v|^2$ and unnormalized posterior first moment $T_0D_0u\,Gv$, where $G$ is the row matrix. Resolve $v$ into the right singular axes. Assign to axis $i$ a share $v_i^2/|v|^2$ of $u^2$, pairing signs to cancel off-diagonal entries. This keeps the gain and the summed diagonal unchanged and yields a complete diagonal resolution. For fixed axis, the gain is proportional to the perspective $u^2v_i^2/(T_0^2u^2+\beta v_i^2)$, which is concave and homogeneous in the two squares. Combining all its weights gives the upper bound in Eq.~\eqref{eq:twojoint}. It is attained by the two signs of $(\sqrt{x_i},\pm e_i)/\sqrt2$ on each axis. Differentiation gives the stated allocation.

For $E$ and $\Pi$ in Eq.~\eqref{eq:exact0}, rescale the centered records to unit second-harmonic amplitudes. The total prior variance is one. At $r=1/2$ the two scalar optima sum to $0.800597\ldots$ while Eq.~\eqref{eq:twojoint} gives $0.881176\ldots$. Even with unrestricted collective measurements, demanding both records from the same two copies has a measurable cost.

\section{Simultaneous measurement in many directions}\label{sec:many}
For fixed $K$ and time, symmetry and analyticity imply
\begin{equation}
 F(h)=F(0)+(h^TH_jh)_{j=1}^q+O(\|h\|^4) .
 \label{eq:quad}
\end{equation}
Each $H_j$ is half the initial-data Hessian. The trace part of each quadratic is known on the sphere. Remove it, divide the rest by its root-mean-square eigenvalue, and omit zero rows. Denote the resulting matrices by $A_j$. They obey $\Tr A_j=0$, $\Tr A_j^2=d$. Write
\begin{align}
 f_j(\omega)&=\omega^T A_j\omega,\qquad V=\E f_j^2=2/(d+2),\nonumber\\
 C&=\max_j\sum_{i<j}\|[A_i,A_j]\|_{\hs}/\sqrt d,\nonumber\\
 G(x)&=\frac{d}{d+2x},\qquad \mu_b=nb .
\end{align}
The order in $C$ may be chosen before measurement. Each $f_j$ has pure degree two.

\thm{C4}{Uniform simultaneous precision}
Every individual risk is at least $VG(\mu_b)$. A single joint measurement achieves for every $j$
\begin{equation}
 \frac{R_j}{V G(\mu_b)}
 \le (1+2/d)\left(1+\frac{\sqrt{2(d+2)}}{d}C\right).
 \label{eq:meter}
\end{equation}
In particular the simultaneous optimum for any fixed positive weighting has the scalar leading constant when $C=o(\sqrt d)$, uniformly in $n,b$. With $nb/d\to\alpha$ the residual fraction tends to $(1+2\alpha)^{-1}$. These are errors relative to the prior fluctuations. The prior mean is known.

\pff The lower bound is Theorem C2 with $\lambda_2=2d$. Measure the reference versus its orthogonal complement on each copy. Given $m\sim{\rm Bin}(n,b)$ successes, there remain $m$ copies of $\ket{\omega}$. For a single target, measure $A_j$ on each and multiply the sample mean by $c_m=2m/(d+2m)$. At $m=0$ report zero. The conditional integrated variance of the sample mean about the true value is $(1-V)/m$. This gives exactly $VG(m)$ after shrinkage. For the tangent-only model the score proof at $b=1$ gives the same lower bound and proves conditional optimality. Measuring the reference can lose information when $b<1$, as Sec.~\ref{sec:sep} shows.

Weak measurements of collective observables have been used to study the macroscopic limit \cite{pointer}. For simultaneous readout use independent centered Gaussian pointers with position variance $\sigma^2$ and momentum variance $1/(4\sigma^2)$, in units $\hbar=1$. At step $j$ couple pointer $j$ by
\begin{equation}
 \exp(-i\bar A_j\otimes P_j),\qquad
 \bar A_j=m^{-1}\sum_{k=1}^m A_j^{(k)}.
\end{equation}
Report $c_m$ times each pointer position. The marginal for $j$ is obtained by discarding all earlier reports. Tracing their momenta amounts to rotating each factor by the same random unitary, a product of $\exp(-ip_i A_i/m)$. Denote the resulting conjugate of $A_j$ by $A'_j$. For that marginal the pointer adds independent position noise to a spectral measurement of the rotated mean.

For $A=A_j$ and $A'=A'_j$, the real-sphere fourth moment gives
\begin{align}
 \E_\omega(\omega^T A'\omega)^2&\le V,\nonumber\\
 \E_\omega f_j(\omega)\,\omega^T A'\omega
 &= V\left(1-\frac{\|A'-A\|_{\hs}^2}{2d}\right).
\end{align}
Here $A'$ can be complex Hermitian. Its real part has no larger Hilbert--Schmidt norm, and $\E_\omega\omega^T (A')^2\omega=1$. The two formulas show that the additional risk is at most
\begin{equation}
 c_m^2\sigma^2+c_m V\,\E_p\|A'-A\|_{\hs}^2/d .
\end{equation}
Telescope the successive conjugations as isometries applied to the original $A$, then use the integrated commutator and the triangle inequality in $L^2(p)$. The last mean divided by $d$ is at most $C^2/(4m^2\sigma^2)$. Optimizing the two terms gives relative overhead $C\sqrt{2c_m(d+2)}/d$ over $VG(m)$. Commuting matrices use a common spectral measurement. Finally,
\begin{align}
 \E G(m)-G(\mu_b)
 &=\frac{4d}{(d+2\mu_b)^2}\E\frac{(m-\mu_b)^2}{d+2m}\nonumber\\
 &\le (2/d)G(\mu_b)[1-G(\mu_b)] .
\end{align}
This proves the uniform claim. \qd

Figure~\ref{fig:angular}(b) compares the scalar law with the exact recurrence. Classical shadows allow later queries of expectation values \cite{shadow,grier}. Here the list of observables is fixed before measurement and each error is compared with its own optimal mean-square risk under the real spherical prior.

Equation~\eqref{eq:meter} uses the average over real directions and permits nonzero operator norm commutators. Only a finite number of meters is required for a fixed list of targets. These ideal continuous measurements define POVMs, with no efficiency claim for their realization. For one quadratic the reference test alone puts the risk within $1+2/d$ of optimum using individual measurements. Thus the strict two-copy improvement of Sec.~\ref{sec:sep} can coexist with an arbitrarily small relative benefit at large $d$.

\section{Calibration at a symmetry point}\label{sec:local}
At a regular point of the real chart, a mean calibrated to first order with Jacobian $J$ has center covariance at least $JJ^T/(4n)$ by the ordinary information inequality. This matrix is attainable. Measure each copy in a real orthonormal basis whose vectors all overlap the reference, and form the score vector at zero. For basis vector $v$ the score is twice the ratio of its tangent coordinates to its reference coordinate. The score has covariance $4I$ and mean derivative $4I$. Multiply its sample average by $J/4$ and add the center value. At our symmetric reference $J=0$, so this entire first-order analysis yields zero.

Impose the exact reference and second-order calibration conditions of Sec.~\ref{u:local}, now retaining no quantum registers. The trace part of each response carries information about the radius.
\thm{C5}{Exact calibrated cost}
The least coefficient is
\begin{align}
 \NN_d(H)&=\inf_M\frac1d\Tr\int\|x\|^2 M(\dd x),\nonumber\\
 &\int M=I_d,\qquad \int x_jM(\dd x)=H_j .
 \label{eq:moment}
\end{align}
Here $M$ is a real positive operator measure on $\R^q$. Individual measurements suffice. The coefficient is at least $\sum_j\Tr H_j^2/d$, with equality precisely for pairwise commuting matrices. For $d=2$ write $H_j=\alpha_j I+V_{j1}Z+V_{j2}X$. With $\|\cdot\|_*$ the sum of singular values,
\begin{align}
 \NN_2(H)&=\|\alpha\|^2+\|V\|_*^2,\nonumber\\
 \NN_2(H)-\tfrac12\sum_j\Tr H_j^2
 &=\left(\sum_{i<j}\|[H_i,H_j]\|_{\op}^2\right)^{1/2}.
 \label{eq:nuclear}
\end{align}

\pff This is the specialization $T=I$ of the joint theorem in Sec.~\ref{u:local}. The commutator identity follows by expanding the two-column Gram determinant in Eq.~\eqref{u:plane}. To attain the cost with individual measurements, test each copy for its tangent component, apply the optimizing measure on success, and average all reports, including zeros on failure, before adding the reference value. The success probability is $b$ of Eq.~\eqref{eq:input}. The mean shift is $b\,(\omega^T H_l\omega)_l$ and cross terms cost $O(r^4)$ at fixed $n$. \qd
The qubit bound enters \emph{after} compression to the one-excitation space. To see the connection, consider the auxiliary state $(I+t_1 Z+t_2 X)/2$ near $t=0$. Equation~\eqref{eq:moment} gives the mean $\alpha+Vt$ on this family. For full column rank $V$, projecting $x-\alpha$ onto the range of $V$ can only lower the cost. Writing the projection as $V\hat t$ gives a locally unbiased estimate of $t$ with weight $V^TV$. Conversely, local unbiasedness at zero gives mean $t$ throughout this affine family, so $\alpha+V\hat t$ realizes the required moments with real effects. The symmetric logarithmic derivative information at the origin is $I$, so the attainable Gill--Massar bound \cite{gill,yamagata} is $(\Tr\sqrt{V^TV})^2=\|V\|_*^2$ for the centered cost. The direct proof above also covers rank-deficient $V$. Here the reports can take arbitrary real values subject to a first-moment constraint. Approximating the outcome distributions of sharp qubit observables imposes a different criterion \cite{bullock}.

For the plane in Eq.~\eqref{eq:basis} energy and dissipation commute initially. Flux is off diagonal. If each of $E$ and $\Pi$ is rescaled to unit scalar cost, the ratio of simultaneous to summed scalar costs is exactly $1+1/\sqrt2$. This comparison assigns the full $n$ copies separately to each scalar benchmark. It is distinct from comparing collective and separable measurements of the same task.

Appendix~\ref{app:robust} extends the lower bound to sequences with small calibration bias and nonzero center noise. The different leading costs in Theorems C4 and C5 follow from the loss requirements and the order of limits.

\subsection{A duality between the two experiments}
The same measurement geometry controls information gain at known radius and calibration at unknown radius. For a tuple $A$ define
\begin{equation}
 \Gamma_d(A)=\sup_{\E vv^T=I/d,\ |v|=1}
 \E\sum_j (v^T A_j v)^2 .
\end{equation}
With pairing $(A,H)=d^{-1}\sum_j\Tr A_j H_j$ one has
\begin{equation}
 \NN_d(H)=\sup_A\{2(A,H)-\Gamma_d(A)\}.
 \label{eq:polarity}
\end{equation}
Indeed refine a real POVM into unit rank-one directions with weights $d\,\dd p$. In the convex conjugate of Eq.~\eqref{eq:moment} the moment constraint is removed by optimizing over $H$. Pointwise maximization over reports gives $x_j=v^TA_jv$. Convexity and continuity from Appendix~\ref{app:robust} give the converse by biconjugation.

For \emph{any} centered even nonlinear record, write its degree-two projection as $(\omega^TA_j\omega)_j$ with traceless $A_j$. At $n=1$ the exact joint gain over a constant equals
\begin{equation}
 \|F\|_2^2-R_1(F)=\frac{4b}{(d+2)^2}\Gamma_d(A).
\end{equation}
Indeed, sign symmetry permits resolving the reference flag without loss. The tangent outcome $v$ reweights the prior by $d(v\cdot\omega)^2$, so its posterior mean is $(2v^TA_jv/(d+2))_j$. Thus a single optimization describes both problems, with the scalar trace terms added explicitly in calibration.

\section{Resolution and the flux boundary}\label{sec:high}
We now connect the response matrices to the spatial spectrum. Let $\Lambda=\sqrt{\Rey}$ and $K/\Lambda\to\infty$. Fix $0<c_-<c_+$ and take the entire exchange-odd solenoidal input space in
\begin{equation}
 k/\Lambda\in\A=\{\xi:c_-\le|\xi|\le c_+\}.
\end{equation}
Writing $V_\A$ for its Euclidean volume, $d\sim V_\A\Lambda^3$. Reality pairs opposite modes without changing the real dimension relative to complex Fourier counting. There are two polarizations, and exchange halves the count up to $O(\Lambda^2)$ modes. This scale keeps the viscous rate of the input perturbations finite. The Kolmogorov dissipation wave number plays no role in this choice.

For positive times assume a smooth Euler solution $u^0$ from $u_*$ on a fixed interval $[0,T]$. This is a short-time hypothesis. No inviscid regularity at the dissipation peak is assumed in the finite-$K$ experiments. Write $U(t,s)$ for the linearized velocity propagator about the viscous Galerkin reference $u$. With $v=U(t,0)h$ and $z=\int_0^t U(t,s)N(v(s))\dd s$, the first terms of the velocity are $u+v/\sqrt2+z/2$. In particular
\begin{align}
 h^TH_Eh&=\tfrac14\av{v,Wv}+\tfrac12\av{Wu,z},\nonumber\\
 h^TH_Dh&=\tfrac{\nu}{2}\av{v,Lv}+\nu\av{Lu,z}.\label{eq:feedback}
\end{align}
The terms containing $z$ matter at finite wave number. For total inviscid energy they cancel all variation in the tangent contribution beyond its initial value. For a high pass the smooth reference makes these terms small.

\subsection{Sharp and smoothed flux}
Use a high pass at radius $\kappa_0\Lambda$ with symbol $W_k=\mathbf1_{|k|>\kappa_0\Lambda}$ for zero width. At width $\Delta>0$ set
\begin{equation}
 W_k=w((|k|-\kappa_0\Lambda)/\Delta),
\end{equation}
where $w$ is monotone, Lipschitz, zero below $-1$ and one above $1$.

\thm{C6}{Boundary contribution}
At each fixed time on the specified interval and for a sufficiently wide fixed annulus containing the threshold, uniformly for $\Delta=o(\Lambda)$,
\begin{align}
 \frac{\Tr H_\Pi^2}{d}
 &=\Theta\left(\frac{\Lambda}{1+\Delta}\right),&
 \frac{|\Tr H_\Pi|}{d}&=O(1).\label{eq:width}
\end{align}
At $\Delta=\delta\Lambda$, $0<\delta<\kappa_0$, the coefficient is $O(1)$. Band energies and total dissipation have bounded coefficients, as does flux averaged over a fixed positive time interval, even for the sharp pass. At zero time for the sharp pass, any $c_-<\kappa_0<c_+$ gives
\begin{equation}
 \lim_{\Lambda\to\infty}\frac{\Tr H_\Pi^2}{d\Lambda}
 =\frac{\pi\sqrt3\,\kappa_0^4}{128 V_\A} .
 \label{eq:const}
\end{equation}
The same constant applies without exchange restriction using the corresponding dimension.

\pff Put $B=u\cdot\nabla$, $A=\nabla u$. The leading quadratic flux operator, pulled back by $U(t,0)$, is
\begin{equation}
 \tfrac14 P\big([B,W]-WA-A^TW\big)P .
 \label{eq:fluxop}
\end{equation}
Indeed the term $\av{Wv,N'(u)v}/2$ has this symmetric form since $B$ is skew. The remaining terms have $Wu$, $WN(u)$ or $N'(u)^*Wu$ as tests against $N(v)$ or $z$. They are negligible in operator norm to every inverse power of $\Lambda$ by smoothness and integration by parts. Appendix~\ref{app:bounds} details the estimates. The strain terms have bounded norm. For a shift $p$ the commutator contribution has block
\begin{equation}
 \tfrac i4(\hat u_p\cdot k)(W_k-W_{k+p})P_{k+p}P_k,
 \label{eq:cross}
\end{equation}
where $P_k$ is transverse projection. Its size is of order $\Lambda$ for a fixed shift crossing a sharp boundary. A macroscopic transition compensates this factor by the first difference.

For a fixed nonzero shift with $\hat u_p^0(t)\ne0$, take a spherical patch with both $|p\cdot \hat k|$ and $|\hat u_p^0\cdot\hat k|$ bounded below. Such a shift exists since Euler energy is conserved and nonzero. There are order $\Lambda^2$ lattice lines along the primitive direction of $p$ through the patch. Following steps of $p$ across the boundary, the changes telescope to one over $O(1+\Delta)$ steps. Their squared sum is at least a constant times $(1+\Delta)^{-1}$. The two transverse planes have an order-one overlap. Distinct shifts occupy distinct blocks. This yields the squared Hilbert--Schmidt scale $\Lambda^4/(1+\Delta)$ before pullback. The matching upper bound follows by counting the layer and using Lipschitz continuity. Appendix~\ref{app:bounds} proves that the odd projection and the two propagators preserve the order, and evaluates Eq.~\eqref{eq:const}.

For time averaging, use the exact identity
\begin{equation}
 \int_s^t\Pi_W\dd \tau=E_W(t)-E_W(s)+\int_s^tD_W\dd\tau .
\end{equation}
The endpoint energy Hessians are bounded and the integral of the dissipative quadratic is bounded by the linearized energy estimate. Reference feedback remains bounded. Dividing by a fixed $t-s>0$ proves the assertion. \qd

The divergence is in the coefficient of $r^2/n$ in Eq.~\eqref{eq:cal}. In the known-radius experiment a different normalization is required. Write
\begin{equation}
 S_j^2=d^{-1}\Tr(H_j-\Tr(H_j)I/d)^2 .
\end{equation}
The quadratic contribution to the prior variance is $2r^4 S_j^2/(d+2)$. For a sharp pass this scales as $r^4/\Lambda^2$. Thus a growing calibrated coefficient is consistent with shrinking absolute fluctuations of the angular prior.

\begin{figure*}[t]
\centering\includegraphics[width=0.95\textwidth]{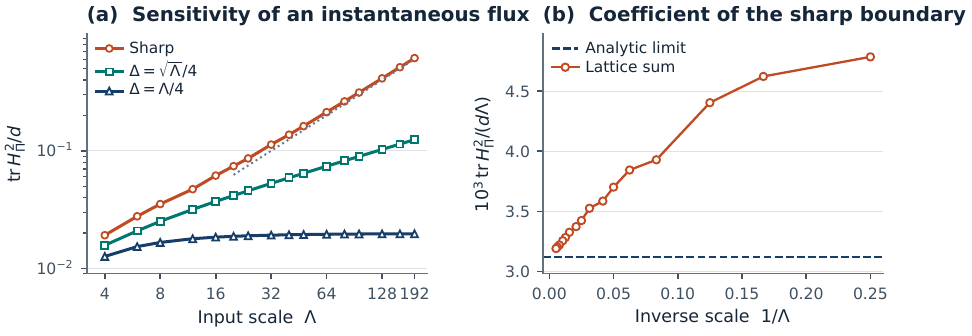}
\caption{Exact Fourier sums of the initial calibrated flux cost, before imposing exchange. The annulus is $[\Lambda/2,3\Lambda/2]$ and the cutoff is $\Lambda$. (a) Changing the half-width from zero to $\sqrt\Lambda/4$ and $\Lambda/4$ changes the asymptotic power from one to one-half and zero. The dotted line gives the leading sharp term. (b) The leading coefficient from crossing counts has no fitted parameters.}\label{fig:width}
\end{figure*}
\subsection{Polarization and simultaneous cost}
For a smooth radial weight $W_k=w(k/\Lambda)$ vanishing near zero and constant outside a compact set, consider $E_W,D,\Pi_W$. Follow the Euler trajectory $X_t(x)$, set $A_t=\nabla u^0(t,X_t)$ and $S_t=\sym A_t$. On $\xi^\perp$ propagate the transverse map $B_t$ from the identity by
\begin{align}
 \dot q_t&=-A_t^Tq_t,\qquad q_0=\xi,\nonumber\\
 \dot B_t&=-A_tB_t+2\hat q_t\hat q_t^TA_t B_t-|q_t|^2B_t.
 \label{eq:ray}
\end{align}
Here $\hat q=q/|q|$. Define the following real two-dimensional matrices on the initial polarization plane, with $w=w(q_t)$ and $\dot w=\nabla w(q_t)\cdot\dot q_t$,
\begin{align}
 A_E&=\tfrac14 w B_t^TB_t,\qquad
 A_D=\tfrac12 |q_t|^2 B_t^TB_t,\nonumber\\
 A_\Pi&=\tfrac14 B_t^T(\dot w I-2 w S_t)B_t .
 \label{eq:symb}
\end{align}
In particular, the factor from viscosity in the derivative of $A_E$ cancels weighted dissipation.

\thm{C7}{Polarization law}
With normalized integration over initial position and $\xi\in\A$,
\begin{equation}
 \lim \NN_d(H_E,H_D,H_\Pi)
 =\E_{x,\xi}\NN_2(A_E,A_D,A_\Pi).
 \label{eq:weyl}
\end{equation}
The same assertion holds for subsets, finite lists at smooth times and fixed linear combinations. The limiting joint excess of energy and dissipation at one time vanishes. For Taylor--Green flow and a weight equal to one on an open radial subinterval of the annulus, the limiting excess for energy and flux is strictly positive for all sufficiently small fixed $t>0$.

The short-wave equations in Eq.~\eqref{eq:ray} are related to classical stability theory \cite{lh,sf}. The step needed for Eq.~\eqref{eq:weyl} is simultaneous approximation of the response matrices in normalized Hilbert--Schmidt norm. Separate eigenvalue laws would discard the orientation of their polarizations. Appendix~\ref{app:ray} proves this assertion.

\subsection{A joint limit for the actual nonlinear records}\label{sec:jointlimit}
Theorem C4 also applies beyond a formal derivative at fixed resolution. Consider the preceding energy, dissipation and either sharp or smooth flux, one of each, at a fixed smooth time. Assume $\inf S_j>0$. For small fixed times and a smooth high pass with a plateau and a transition within the annulus, the condition follows from the nonconstant symbols at zero and continuity. For sharp flux it follows from Theorem C6. For energy with a sharp high pass one can also use smooth approximation as in Appendix~\ref{app:ray}. The normalized commutator sum $C$ stays bounded. In each pair one rescaled matrix has bounded operator norm and the other has Hilbert--Schmidt norm $\sqrt d$.

\thm{C8}{Nonlinear fluctuation error}
Suppose $r^2 K^6\to0$ and the above hypotheses hold. For each record let $V^{\rm full}_j$ be its exact angular variance. Uniformly for any sequence of positive copy counts, the scalar optima obey
\begin{align}
 V^{\rm full}_j&=\frac{2r^4 S_j^2}{d+2}(1+o(1)),\nonumber\\
 R_n(F_j)&=V^{\rm full}_j\frac{d}{d+2nb}(1+o(1)).
 \label{eq:full}
\end{align}
One joint procedure attains these leading errors simultaneously. At zero time the statement for a high pass above the reference, $D$ and flux holds without shrinking $r$ since symmetry removes the entire odd part of polynomials of degree at most three, provided the stated variance and commutator conditions hold.

\pff Appendix~\ref{app:rem} bounds the angular gradient of the remainder in Eq.~\eqref{eq:quad} by $O(r^4 K^6)$, uniformly in direction. Spherical Poincar\'e then gives an $o(1)$ relative root-mean-square remainder after centering. Its degree-two projection is also small. Equation~\eqref{eq:B} on degree two gives the required lower bound. To retain the leading constant for arbitrarily large $n$, a procedure that simply drops the remainder is insufficient. Set $\epsilon=r^2 K^6$ and reserve $\lfloor\epsilon n\rfloor$ copies for the centered remainder, using the common measurement of Theorem C2. Its risk is bounded by a constant times
\begin{equation}
 r^8 K^{12}\min\{1/d,1/(b\lfloor\epsilon n\rfloor)\},
\end{equation}
where the second entry is infinite for zero copies. This follows from Eq.~\eqref{eq:B} and the squared gradient bound. Dividing by $r^4/(d+2nb)$ gives $O(\epsilon)$ uniformly, including the case $\epsilon n<2$. On the rest use Theorem C4. Add known means and apply the triangle inequality in mean square. \qd

The smallness condition is sufficient and restrictive. For fixed residual fraction $0<\eta<1$, the leading copy threshold is $(\eta^{-1}-1)d/(2b)$. The radius dependence is material. Holding $r$ fixed while increasing $\Rey$ at positive time is not justified by Eq.~\eqref{eq:full}.

\section{Readout tests and resolution limits}\label{sec:num}
We solve the unforced three-dimensional system at $\Rey=1600$ for every trajectory and variation. The quantum part is evaluated by matrix algebra and exact optimization identities. There is no hardware noise model. We use the two directions of Eq.~\eqref{eq:basis} except for the full annular count. The three spatial records are defined just above Eq.~\eqref{eq:exact0}.

\subsection{Nonlinear transfer of angular power}
\begin{figure*}[t]
\centering\includegraphics[width=.965\textwidth]{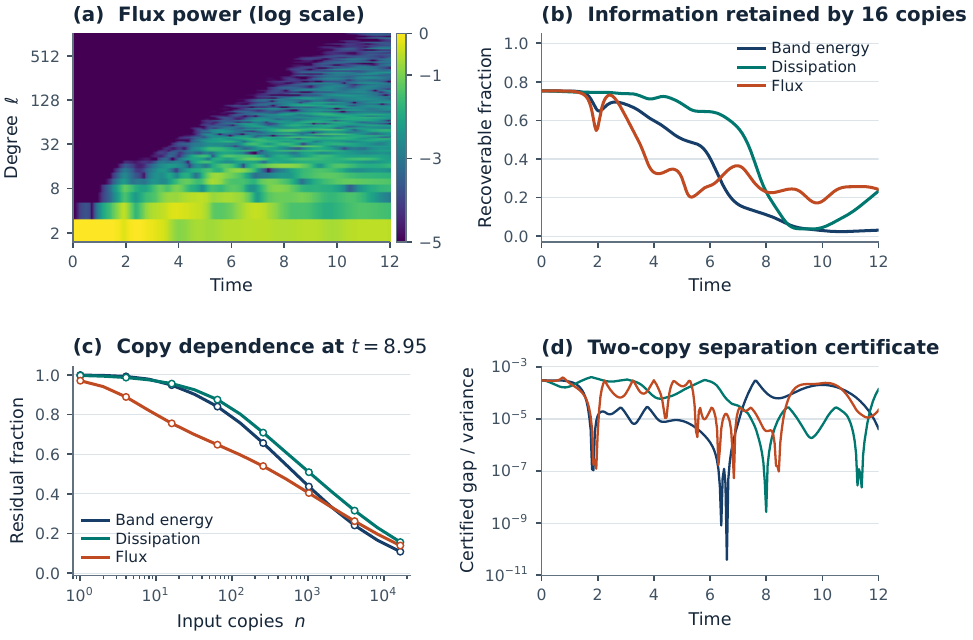}
\caption{Response to a perturbation of radius $1/2$. (a)--(c) Nonlinear trajectories at $K=9$ on 1024 directions modulo sign. (a) Base-ten logarithm of the fraction of flux variance at each even degree, clipped below $-5$. (b) Fractions of prior variance recovered by the respective optimal scalar measurements. (c) The same calculation at a fixed time as copy count varies. Open points use half the angular grid. (d) Separate calculation at $K=63$ for an exact discrete prior on eight probes. Curves show lower bounds on the relative increase in scalar risk for separable measurements. The three colors denote the same outputs in (b)--(d). A small bound can reflect near-coincidence of the two spectra.}\label{fig:nonlin}
\end{figure*}
A circle of initial conditions gives a direct way to determine whether the hard cutoff or attenuation below it is more important. Use $r=1/2$ and solve the nonlinear equations separately for each direction. In Fig.~\ref{fig:nonlin} the Fourier decomposition is in $\phi$ at fixed physical time. At $K=9$ and $t=4$, the angular variance fractions above degree 32 for $E,D,\Pi$ are all below $0.00012$. Yet 16 copies recover only $0.599,0.713,0.331$, respectively. The loss here is almost entirely from the attenuation of accessible degrees. At $t=8.95$ the fractions above degree 32 have reached $0.345,0.409,0.325$, respectively. A growing part of each output is orthogonal to every conditional mean available from 16 copies.

These are quadrature estimates of a continuous prior. Angular and spatial resolution require independent checks. We use the real discrete Fourier transform modulo sign, counting conjugate frequencies twice and the Nyquist bin once. At $K=9$ doubling from 512 to 1024 directions modulo sign changes the recoverable fractions for $n=16$ by less than $0.00016$ at $8.95$ and $0.0147$ at $12$. At $12$ up to $9.4\%$ of the sampled variance remains in the upper half of resolved frequencies, so the late-time curves should be interpreted cautiously.

At $K=31$ the corresponding $t=4$ fractions are $0.2965,0.7115,0.4979$. The change from 64 to 128 directions is below $0.00004$ for each. Thus the ordering of energy and flux changes with the spatial cutoff even when angular sampling appears stable. At $8.95$ doubling this grid changes a fraction by as much as $0.0140$. These calculations probe the individual Galerkin dynamics and provide no evidence for a universal ordering in turbulent flow.

For a prior on eight directions there is no angular quadrature approximation. At $K=63,t=4$ the normalized two-copy scalar risks are $0.89178,0.81146,0.80060$ for $E,D,\Pi$. The respective numerical estimates of the certified increases from Eqs.~\eqref{eq:sep} and \eqref{eq:strong}, taking the larger bound, are $1.48\,10^{-5},7.34\,10^{-5},3.07\,10^{-4}$. These numbers use approximate trajectories. At $K=31$ doubling the time-step rate from 120 to 240 changes the three normalized risks by less than $0.000020$ at $t=4$ and $0.0011$ at $8.95$. Only the analytic statements and the initial certificate are independent of integration error. A discrete prior can alias higher degrees into visible ones and should not be substituted for the continuous experiment.

\subsection{Joint curvature through the dissipation maximum}
\begin{figure*}[t]
\centering\includegraphics[width=.985\textwidth]{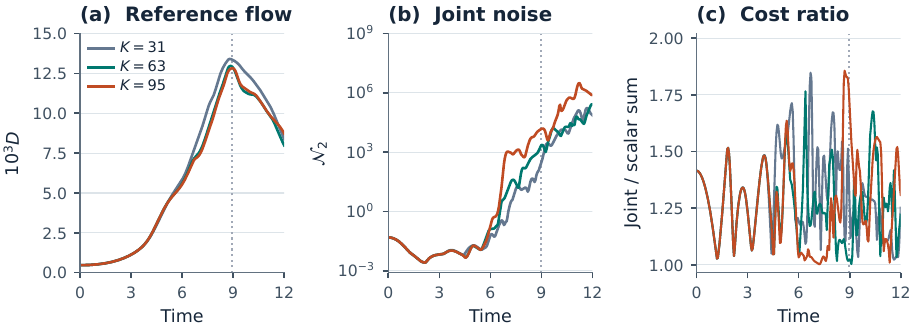}
\caption{Temporal evolution of the calibrated problem at $\Rey=1600$. (a) Total dissipation of the reference. (b) Unscaled joint coefficient in Eq.~\eqref{eq:nuclear} for the band energy, total dissipation and incoming high-pass flux. (c) Ratio to the sum of three separately optimized coefficients. The dotted line marks $8.95$, the time of maximum sampled reference dissipation at $K=95$. Similar reference records coexist with large differences in second derivatives.}\label{fig:jets}
\end{figure*}
For each initial direction we differentiate the dynamics, including the response sourced by the quadratic interaction of two first variations. Figure~\ref{fig:jets} shows the coefficient in the original nondimensional units. At $t=4$ the $K=63,95$ joint coefficients are $0.0090540$ and $0.0090482$. Their agreement deteriorates later. Table~\ref{tab:convergence} compares step and cutoff changes at a common time. To check sensitivity to units the last column scales each row by the reciprocal square root of its own scalar cost before taking the ratio.

\begin{table}[b]
\caption{Resolution test at $t=8.95$. $S$ is the number of steps per time unit. $J$ is the joint coefficient and $Q$ the ratio to the scalar sum. $Q_b$ uses balanced rows.}\label{tab:convergence}
\begin{ruledtabular}
\begin{tabular}{rrrrrr}
$K$&$S$&$10^3 D$&$J$&$Q$&$Q_b$\\
\hline
31&120&13.3604&243.15&1.369&1.509\\
63&160&12.9158&1928.34&1.022&1.060\\
63&320&12.9322&1992.37&1.022&1.059\\
95&240&12.8229&14275.81&1.767&1.735\\
\end{tabular}
\end{ruledtabular}
\end{table}
At $K=63$ halving the time step changes $J$ by $3.3\%$. From $K=63$ at 160 steps per unit to $K=95$ at 240, reference dissipation changes by less than $1\%$ and $J$ changes by a factor of $7.4$. Thus convergence of the usual flow diagnostic is insufficient evidence for convergence of its quantum measurement cost. The peak-time numbers describe discretizations. No continuum value or Reynolds exponent is inferred from them.

\subsection{Boundary coefficient}
Figure~\ref{fig:width} tests the spatial boundary mechanism using the initial state and all polarizations. We use the transition profile $6z^5-15z^4+10z^3$ with $z$ clipped to $[0,1]$ and $z=(1+(|k|-\Lambda)/\Delta)/2$ inside the layer. For $\Lambda=192$ the annulus has $96\,353\,118$ signed lattice vectors. The sharp, intermediate and macroscopic costs are $0.612610,0.124176,0.019702$, respectively. The sharp cost divided by $\Lambda$ is $0.0031907$, within $2.2\%$ of Eq.~\eqref{eq:const}, $0.00312269$. The calculation tests the zero-time constant, independently of any claim about subsequent turbulence.

\section{Quantitative separability at small radius}\label{app:sep}
Here we strengthen Eq.~\eqref{eq:sep} for a dominant second harmonic. Divide the centered target by $s$ and in this appendix take $s=1$. Let $\tau\in(0,1/2)$ satisfy $\tau(\tau-m)>\kappa^2$, and set
\begin{align}
 K_\tau&=\begin{pmatrix}\tau&-\kappa T_0/\sqrt\beta\\
 -\kappa\sqrt\beta/T_0&\tau-m\end{pmatrix},\nonumber\\
 G_*&=\max\{(1/2-\tau)^{-2},3/(2\sigma_{\min}(K_\tau)^2)\}.
\end{align}
Use the notation of Theorem C3. For each effect,
\begin{equation}
 ab\,\ell\le\tfrac32 (T_0^2v_0^2+\beta |v|^2).
 \label{eq:prod}
\end{equation}
To verify it for $R>0$, put $x=a|\alpha|/(bR)$ and $u=\operatorname{sign}(\alpha)S/R$. The ratio of the left side to the parentheses is $x(1+u)/[(x+u/2)^2+1/8]$. The bound follows from the identity
\begin{align*}
 &\tfrac32[(x+u/2)^2+1/8]-x(1+u)\\
 &\quad=\tfrac32(x+u/6-1/3)^2+\tfrac13(u+1/4)^2 .
\end{align*}
When $R=0$ the left side of Eq.~\eqref{eq:prod} vanishes.

For $|y|\le\tau$, the odd block gives weighted squared residual at least $ab\ell(1/2-\tau)^2$. For $|y|>\tau$ the two component norms of the even weighted residual dominate, entrywise, $K_\tau (T_0|v_0|,\sqrt\beta |v|)^T$ by the reverse triangle inequality. The inverse of $K_\tau$ is entrywise nonnegative, so Eq.~\eqref{eq:prod} gives $\sum|\alpha|R\le G_*\delta/(ab)$.

Put $x_g=g^Tv$. By completeness $\sum x_g^2=1$, $\sum |v|^2=2$. Multiply the first even residual by $x_g$ and use Cauchy--Schwarz. The lower even rows imply
\begin{align}
 \left(\sum |yv|^2\right)^{1/2}
 &\le\sqrt{\delta/\beta}+\kappa+\sqrt2 m,\nonumber\\
 \kappa&\le\sqrt\delta/T_0+
 \frac{a F_{\max}}{\sqrt2 T_0}\sum|\alpha|R\nonumber\\
 &\quad+\frac{b}{\sqrt2 T_0}
 (\sqrt{\delta/\beta}+\kappa+\sqrt2 m).
\end{align}
In the second line we used $|x_g|\le R/\sqrt2$ in the $\alpha$ term and $|S|\le\sqrt2 |v|$ in the remaining term. Thus
\begin{align}
 P_*&=\kappa-b(\kappa+\sqrt2m)/(\sqrt2T_0),\nonumber\\
 D_*&=(1+\sqrt2)/T_0,\qquad
 C_*=\frac{F_{\max}G_*}{\sqrt2 T_0 b},\nonumber\\
 \delta&\ge\left[\frac{2(P_*)_+}{D_*+
 \sqrt{D_*^2+4C_*(P_*)_+}}\right]^2 .
 \label{eq:strong}
\end{align}
At the initial Taylor--Green point $m=0$, $F_{\max}=1$ for the specified axes and either prior. With $\tau=21/50$, the off-diagonal entries of $K_\tau$ are $-66\sqrt2/67$ and $-\sqrt2/67$. The leading principal minors of $K_\tau^T K_\tau-I/106$ are positive, so $G_*\le159$. Multiplying $P_*\le D_*\sqrt\delta+C_*\delta$ by $\sqrt2 T_0$ yields
\begin{equation*}
 (66-2\sqrt{33})/335 \le (\sqrt2+2)\sqrt\delta+795\delta .
\end{equation*}
For $\delta\le 151/10^6$ this is impossible, as seen using $\sqrt{33}\le5.75$, $\sqrt2\le1.415$ and $\sqrt\delta\le0.0123$. The prior variance after rescaling is $1/2$, so the increase in risk divided by the prior variance exceeds $0.00030$.

More generally, as $b\downarrow0$ at a fixed time with nonzero quadratic anisotropy, the normalized $m$ is $O(b)$ and $F_{\max}=O(1)$. For any fixed $\tau$ in $(0,1/2)$, $G_*=O(1)$ and $P_*\sim b/\sqrt2$. The normalized gap is $\Omega(b^2)$. The individual reference test followed by a measurement of $g_1Z+g_2X$ when exactly one tangent hit occurs captures the entire odd-block gain. Dropping the other reports loses only the even-block gain $O(b^2)$. Consequently the gap is $\Theta(b^2)$ in normalized units, or $\Theta(r^8)$ in the original mean-square loss. This is a two-copy assertion.

\section{Stability of the calibration bound}\label{app:robust}
We give a version that excludes a singular change of estimator with radius. Keep $d,K,H$ fixed. Allow $n$ to vary with $\tau=nr^2\to0$. Assume mean bias $o(r^2)$ at the center and uniformly on the radius-$r$ sphere, center mean-square error $O(r^2/n)$, and bounded scaled mean-square risk on the sphere. Then the lower limit of Eq.~\eqref{eq:cal} is at least $\NN_d(H)$.

Indeed set $x=n(Y-F(0))$ and write the two sign-related inputs as $E\pm O$ according to excitation parity, with vacuum $\Omega$. Binomial expansion gives, uniformly,
\begin{align}
 \|E-\Omega\|&=O(\tau),\quad
 \|O\|^2=\tau(1+O(\tau)),\nonumber\\
 O/\|O\|&=J\omega+O(\tau),
\end{align}
where $J$ is the one-excitation isometry. Write $m_i(v)=\int x_i\av{v,M(\dd x)v}$ and $s(v)=\int |x|^2\av{v,M(\dd x)v}$. Center and sign-averaged second moments are $O(\tau)$ after angular integration. Cauchy--Schwarz gives
\begin{equation}
 |m_i(E)-m_i(\Omega)|
 \le\|E-\Omega\|\left(\sqrt{s(E)}+\sqrt{s(\Omega)}\right).
\end{equation}
The mean even contribution after subtracting the center is $O(\tau^{3/2})$ in angular $L^1$. The normalized odd component therefore has means tending to $\omega^TH_i\omega$ in $L^1$. Its average second moment is no larger than the scaled risk plus $o(1)$, since the scaled target shift is $O(\tau)$ and the even moment is positive.

Clip reports to the ball of radius $\tau^{-1/4}$. The integrated mean change is $O(\tau^{1/4})$ by the second moment bound. Replacing the normalized odd input by $J\omega$ costs $O(\tau^{3/4})$ in mean and $O(\tau^{1/2})$ in second moment. Compressing now gives real first-moment matrices converging to $H_i$ by equivalence of norms on fixed-dimensional quadratic forms. This proves the lower bound by continuity of $\NN_d$. The individual prescription of Theorem C5 has the stated bias and attains the limit.

For clarity, $\sqrt{\NN_d}$ is a norm. A randomized choice of two measures with probabilities proportional to their root costs, rescaling each report by its inverse probability, proves the triangle inequality. Randomizing uniformly over scalar spectral measurements gives
\begin{equation}
 \sqrt{\NN_d(H)}\le
 \left(\frac qd\sum_i\|H_i\|_{\hs}^2\right)^{1/2}.
 \label{eq:lip}
\end{equation}
In addition $d\NN_d$ is additive on direct sums by compression and blockwise implementation. Both facts are used in Appendix~\ref{app:ray}.

\section{Uniform estimates and the spectral layer}\label{app:bounds}
\subsection{Smooth reference}
For every fixed $l,N$ the Galerkin reference obeys
\begin{equation}
 \sup_{t\le T}\|u-u^0\|_{C^l}\le C_{l,N}(\Lambda^{-2}+K^{-N}).
 \label{eq:base}
\end{equation}
Subtract the projected Euler equation, differentiate through an integer $s>l+5/2$, and take energy. The highest transport term integrates to zero and the remaining terms are bounded by Sobolev multiplication. For $e=u-Pu^0$ this gives
$\partial_t\|e\|_{H^s}\le C(\|e\|_{H^s}+\|e\|_{H^s}^2+\Lambda^{-2}+K^{-N})$,
using $s+2$ Euler derivatives for viscosity and $s+1+N$ for the discarded tail. Continuation from zero proves the claim. The same differentiated estimate for $U$ and its reverse-time adjoint gives
\begin{equation}
 \partial_s\|v\|_{H^l}^2+2\nu\|\nabla v\|_{H^l}^2
 \le C_l\|v\|_{H^l}^2
 \label{eq:lin}
\end{equation}
in the direction of propagation. Integrating the $l=0$ estimate over half an interval and propagating the resulting intermediate $H^1$ bound proves $\sqrt\nu\|\nabla U(t,s)\|\le C(t-s)^{-1/2}$.

In particular, $\|U\|_{\op}\le C$, and
\begin{equation}
 |\av{\varphi,z(t)}|
 \le C_T\|\varphi\|_{H^4}\|h\|^2
\end{equation}
by testing the Duhamel integral against $U(t,s)^*\varphi$, moving a derivative onto it, and using $H^4\subset C^1$. The same argument applies to $\av{\varphi,N(v)}$. The smooth high-pass tests in Sec.~\ref{sec:high} have arbitrarily small inverse-power bounds by Eq.~\eqref{eq:base} and uniform high Sobolev norms. For total $D$ the feedback is $O(\nu)$ and the tangent term is bounded using $H^1$ stability and input frequencies $O(\Lambda)$.

\subsection{Upper bound and symmetry}
For fixed $p$ the nonzero differences in Eq.~\eqref{eq:cross} lie within $\Delta+|p|$ of the sphere and have magnitude $\le C\min(1,|p|/\Delta)$ with the sharp convention. Covering lattice points by unit cubes bounds their number by $C(\Lambda+|p|)^2(1+\Delta+|p|)$ for the widths considered. Also $|k|\le C(\Lambda+|p|)$ there. Hence the Hilbert--Schmidt norm per shift is at most
$C(1+|p|)^4|\hat u_p|\Lambda^2/\sqrt{1+\Delta}$,
and its trace norm is at most $C(1+|p|)^5|\hat u_p|\Lambda^3$ by rank or by summing blocks. The tail $|p|>P_0$ in both bounds has arbitrarily small prefactor for fixed large $P_0$, by smoothness uniformly in cutoff. For a macroscopic width, summing the per-shift operator norm gives $O(1)$.

Retain the finite shifts $|p|\le P_0$ respecting the involution $J_s$. The support of this operator $L_0$ on either side lies in the radial layer of thickness $\Delta+P_0$. The lattice-line count in the main proof follows by projecting the patch onto the plane normal to the primitive shift. The projected lattice has fixed cell area and the projected patch has area proportional to $\Lambda^2$. One may shrink the patch to allow a margin and to make the radial derivative along each line bounded away from zero. Restricting to odd modes gives squared norm
\begin{equation}
 \tfrac12\Tr L_0^*L_0-\tfrac12\Tr J_s L_0^*L_0 .
\end{equation}
The second trace only sees $|k_x-k_y|\le C P_0$, since the product has bounded shifts. A fixed-width slab through the layer contains $O_{P_0}(\Lambda(1+\Delta))$ sites by the same cube bound in the slab. Each diagonal has size $O_{P_0}(\Lambda^2/(1+\Delta)^2)$. This correction is lower order. Complex Fourier counting gives real traces because all the operators preserve real velocities.

\subsection{Lower bound after propagation}
Let $P_{\rm in}$ denote the odd annular projection. On the odd output layer, $P_{\rm in}U(t,0)^*$ has smallest singular value bounded below independently of $\Lambda$. For the uncompressed reverse evolution set $Z=\|\nabla v\|^2/\|v\|^2$. Differentiating the quotient gives
$\dot Z\le C(1+Z)$.
Transport cancels up to a first-derivative commutator and diffusion contributes $-2\nu(\|Lv\|^2/\|v\|^2-Z^2)\le0$. Thus $Z\le C\Lambda^2$ for initial data on the layer. The log norm derivative is at least $-C-\nu Z$, proving a positive lower norm bound. The high tail beyond $c_+\Lambda$ has norm at most $C/c_+$ times the input norm by $H^1$ stability. The low tail below $c_-\Lambda$ has norm at most $C(c_-+\Lambda^{-1})$ by $H^{-1}$ stability, dual to the forward $H^1$ estimate. The propagator preserves parity. Choosing the annulus wide enough gives the assertion. Constants may be chosen for the fixed interval.

For a matrix $D$ of smallest singular value at least $c$, $\|D L_0 D^*\|_{\hs}\ge c^2\|L_0\|_{\hs}$ by singular value decomposition. Apply this to the compressed return map on the layer. Take $P_0$ large enough to absorb the tail, then $\Lambda$ large. The remaining bounded operators have compressed Hilbert--Schmidt norm $O(\sqrt d)$, negligible for $\Delta=o(\Lambda)$. The trace-norm estimate controls the centered correction. This proves Eq.~\eqref{eq:width}.

\subsection{Exact sharp constant at zero}
There are eight shifts $p=(\pm1,\pm1,\pm1)$ with $\hat u_p=-i d_p$ and $d_p=(p_x,-p_y,0)/8$. They are primitive. For each, one crossing occurs at each end of a lattice chord except for a vanishing relative set of grazing lines. Projecting a fundamental integer cell along $p$ gives line density $|p|$ per unit perpendicular area. Riemann summation therefore has surface weight $|p\cdot n|$ for unit normal $n$. More explicitly, exclude a fixed narrow rim of the projected disk, apply the ordinary planar lattice sum to the two smooth endpoint graphs, and then shrink the rim. The endpoints are within $O(1)$ of their continuous crossings. The polarization trace tends to two. With the full input dimension $2V_\A\Lambda^3(1+o(1))$ the limit is
\begin{equation}
 \frac{\kappa_0^4}{16V_\A}
 \sum_p\int_{S^2}|p\cdot n|(d_p\cdot n)^2\dd S(n).
\end{equation}
Each integral is $\pi |p||d_p|^2/2$ because $p\cdot d_p=0$. The exchange restriction halves numerator and denominator to leading order. This gives Eq.~\eqref{eq:const}.

\section{Simultaneous polarization limit}\label{app:ray}
\subsection{A forward and adjoint calculation}
We give the argument since replacing a tuple of matrices by separate spectral distributions would be insufficient. Throughout this appendix norms of errors per incident normalized plane wave are uniform over $k/\Lambda\in\A$ and the two transverse polarizations. Start from the full annulus before imposing exchange. Extend scalars temporarily to complex Fourier waves. Put $\xi=k/\Lambda$ and transport $\theta(t,X_t(x))=x\cdot\xi$ on the lift, so $q_t=\nabla\theta$ at the transported point. The exponential is periodic. The covector length stays bounded above and away from zero. For initial transverse amplitude $v_0$ evolve $v=B_t v_0$ by Eq.~\eqref{eq:ray}. A divergence-free approximation is
\begin{equation}
 v_a=\Lambda^{-1}\nabla\times
 \left(e^{i\Lambda\theta}\frac{iq_t\times v}{|q_t|^2}\right).
\end{equation}
All amplitudes here are expressed at the Eulerian position. The leading term is $e^{i\Lambda\theta}v$, and the correction is $\Lambda^{-1}$ times a smooth oscillatory amplitude. Its material derivative remains of this order since the phase is transported. Applying $\partial_t+u^0\cdot\nabla+A_t-\Lambda^{-2}\Delta$ to the leading term leaves $2q_t(q_t^TA_tv)e^{i\Lambda\theta}/|q_t|^2$ up to $O(\Lambda^{-1})$ in $L^2$. This longitudinal term is a gradient to the same accuracy. Equation~\eqref{eq:base} permits replacing the reference. Discarded frequencies $|j|_\infty>K$ have coefficients $O_N(|j|^{-N})$ by integrating the phase $\Lambda\theta-j\cdot x$ by parts. Its gradient has magnitude at least $|j|/2$ there for all sufficiently large cutoffs. The argument also controls the differentiated tails.

Project and use Eq.~\eqref{eq:lin}. The error is $O(\Lambda^{-1})$ in $L^2$. In the scaled $H^2$ norm $\sum_{l=0}^2\Lambda^{-l}\|\nabla^l\cdot\|$ it has the same order. Indeed the residual after the gradient is removed has derivatives bounded by $C\Lambda^{l-1}$, and the differentiated energy estimate is triangular with uniformly bounded coefficients in these norms. This justifies inserting $\nu L$ with leading multiplier $|q_t|^2$. Smooth amplitudes perpendicular to the phase gradient can likewise be used as data by the curl construction. Projecting a general smooth oscillatory amplitude has leading action $P_{q_t}$, since its longitudinal part is an approximate gradient.

For a smooth multiplier constant at infinity, subtract that constant and use the Fourier inversion integral of its compactly supported part. Translation by $z/\Lambda$ sends the phase factor to itself times $e^{iz\cdot q_t}$ up to an integrated $O(\Lambda^{-1})$ error by Taylor's theorem and finite kernel moments. This gives $w(q_t)$. For the commutator in Eq.~\eqref{eq:fluxop} the translation integrand also contains $u(x)-u(x+z/\Lambda)$ contracted with the translated derivative. Expanding the difference to first order gives $-(A_t^Tq_t)\cdot\nabla w(q_t)$ with the same integrated error. The bounded operator estimate of Appendix~\ref{app:bounds} controls errors in the propagated wave.

In reverse time the adjoint transports with $-u^0$ and evolves its transverse amplitude $c$ by
\begin{equation}
 \partial_\tau c=-P_{q_t}A_t^Tc-
 \hat q_t(\hat q_t^TA_t c)-|q_t|^2c .
\end{equation}
Here $\partial_\tau q_t=A_t^Tq_t$. The longitudinal correction preserves transversality. The pairing with a forward solution at equal physical time is constant, including cancellation of the diffusion terms in the pairing derivative. This identifies the amplitude map as $B_t^T$. The same residual argument applies. The phase returns to $k\cdot x$. Together with Eq.~\eqref{eq:feedback} and the negligible smooth tests, these steps prove the per-column $o(1)$ approximation by $e^{ik\cdot x}A_j(x,k/\Lambda)v_0$ followed by input projection, for all three symbols in Eq.~\eqref{eq:symb}.

\subsection{Common local blocks}
Choose local smooth transverse frames on finitely many angular patches with piecewise smooth boundaries. Use the same frames at opposite momenta and reflected frames on the exchange images, away from the seams. In these frames the matrix elements from $k$ to $k+p$ of the preceding approximation are the $p$th spatial Fourier coefficients of the two-dimensional matrix symbols, with an additional $o(1)$ per column for bounded shifts from the frame changes. The coefficients have a uniformly summable smooth tail. Truncate symmetrically at a fixed shift bound $M$, losing an arbitrarily small normalized Hilbert--Schmidt error as $M\to\infty$.

Take a fundamental region for momentum reversal and exchange. Fixed orbits and its boundary have zero limiting relative volume. Tile its interior by frequency cubes of side $L_0\to\infty$, $L_0/\Lambda\to0$, and copy the tiling by the symmetries. Discard the boundary cubes and shifts between cubes, losing $o(1)+O(M/L_0)$ in relative count at fixed $M$. For the original bounded matrices this also controls deleted rows and columns in squared normalized Hilbert--Schmidt norm. Freeze $\xi$ at each cube center, with error $O_M(L_0/\Lambda)$. Periodizing the finite convolution within a cube changes only its boundary layer. Its discrete Fourier transform now gives the same block decomposition for every response, with two-dimensional real symmetric blocks equal to the truncated symbols evaluated on a uniform spatial mesh.

For clarity about the real structure, on a generic four-cube orbit the coefficients on one cube are arbitrary complex numbers. Reality fixes the reversed cube. Odd exchange fixes the other two, with a sign and the translation phase $(-1)^{k_z}$. Extend the representative approximation by exactly these isometries. Equivariance of the true matrices preserves the error estimate. Each representative complex block then acts on its real and imaginary parts as two identical real blocks. The fixed-orbit seams can be filled with zeros for the comparison. The spatial integral of the block cost is invariant under exchange and reversal. Apply Eq.~\eqref{eq:lip}, direct-sum additivity and Riemann convergence, then take $M\to\infty$. This proves Eq.~\eqref{eq:weyl} and the corresponding first and second normalized trace formulas. For sharp energy alone, replacing the jump by a smooth layer of relative width $\delta$ changes the squared normalized Hilbert--Schmidt norm of the difference by $O(\delta)+o(1)$ by its rank and stability of $U$. Taking $\delta\downarrow0$ gives the sharp energy limits.

\subsection{The origin of the noncommuting part}
At common time $A_E,A_D$ are proportional to $B_t^TB_t$. The scalar part $\dot w$ of flux cannot generate a commutator. On a plateau with $w=1$ consider labels with initial $z=0$, $\xi$ vertical. Reflection in $z$ preserves the horizontal plane, so the wave covector stays vertical. On that plane at zero time, $S=\diag(c,-c)$, $\Omega=(A-A^T)/2$ has $\Omega_{21}=s$, where $c=\cos x\cos y$ and $s=\sin x\sin y$. Along the trajectory $S'_{12}=0$ initially. Indeed $u_*\cdot\nabla u_*=(\sin 2x,\sin 2y,0)\cos^2 z/2$ and the Leray correction separates the $x$ and $y$ dependence. The initial horizontal off-diagonal strain vanishes identically in space.

Remove the common viscous scalar from $B_t$ and write $C_t=B_t^0(B_t^0)^T$ for the remaining horizontal matrix. From $\dot C=-AC-CA^T$, $C_0=I$,
\begin{equation}
 [C_t,S_t]=[[\Omega,S]+S',S]t^2+O(t^3).
\end{equation}
The $12$ entry has coefficient $-4c^2s$, nonzero on a set of labels. Since $B_t$ is invertible between the transverse planes, the commutator of $B_t^TB_t$ and $B_t^TS_t B_t$ equals $B_t^T[B_tB_t^T,S_t]B_t$ on those planes. Continuity extends the nonzero value to a full-dimensional neighborhood at any sufficiently small fixed positive time. Equation~\eqref{eq:nuclear} proves strict positive integrated excess.

\section{A uniform nonlinear remainder}\label{app:rem}
Let $M_K=K^{5/2}$. Bernstein's inequality and Cauchy--Schwarz on the finite cube give
$\|P(v\cdot\nabla w)\|_2\le C M_K\|v\|_2\|w\|_2$.
Expand the perturbation in homogeneous terms $v_j(h)$ of degree $j$ via Duhamel's formula. Linear stability and the binary tree recursion imply
\begin{equation}
 \sup_{t\le T}\|v_j\|\le C_T^j M_K^{j-1}r^j .
\end{equation}
Indeed each internal vertex costs $C_T M_K$ and the number of ordered binary trees is at most $4^{j-1}$. The same estimate holds for $\sqrt\nu\|\nabla v_j\|$ using input localization at $j=1$, then the integrable $(t-s)^{-1/2}$ bound on the final propagator for $j\ge2$. For a bounded smooth test $\varphi$, integration by parts at the last vertex instead bounds $|\av{\varphi,v_j}|$ by $C_T^j M_K^{j-2}r^j$ for $j\ge2$, after absorbing the norm of the test. All of these estimates hold for the multilinear terms with distinct unit inputs, so one angular derivative costs at most a factor $j$.

For energy and dissipation the terms with two perturbation factors thus cost at most $C_T^j M_K^{j-2}r^j$. Linear terms have smooth tests. For flux, terms with two perturbation factors cost at most $C_T^j K M_K^{j-2}r^j$ by the one spatial derivative and smooth reference. The trilinear terms with three perturbations cost at most $C_T^j M_K^{j-2}r^j$. Multipliers here are uniformly bounded and preserve smooth reference norms. Odd degrees vanish by symmetry. Summing the series and its angular derivative from degree four under $C_T M_K r=o(1)$ gives the asserted $O(K^6 r^4)$ bound. The hypothesis of Theorem C8 implies this smallness. No uniform radius for arbitrary Reynolds number is presumed.

\section{Independent verification and numerical methods}\label{app:tests}
\subsection{Fluid calculation}
In a signed Fourier check write $\hat u_k=-i c_k$. Take the three positive frequency triples from $u_*$ and Eq.~\eqref{eq:basis}. At each choice of signs $\sigma$, the coefficient $c_k$ is the componentwise product of $\sigma$ and the trigonometric amplitude divided by eight. Summing $-(c_p\cdot q)(c_k\cdot c_q)$ over $p+q=k$, $|k|^2>8$ gives $-\sqrt{19}\,h_1h_2/38$. The Lean calculation enumerates the 24 signed modes and checks the energy, dissipation and flux coefficients in Eq.~\eqref{eq:exact0}.

The main evolution uses the rotational nonlinearity $P(u\times\nabla\times u)$ and a tensor product of sine and cosine transforms. The solution has the reflection parities of Eq.~\eqref{eq:basis} and all three wave numbers have equal parity. We retain both exchange sectors. With $L_g$ grid points per quarter period the condition $4L_g>3K$ prevents quadratic aliasing into the retained cube. The $(K,L_g,S)$ triples are $(5,4,400)$, $(9,8,240)$, $(31,24,120)$, $(63,48,160)$ and $(95,72,240)$, with additional $(63,48,320)$ curvature and $(31,24,240)$ eight-probe calculations. After two classical fourth-order Runge--Kutta steps we use third-order Adams--Bashforth with step $1/S$. The $K=5$ check ends at $2$, other records at $12$. We sample every $0.05$. The angular grids at $K=9,31$ use direct trajectories, as do the eight-point calculations through $K=63$.

For curvature, multiply truncated polynomials in the six entries $1,h_1,h_2,h_1^2,h_2^2,h_1h_2$ at each stage. This differentiates the time integrator. Half the last coefficient is the off-diagonal matrix entry. The maximum coefficientwise residual for the band energy balance divided by one plus the maximum array magnitude across bands and coefficients at that time is below $1.8\,10^{-13}$. The corresponding total nonlinear transfer residual is below $2.3\,10^{-13}$. These are algebraic checks on the right-hand side, independent of time-discretization accuracy.

An independent implementation enumerates all signed convolution triples in an 82-dimensional real solenoidal basis at $K=5$ and uses an adaptive eighth-order Runge--Kutta method (DOP853). Over the sampled interval, reference and eight-probe outputs differ by at most $6.6\,10^{-11}$ and $3.6\,10^{-9}$ from the transform implementation. Centered averages of opposite probes after subtraction of the reference and division by radius squared recover the quadratic coefficients. Richardson extrapolation at radii $0.0025,0.00125$ gives a maximum entrywise difference below $6.3\,10^{-9}$. Full signed sums without the eightfold shift simplification at $\Lambda=4,6,8$ agree with the lattice code to $10^{-15}$.

\subsection{Quantum tests}
A second implementation forms the full $9$-dimensional two-copy density, compresses to its numerical support and solves the Sylvester equation. The largest absolute matrix or risk discrepancy on the eight-probe runs is below $4\,10^{-16}$ in unscaled units. For the sphere $d=3$, tensor-product quadrature with 15 Gauss--Legendre nodes and 32 azimuths, direct tensor states and a Sylvester solve for each zonal degree $1,\ldots,2n$, $n=1,2,3$, agree with Eq.~\eqref{eq:atten} within $2\,10^{-15}$. The code also compares the circular random-walk sum with the polynomial recurrence.

We generated 120 real symmetric tuples and checked the normalization, first moments, cost and commutator identity of the measurement in Eq.~\eqref{eq:nuclear}. The largest absolute residual was below $1.1\,10^{-14}$. For the pointer construction we tested 300 marginal risks over dimensions $2,3,6,9,16$ and success counts $1,3,10,100,1000$. For each earlier pointer we integrated its Gaussian momentum exactly on the first and second tensor moments. In the eigenbasis with eigenvalues $h_i$ of its generator, an entry acquires the factor $\exp[-(h_i-h_j)^2/(8m^2\sigma^2)]$. For the second moment use the pairwise sums of eigenvalues. All marginal risks satisfied the conditional bounds within $10^{-9}$ in relative units. These checks test implementations and complement the analytical arguments.

\end{document}